\documentclass[11pt,a4paper]{article}
\ifdefined\pdfoutput\pdfoutput=1\fi

\usepackage{jcappub}
\usepackage[T1]{fontenc}
\usepackage{amsthm}
\usepackage{slashed, cancel, bm, empheq}
\usepackage{amssymb}
\usepackage{physics}
\usepackage{mathrsfs}
\usepackage{latexsym, array, multirow, booktabs,tabularx,dcolumn,blkarray}
\usepackage{verbatim, enumerate, pifont, float}
\usepackage{xcolor}
\usepackage[normalem]{ulem}
\usepackage[compat=1.1.0]{tikz-feynman}
\usepackage{todonotes}
\usepackage{cleveref}

\graphicspath{{Graphics/}}

\newcommand{\hd}{\hat{\delta}}

\newcommand{\ii}{\mathrm i}

\title{Classical Observables in Scalar Yukawa Theory from Scattering Amplitudes}

\author[a]{Brijanshi,}
\author[a]{Lalit Singh Bhandari,}
\author[b]{Akavoor Manu,}
\author[c]{Subhendra Mohanty,}
\author[a]{and Arun M. Thalapillil}

\affiliation[a]{
Indian Institute of Science Education and Research Pune,\\
Dr. Homi Bhabha Road, Pune 411008, India
}

\affiliation[b]{
The Institute of Mathematical Sciences,\\
IV Cross Road, C.I.T. Campus, Taramani,
Chennai 600113, India
}

\affiliation[c]{
Indian Institute of Science Education and Research Bhopal,\\
Bhopal, 462066, India
}

\emailAdd{brijanshi.20242020@students.iiserpune.ac.in}
\emailAdd{bhandari.lalitsingh@students.iiserpune.ac.in}
\emailAdd{manu.akavoor@gmail.com}
\emailAdd{subhendram@iiserb.ac.in}
\emailAdd{thalapillil@iiserpune.ac.in}

\abstract {We investigate classical scattering observables in scalar Yukawa theory using the Kosower-Maybee-O'Connell (KMOC) formalism. For the scattering of two identical massive scalars interacting through a massless scalar mediator, we compute the linear impulse through next-to-leading order and derive the leading classical radiation kernel from the five-point tree-level amplitude. At next-to-leading order, we explicitly demonstrate the cancellation of superclassical contributions between the one-loop amplitude and the elastic unitarity cut, leaving a finite classical impulse. We examine the order-of-limits ambiguity in the evaluation of the mechanical angular impulse within the undressed KMOC formalism and demonstrate how the ordering of these limits affects angular-momentum conservation. We subsequently investigate the effect of coherent soft dressing on the orbital angular impulse, obtaining its covariant expression at next-to-leading order, directly within the KMOC formalism. This contribution arises at $\mathcal{O}(g^4)$ from the momentum dependence of the compensating hard-charge phase. Independently, using the classical scalar stress-energy tensor, we compute the angular-momentum flux through future null infinity and show that it is equal and opposite to the total spatial dressing-induced mechanical angular impulse in the centre-of-momentum frame.}

\date{\today}

\begin{document}

\maketitle

\section{Introduction}
The detection of gravitational waves from binary black hole mergers~\cite{Abbott2016} has intensified efforts to develop accurate descriptions of compact-binary dynamics and radiation. The higher sensitivity expected from next-generation observatories~\cite{Punturo2010, Reitze2019, AmaroSeoane2017} will require further improvements in waveform accuracy~\cite{Purrer2020}. These efforts draw on complementary approaches, including post-Newtonian theory~\cite{Blanchet2014}, gravitational self-force~\cite{Barack2019}, effective-one-body models~\cite{Buonanno1999}, and numerical relativity~\cite{Pretorius2005, Campanelli2006, Baker2006}. 

For weak-field two-body scattering, the post-Minkowskian (PM) expansion organises the dynamics in powers of Newton's constant $G$, at fixed incoming momenta and impact parameter. The contribution at $n$PM order enters at $\mathcal{O}(G^n)$, while retaining the full dependence on the relative velocity~\cite{Damour2016, Damour2018, Kalin2020}. This permits a systematic treatment of relativistic encounters in which the gravitational deflection remains perturbative. The relevant observables include the scattering angle and the impulse imparted to each body~\cite{Bern2019, Herrmann2021}, together with the four-momentum carried away by radiation~\cite{Herrmann2021, DiVecchia2021}. Their calculation provides a natural connection between classical two-body dynamics and perturbative scattering amplitudes.

Scattering-amplitude methods~\cite{Neill2013,Bjerrum2018,Cheung2018}, post-Minkowskian effective field theory~\cite{K_lin_2020}, and worldline quantum field theory~\cite{Mogull2021,Jakobsen2021} provide systematic tools for computing these scattering observables. Worldline calculations have, for example, obtained conservative contributions to the scattering angle and impulse at fifth PM and second self-force order~\cite{Driesse2026}. In the amplitude approach, classical observables follow from the $\hbar\to0$ limit of scattering expectation values, with amplitudes and their products combined as required by unitarity~\cite{KMOC2019, Bern2022}.

The Kosower, Maybee and O'Connell (KMOC) formalism~\cite{KMOC2019} implements this extraction through quantum expectation values in incoming wavepacket states. Its original applications computed the linear impulse through next-to-leading order, $\mathcal{O}(e^4)$, and the leading radiated four-momentum, $\mathcal{O}(e^6)$, in scalar QED, where $e$ is the electromagnetic coupling. Subsequent amplitude-based studies have computed the gravitational impulse and radiated momentum~\cite{Herrmann2021}, investigated angular-momentum observables~\cite{Manohar2022,DiVecchia2022}, and developed calculations of radiation fields~\cite{Cristofoli2022,Elkhidir2024} and gravitational waveforms~\cite{Brandhuber2023,Herderschee2023,Georgoudis2023}. In this work, we focus on classical scattering observables in scalar field theories.

Scalar--tensor and dilaton theories motivate scalar--matter interactions through particle masses that depend on the scalar background~\cite{DamourEspositoFarese1992, DamourDonoghue2010}. For a massless scalar $\phi$, these interactions produce long-range forces and allow radiation during scattering~\cite{GoldbergerRidgway2017, Bhattacharyya2024ScalarTensor, FalkowskiMarinellis2025}. For a massive complex scalar field $\psi$ with a canonical kinetic term, the scalar dependence of its mass enters through $M_\psi^2(\phi)\psi^\dagger\psi$ \cite{Bhattacharyya2024ScalarTensor, PlefkaShiWang2020}. Expanding the mass function $M_\psi^2(\phi)$ about a constant asymptotic background $\phi=0$ gives 
%%%%%%%%%%%%%%%%%%%%%%
\begin{equation}
\label{eq:intro_scalar_mass_expansion}
M_\psi^2(\phi)
=
M_\psi^2+g\phi+\mathcal{O}(\phi^2)\;,
\end{equation}
%%%%%%%%%%%%%%%%%%%%%%%
where $M_\psi=M_\psi(0)$ is the asymptotic matter mass, and $g=\left.{dM_\psi^2(\phi)}/{d\phi}
\right|_{\phi=0}$.  Substituting this expansion into the mass term gives the cubic scalar Yukawa interaction,
%%%%%%%%%%%%%%%%%%
\begin{equation}
\label{eq:intro_scalar_yukawa_interaction}
\mathcal{L}_{\mathrm{int}}
=
-g\phi\psi^\dagger\psi.
\end{equation}
%%%%%%%%%%%%%%%%%%
Applying its results to a specific scalar--tensor or dilaton theory requires matching the couplings and including that theory's additional interactions. The terms beyond linear order in $\phi$ generate additional scalar--matter vertices, such as $\phi^2\psi^\dagger\psi$~\cite{Bhattacharyya2024ScalarTensor, PlefkaShiWang2020}. Here, we retain only the cubic interaction and consider massive scalar matter coupled to a massless mediator in flat spacetime.

The scalar Yukawa model has momentum-independent vertices and no gauge redundancy, simplifying explicit calculations of classical observables. Terms singular in the classical limit cancel between loop and cut contributions~\cite{KMOC2019, Bern2022}. Capatti and Zeng demonstrated such cancellations beyond one loop and related amplitude and worldline integrands, including two-loop scalar-impulse examples~\cite{CapattiZeng2024}. While these developments establish the structure of the classical integrands, in the present work we explicitly evaluate the linear impulse through next-to-leading order in the purely cubic scalar Yukawa theory, retaining the full dependence on the relative velocity. We also construct the corresponding leading classical scalar radiation kernel. 

The incoming particles are also accompanied by long-range scalar fields~\cite{Campiglia_2018, Campiglia_2019}. Their soft component can be incorporated through a coherent state of scalar quanta that dresses the incoming massive-particle state~\cite{Cristofoli2022, Elkhidir2026}. The orbital angular-momentum operator contains derivatives of the form $p_i^\mu\partial_{p_{i\nu}}-p_i^\nu\partial_{p_{i\mu}}$, which can act on momentum-dependent dressing factors as well as on the scattering amplitudes~\cite{bautista2023softconstraintskmocformalism, Elkhidir2026}. For the incoming dressing considered here, we compute the additional mechanical angular impulse at $\mathcal{O}(g^4)$, isolating the contribution of the chosen soft scalar field to the change in the particles' orbital angular momentum.

A related issue arises in gravitational scattering, where retarded dynamics yields an $\mathcal{O}(G^2)$ change in the binary's angular momentum~\cite{BiniDamour2022}, while the leading radiated four-momentum is $\mathcal{O}(G^3)$~\cite{Herrmann2021, DiVecchia2021}. Relating angular-momentum changes to asymptotic fluxes requires a consistent choice of the Bondi--Metzner--Sachs (BMS) frame~\cite{compère2021classicalquantizedgeneralrelativisticangular, VenezianoVilkovisky2022}. Soft-theorem analyses further identify non-vanishing contributions to angular momentum from zero-frequency gravitons, demonstrating the relevance of static field configurations to this observable~\cite{DiVecchia2022,Manohar2022}.

Dressed asymptotic states incorporate the incoming soft field through a coherent state of the mediator quanta, whose profile fixes the field expectation value. In electrodynamics, Chung used coherent soft-photon states to remove infrared divergences~\cite{Chung:1965zza}, while Kulish and Faddeev incorporated long-range dynamics into an infrared-finite scattering matrix~\cite{KulishFaddeev1970}. Related developments connect soft theorems, asymptotic symmetries and memory~\cite{StromingerZhiboedov2016, Strominger2018}. In Yukawa-type theories, conserved scalar charges take the form $Q=Q_{\mathrm{hard}}+Q_{\mathrm{soft}}$, with contributions from massive matter and zero-frequency scalar modes, respectively~\cite{Campiglia_2018,Campiglia_2019}.

Within KMOC, Elkhidir, O'Connell and Roiban developed an amplitude-based description of supertranslations~\cite{Elkhidir2025} and related coherent dressings to transformations of asymptotic scattering data~\cite{Elkhidir2026}. Their construction completes the soft dressing with a hard contribution to form a conserved charge. It relies on soft factorisation, applies to scalar mediators without gauge symmetry, and induces a dressing-dependent shift of the two-particle impact parameter. Building on this framework, we evaluate the dressing contribution to the mechanical angular impulse directly from the perturbative KMOC expectation value, complementing the impact-parameter description.

In this paper, we apply the KMOC formalism to classical two-body scattering in the massless scalar Yukawa model defined in eq.\,\eqref{eq:scalar_yukawa_lagrangian}. We consider equal-mass scalar particles interacting in flat spacetime and study their momentum transfer, scalar radiation and mechanical angular impulse, retaining the full dependence on the relative velocity. Particular emphasis is placed on the explicit extraction of finite classical contributions from scattering amplitudes and on the role of coherent soft dressing in determining mechanical angular-momentum observables. Our main contributions are as follows:
\begin{enumerate}

    \item \textit{Linear impulse.}
    We obtain integrated expressions for the linear impulse at leading order, $\mathcal{O}(g^2)$, in eq.\,\eqref{eq:final_LO_imp}, and next-to-leading order, $\mathcal{O}(g^4)$, in eq.\,\eqref{eq:nlo_imp_final}. At NLO, eq.\,\eqref{eq:nlo_superclassical_cancellation} exhibits the cancellation of superclassical terms between the box, crossed-box, and elastic cut contributions.

    \item \textit{Radiated momentum.}
    We extend the amplitude-based construction of the leading radiative observable in Ref.~\cite{KMOC2019} to the scalar Yukawa theory. Starting from the tree-level five-point amplitude in eq.~\eqref{eq:lo_five_point_amplitude}, we explicitly extract its classical contribution and construct the leading scalar radiation kernel in eq.\,\eqref{eq:lo_radiation_kernel_final}. The corresponding radiated four-momentum at $\mathcal{O}(g^6)$ is given by the phase-space integral in eq.~\eqref{eq:lo_radiated_momentum}.

    \item \textit{Angular-momentum flux and dressing-induced mechanical angular impulse.}
    We independently evaluate the angular momentum carried by the scalar field through future null infinity using 
    the classical stress-energy tensor and show that it is non-vanishing at $\mathcal{O}(g^4)$. We then examine the mechanical angular impulse within the undressed KMOC formalism, identifying an order-of-limits ambiguity in the evaluation of the relevant integrals. We show that imposing the classical on-shell constraints before performing the loop integration yields a vanishing total mechanical angular impulse at NLO, consistent with angular-momentum conservation within the undressed KMOC formalism. Motivated by angular-momentum conservation, we investigate the role of soft dressing building on the soft-dressing framework developed in Ref.~\cite{Elkhidir2026}. In contrast to their approach, where the spatial components of the mechanical angular impulse are determined from the dressing-induced shift in the impact parameter using eikonal resummation, we evaluate the full covariant angular impulse $\langle\Delta J_1^{\mu\nu}\rangle_{\rm sd}$ directly within the perturbative KMOC formalism, as given in eq.~\eqref{eq:soft_dressing_angular_impulse_final}. Furthermore, we demonstrate that the total spatial dressing-induced angular impulse agrees with the negative of the independently computed scalar-field angular-momentum flux in the COM frame, as given in eq.~\eqref{eq:soft_dressing_angular_impulse_in_com}.

\end{enumerate}

The paper is organised as follows. Section~\ref{sec:kmoc_scalar_yukawa} introduces the scalar Yukawa model and reviews the relevant aspects of the KMOC framework, including our conventions and classical-limit prescription. Sections~\ref{sec:linimp} and~\ref{sec:radiated_momentum} present the linear impulse through next-to-leading order and the leading radiated four-momentum, respectively. Section~\ref{sec:ang_mom_soft_dress} examines the scalar-field angular-momentum flux at future null infinity, $\mathscr{I}^+$, the mechanical angular impulse within the undressed KMOC formalism, and the contribution arising from coherent soft dressing. Section~\ref{sec:discussion_summary} summarises the results and discusses further directions. The appendices provide supporting derivations and the integral representation of the undressed NLO mechanical angular impulse.

%%%%%%%%%%%%%%%%%%%%%%%%%%%%%%%%%%%%%%%%%%%%%%%%%%%%%%%%%%%%%%%%%%%%%%%%
\section{KMOC formalism and the scalar Yukawa theory}
\label{sec:kmoc_scalar_yukawa}
%%%%%%%%%%%%%%%%%%%%%%%%%%%%%%%%%%%%%%%%%%%%%%%%%%%%%%%%%%%%%%%%%%%%%%%%
In this section, to fix conventions and notations, we review a few ingredients of the KMOC formalism required for our subsequent analysis. We review the modelling of the incoming scattering state, the extraction of classical observables from $S$-matrix expectation values, and the $\hbar$-scaling prescription used to identify the classical contributions. Our brief discussion will be restricted to observables considered in this work---linear impulse, radiated momentum, and orbital angular impulse. We then specialise to the scalar Yukawa theory of interest in this work, specifying the field content, kinematics, coupling conventions, and perturbative expansion employed.

%%%%%%%%%%%%%%%%%%%%%%%%%%%%%%%%%%%%%%
\subsection{KMOC formalism}
\label{subsec:kmoc_formalism}

The KMOC formalism provides a prescription for extracting classical scattering observables directly from quantum on-shell scattering amplitudes~\cite{KMOC2019, Kosower:2022yvp}. The incoming massive particles are described by localised wave packets, sharply peaked around their respective classical momenta $p_1^\mu$ and $p_2^\mu$. Their relative displacement is characterised by the impact parameter $b^\mu$, which encodes the spatial geometry of the scattering process and is taken to be transverse to the incoming momenta. 

Specifically, the incoming two-particle state is represented by
%%%%%%%%%%%%%%%%%%%%%%%%
\begin{equation}\label{eq:kmoc_initial_state}
|\psi\rangle
=
\int d\Phi(p_1)\,d\Phi(p_2)\,
\phi_1(p_1)\phi_2(p_2)\,
e^{ib\cdot p_1/\hbar}
|p_1,p_2\rangle .
\end{equation}
%%%%%%%%%%%%%%%%%%%%%%%%
Here, $\phi_i(p_i)$ denotes the momentum-space wave function of particle $i$, peaked around its corresponding classical momentum. The phase $e^{ib\cdot p_1/\hbar}$ encodes the relative displacement between the two incoming wave packets and introduces the impact parameter dependence. In eq.~\eqref{eq:kmoc_initial_state} the Lorentz-invariant on-shell phase-space measure is given by
%%%%%%%%%%%%%%%%%%%%%%%%
\begin{equation}\label{eq:kmoc_phase_space}
d\Phi(p)
\equiv
\hat d^4p\,
\hat\delta^{(+)}(p^2-m^2),
\qquad
\hat d^np\equiv\frac{d^np}{(2\pi)^n},
\end{equation}
%%%%%%%%%%%%%%%%%%%%%%%%
where $\hat\delta^{(+)}(p^2-m^2) \equiv 2\pi\Theta(p^0)\delta(p^2-m^2)$ restricts the integration to positive-energy on-shell states. The wave packets are normalized according to $\int d\Phi(p_i)\,|\phi_i(p_i)|^2=1$, while the impact parameter is chosen to be transverse to the classical incoming momenta of the two scattering particles,
%%%%%%%%%%%%%%%%%%%%%%%%
\begin{equation}\label{eq:kmoc_impact_parameter}
b\cdot p_1=b\cdot p_2=0.
\end{equation}
%%%%%%%%%%%%%%%%%%%%%%%%
Here, \(p_1^\mu\) and \(p_2^\mu\) denote the classical incoming momenta of the two particles, rather than the momentum integration variables appearing in eq.~\eqref{eq:kmoc_initial_state}. This choice identifies $b^\mu$ with the relative separation of the two asymptotic trajectories in the transverse scattering plane. Following
KMOC~\cite{KMOC2019}, the validity of a classical point-particle description requires a hierarchy between the Compton wavelength $\ell_c$, the characteristic spatial width $\ell_w$ of each wave packet and the impact-parameter scale $\ell_b=\sqrt{-b^2}$, given by
%%%%%%%%%%%%%%%%%%%%%%%%
\begin{equation}
    \ell_c \ll \ell_w \ll \ell_b,
    \qquad i=1,2.
    \label{eq:length_scale_hierarchy}
\end{equation}
%%%%%%%%%%%%%%%%%%%%%%%%
The first inequality ensures the validity of the point-particle description, while the second ensures negligible overlap between the two incoming wave packets and a well-defined classical scattering geometry. This hierarchy allows the incoming massive particles to admit an effective classical point-particle description, while the underlying scattering process remains formulated in terms of quantum states and scattering amplitudes. Following KMOC\,\cite{KMOC2019}, the wave packets are taken to be sufficiently narrow in momentum space that their central momenta can be identified with the classical incoming momenta, while remaining sufficiently localized in position space to distinguish the impact parameter.

For a physical observable represented by an operator $\mathbb{O}$, the change induced by scattering is defined as the difference between its outgoing and incoming expectation values. Writing $S=1+iT$ and using the unitarity condition $S^\dagger S=1$, one obtains
%%%%%%%%%%%%%%%%%%%%%%%%
\begin{align}\label{eq:kmoc_master_observable}
\langle\Delta\mathbb O\rangle
&=
\langle\psi|S^\dagger\mathbb O S|\psi\rangle
-
\langle\psi|\mathbb O|\psi\rangle
\nonumber\\
&=
i\langle\psi|[\mathbb O,T]|\psi\rangle
+
\langle\psi|T^\dagger[\mathbb O,T]|\psi\rangle .
\end{align}
%%%%%%%%%%%%%%%%%%%%%%%%
The first term is linear in the scattering amplitude, whereas the second is quadratic and contains contributions from intermediate on-shell states, which can be represented by the corresponding unitarity cuts. Depending on the observable of interest and the perturbative order considered, one or both terms may contribute to the classical result. Note that in the above, $\langle \Delta\mathbb O \rangle$ is operationally calculated solely with respect to the incoming state $\psi$, making this an in-in formalism.

The observables considered in this work correspond to different choices of $\mathbb O$ in eq.~\eqref{eq:kmoc_master_observable}. The linear impulse of particle $i$ is obtained by taking $\mathbb O=\mathbb P_i^\mu$, while its orbital angular impulse follows from $\mathbb O=\mathbb J_i^{\mu\nu}$. The radiated momentum is determined using $\mathbb O=\mathbb K^\mu$, the momentum operator associated with the massless scalar field. Since the incoming state contains no radiation, $\mathbb K^\mu|\psi\rangle=0$, and in this case the radiated momentum receives contributions only from the term quadratic in $T$.

The classical result is obtained by restoring the explicit dependence on $\hbar$ in the expressions for the observables at the integrand level and taking the classical limit $\hbar\rightarrow0$. To make all the $\hbar$ explicit, the momentum transfers associated with the massless mediator and the momenta of massless quanta are scaled as
%%%%%%%%%%%%%%%%%%%%%%%%
\begin{equation}\label{eq:kmoc_soft_scaling}
q^\mu=\hbar\bar q^\mu,
\qquad
k^\mu=\hbar\bar k^\mu,
\end{equation}
%%%%%%%%%%%%%%%%%%%%%%%%
where $\bar{q}^\mu$ and $\bar{k}^\mu$ are the associated wavenumbers, whereas the massive momenta and impact parameter are held fixed~\cite{KMOC2019}.  This prescription makes the $\hbar$-dependence of the amplitudes, phase-space measures, and on-shell constraints explicit, allowing the finite classical contributions to be identified systematically.

Also, the classical limit is taken such that the incoming wave packets become sharply peaked around the classical momenta $p_i^\mu=m_i u_i^\mu$, with $u_i^2=1$, while their relative momentum spread becomes negligible. Since the momentum transfer scales as $q^\mu=\hbar\bar q^\mu$, the shifted and unshifted wave functions coincide at leading order in the classical limit, so that $\phi_i^*(p_i+\hbar\bar q)\simeq\phi_i^*(p_i)$.

With the incoming state, observable prescription, and classical-limit scaling specified, the remaining input is supplied by the scattering amplitudes of the underlying theory. We now specialize this construction to scalar Yukawa theory.
%%%%%%%%%%%%%%%%%%%%%%%%%%%%%%%%%%%%%%%%%%%%%%%%%%%%%%%%%%%%%%%%%%%%%%%%
\subsection{Scalar Yukawa theory}
\label{subsec:scalar_yukawa_theory}
%%%%%%%%%%%%%%%%%%%%%%%%%%%%%%%%%%%%%%%%%%%%%%%%%%%%%%%%%%%%%%%%%%%%%%%%
We will consider a scalar Yukawa theory consisting of a massive complex scalar field $\psi$ coupled to a real, massless scalar field $\phi$. The complex scalar field describes the massive scattering particles, while the massless scalar $\phi$ mediates long-range interactions and forms the quanta of radiation in this theory. In units with $\hbar=1$, the theory is defined by
%%%%%%%%%%%%%%%%%%%%%%%%
\begin{equation}\label{eq:scalar_yukawa_lagrangian}
\mathcal{L}
=
\frac{1}{2}\partial_\mu\phi\,\partial^\mu\phi
+
\partial_\mu\psi^\dagger\partial^\mu\psi
-
M_\psi^2\psi^\dagger\psi
-
g\,\phi\,\psi^\dagger\psi .
\end{equation}
%%%%%%%%%%%%%%%%%%%%%%%%
Here, $M_\psi$ denotes the mass of the complex scalar field, and $g$ is the coupling constant, with mass dimension one in four spacetime dimensions with $\hbar=1$. The interaction preserves the global $U(1)$ symmetry of the complex scalar field, $\psi\rightarrow e^{i\alpha}\psi$, ensuring conservation of the corresponding charge. Since the interaction is non-derivative, the three-point vertex carries no explicit momentum dependence. This contrasts with scalar QED, for instance, where the scalar-photon vertex depends on the external momenta. Consequently, the Yukawa interaction leads to a comparatively simpler structure for the scattering and radiation amplitudes, with a distinct dependence on the masses and relative velocity of the interacting particles, while retaining the long-range dynamics associated with massless exchange.

The presence of a massless mediator introduces infrared subtleties in the description of asymptotic scattering states, analogous to those encountered in QED and gravity. In particular, the absence of a mass gap motivates a coherent soft dressing of asymptotic states. As recently emphasized in Ref.~\cite{Elkhidir2026}, such structures are not exclusive to gauge theories but can also arise in scalar theories through the factorization properties of soft radiation. We return to this aspect in Section~\Ref{sec:ang_mom_soft_dress}, where we examine the role of soft dressing in the classical scattering observables. 

At leading order (LO), elastic scattering is mediated by a scalar massless propagator proportional to $1/q^2$, where $q^\mu$ denotes the momentum transferred between the two massive particles. The long-range classical regime is characterized by small momentum transfer, corresponding to scattering at large impact parameters. Following the conventions of eq.~\eqref{eq:scalar_yukawa_lagrangian}, the propagators and cubic vertex are given by
%%%%%%%%%%%%%%%%%%%%%%%%
\begin{equation}\label{eq:scalar_yukawa_feynman_rules}
\psi:\quad
\frac{i}{p^2-M_\psi^2+i\epsilon},
\qquad
\phi:\quad
\frac{i}{q^2+i\epsilon},
\qquad
\phi\psi^\dagger\psi:\quad -ig .
\end{equation}
%%%%%%%%%%%%%%%%%%%%%%%%
These ingredients will solely determine the elastic and radiative amplitudes of interest to us. In particular, the Lagrangian contains no independent quartic contact interaction.

We consider the scattering of two equal-mass particles described by the complex scalar field, with incoming momenta parametrized as
%%%%%%%%%%%%%%%%%%%%%%%%
\begin{equation}\label{eq:scalar_yukawa_kinematics}
p_i^\mu=M_\psi u_i^\mu,
\qquad
u_i^2=1,
\qquad
\gamma\equiv u_1\cdot u_2,
\qquad
|\beta|=\sqrt{1-\frac{1}{\gamma^2}} \,,
\end{equation}
%%%%%%%%%%%%%%%%%%%%%%%%
where $u_i^\mu$ denotes the four-velocity of particle $i$, $\gamma$ is the relative Lorentz factor, and $\beta$ is the corresponding relative speed.

To establish the $\hbar$-power counting relevant for the classical limit, we restore the explicit $\hbar$-dependence of the coupling through the rescaling

%%%%%%%%%%%%%%%%%%%%%%%%
\begin{equation}\label{eq:scalar_yukawa_coupling_scaling}
g\longrightarrow\frac{g}{\sqrt{\hbar}} \,.
\end{equation}
%%%%%%%%%%%%%%%%%%%%%%%%
This is motivated by requiring the leading four-point tree amplitude to yield a finite, non-vanishing contribution to the LO impulse in the classical limit $(\hbar \to 0)$; as explicitly demonstrated in Section \ref{subsec:lo_linear_impulse}. The same scaling of the cubic scalar coupling, motivated by the analogous requirement that the leading term contributes in the classical limit ($\hbar \to 0$), has also been employed recently in \cite{bautista2026hiddensimplicityclassicallimit} to retain the leading classical contribution to the partial-wave phase shift, from which the classical scattering angle is subsequently extracted. Together with the momentum rescalings in eq.~\eqref{eq:kmoc_soft_scaling}, this convention organizes the perturbative expansion in powers of $\hbar$. 

Not every Feynman diagram at a given perturbative order contributes to the classical observables. This becomes apparent first at NLO, where we have diagrams like vacuum polarization and vertex correction, which have purely quantum contributions. For the NLO impulse considered in the next section, the long-range classical contribution is carried by the box and crossed-box Feynman diagrams together with the corresponding cut-box amplitude, whereas vertex and self-energy corrections are suppressed by positive powers of $\hbar$. We will make this separation explicit when discussing the NLO impulse.

With these conventions, the coupling expansion organizes the different contributions. The tree-level four-point amplitude at $\mathcal{O}(g^2)$ determines the leading elastic impulse. At NLO or $\mathcal{O}(g^4)$, the impulse receives contributions from the one-loop four-point amplitude together with the elastic intermediate-state contribution arising from the term quadratic in $T$. Real scalar emission first appears through the tree-level five-point amplitude at $\mathcal{O}(g^3)$; since the radiated momentum is quadratic in the emission amplitude, its leading contribution therefore begins at $\mathcal{O}(g^6)$. The linear and orbital angular impulses will be determined according to the same perturbative expansion.

For convenience, we will factor out the overall coupling dependence ($g\hbar^{-1/2}$), including the explicit powers of \(\hbar\), and denote the remaining kinematic parts of the amplitudes by barred quantities. Thus, for the amplitudes relevant to our calculations,
%%%%%%%%%%%%%%%%%%%%%%%%
\begin{equation}
\label{eq:scalar_yukawa_reduced_amplitudes}
\mathcal{A}_4^{(0)}=g^2\hbar^{-1}\bar{\mathcal{A}}_4^{(0)},
\qquad
\mathcal{A}_4^{(1)}=g^4\hbar^{-2}\bar{\mathcal{A}}_4^{(1)},
\qquad
\mathcal{A}_5^{(0)}=g^3\hbar^{-3/2}\bar{\mathcal{A}}_5^{(0)} \,.
\end{equation}
%%%%%%%%%%%%%%%%%%%%%%%%
Here, the subscripts denote the number of external particles, while the superscripts indicate the loop order. This convention will be used throughout our calculations.

Having established the kinematics and perturbative conventions, we now turn to the explicit computation of the classical observables, beginning with the linear impulse.

%%%%%%%%%%%%%%%%%%%%%%%%%%%%%%%%%%%%%%%%%%%%%%%%%%%%%%%%%%%%%%%%%%%%%%%%%%%%
\section{Linear Impulse}
\label{sec:linimp}
We begin our analysis by calculating the linear impulse imparted to particle~1 in the scalar Yukawa theory. This provides the simplest non-trivial classical observable in the KMOC framework. The linear impulse measures the net change in the asymptotic four-momentum of the particle. The expectation value for the linear impulse is given by the difference between outgoing and incoming expectation values of the momentum operator for particle 1, written as

%%%%%%%%%%%%%%%%%%%%%%%%
\begin{equation}\label{eq:Lin_Imp} 
   \langle \Delta p_1^\mu \rangle =\langle \mathbb{P}_1^\mu\rangle_{\rm out}-
    \langle \mathbb{P}_1^\mu\rangle_{\rm in}.
\end{equation}
%%%%%%%%%%%%%%%%%%%%%%
Using the general expression for the change of an observable given in eq.~\eqref{eq:kmoc_master_observable}, the impulse can be decomposed into contributions linear and quadratic in the transition matrix $T$,
%%%%%%%%%%%%%%%%%%%%%%
\begin{align}
\label{eq:lin_imp_T_form} 
\langle \Delta p^{\mu}_1 \rangle &= \langle \psi \vert{}i [\mathbb{P}^{\mu}_1,T]\vert{}\psi \rangle + \langle \psi \vert{}T^\dagger[\mathbb{P}^{\mu}_1,T]\vert{}\psi \rangle \;\nonumber \\ &\equiv \mathcal{I}^{\mu}_{amp}+\mathcal{I}^{\mu}_{1,cut} \;, 
\end{align}
%%%%%%%%%%%%%%%%%%%%%%
where $\mathcal{I}^{\mu}_{amp}$ is determined directly by the scattering amplitude, while $\mathcal{I}^{\mu}_{cut}$  involves a sum over intermediate on-shell states and can be represented by the corresponding unitarity cuts. The latter becomes relevant beyond leading order, where its contributions must be combined with loop amplitudes present in the first term to obtain the final classical impulse at a particular order. This decomposition is particularly crucial for contributions that are individually singular in $\hbar$, in the classical limit, but cancel in the final sum.

Substituting the incoming wave-packet state introduced in eq.~\eqref{eq:kmoc_initial_state} and inserting complete sets of on-shell asymptotic states, the two contributions can be written directly in terms of scattering amplitudes\,\cite{KMOC2019}. For the term linear in $T$, one obtains
%%%%%%%%%%%%%%%%%%%%%%
\begin{align}
\label{eq:Imu_1_form}
\mathcal{I}^{\mu}_{amp} &= \int d\Phi(p_1)\, d\Phi(p_2) \, \hat{d}^4 q \, \hat{\delta}(2p_1 \cdot q + q^2) \hat{\delta}(2p_2 \cdot q - q^2) \Theta(p^0_1+q^0) \Theta(p^0_2-q^0) \nonumber \\
&\quad \times e^{-ib \cdot q/\hbar}\phi_1(p_1)\phi_2(p_2)\phi^*_1(p_1+q)\phi^*_2(p_2-q) \, i q^{\mu} \mathcal{A}(p_1,p_2 \rightarrow p_1+q,p_2-q) \,.
\end{align}
%%%%%%%%%%%%%%%%%%%%%%
Here, $q^\mu \equiv p_1^{\prime\mu}-p_1^\mu=p_2^\mu-p_2^{\prime\mu}$ denotes the momentum mismatch between the momenta appearing in the incoming wave function and its conjugate. Although $q^\mu$ enters the impulse integrand in  eq.~\eqref{eq:Imu_1_form}, it should not be identified with the physical impulse, which is obtained only after performing the phase-space integrations and combining the relevant contributions.

Similarly, the contribution quadratic in $T$ is obtained by inserting a complete set of intermediate states containing the two massive particles together with an arbitrary additional state $X$,
%%%%%%%%%%%%%%%%%%%%%%
\begin{align}
\label{eq:Imu_2_form}
\mathcal{I}^{\mu}_{1,cut} &= \sum_{X} \int \prod_{i=1,2} d\Phi(p_i) \, \hat{d}^4 w_i\, \hat{d}^4q \, \hat{\delta}(2p_i \cdot w_i+w_i^2) \Theta(p^0_i+w^0_i)  \hat{\delta}(2p_1 \cdot q+q^2) \hat{\delta}(2p_2 \cdot q - q^2) \nonumber \\
&\quad \times\Theta(p^0_1+q^0) \Theta(p^0_2-q^0)  \phi_1(p_1) \phi_2(p_2) \phi^*_1(p_1+q) \phi^*_2(p_2-q)  \hat{\delta}^{(4)}(w_1+w_2+r_X)e^{-i b \cdot q/\hbar}\nonumber \\
&\quad \times  w^{\mu}_1\,  \mathcal{A}(p_1,p_2 \rightarrow p_1+w_1,p_2+w_2, r_X)  \mathcal{A}^*(p_1+q,p_2-q \rightarrow p_1+w_1,p_2+w_2, r_X) \,,
\end{align}
%%%%%%%%%%%%%%%%%%%%%%
where $w_i^\mu=r_i^\mu-p_i^\mu$ denotes the momentum transfer between the $i$-th massive particle, while $r_X^\mu$ is the total momentum carried by the additional state $X$. The sum over $X$ includes the corresponding on-shell phase-space integrations and allows for states containing none (henceforth, denoted $\varnothing$) or additional particles. In both eqs.\,\eqref{eq:Imu_1_form} and \eqref{eq:Imu_2_form}, $\mathcal{A}$ denotes the scattering amplitude with the overall momentum-conserving delta function removed. The factor $w_1^\mu$ weights the intermediate-state contributions by the momentum change of particle 1, giving $\mathcal{I}^{\mu}_{cut}$ the structure of a momentum-weighted unitarity cut.

We now specialize these expressions to the scalar Yukawa theory and evaluate the impulse perturbatively in the coupling $g$. Since each Yukawa interaction vertex contributes one power of $g$, the elastic tree-level amplitude begins at $\mathcal{O}(g^2)$, so the LO impulse arises solely from $\mathcal{I}^{\mu}_{amp}$. At NLO, $\mathcal{O}(g^4)$, both terms in eq.~\eqref{eq:lin_imp_T_form} contribute--- $\mathcal{I}^{\mu}_{amp}$ contains the one-loop four-point amplitude, while $\mathcal{I}^{\mu}_{cut}$ receives the elastic two-particle cut contribution from the product of two tree-level amplitudes, corresponding to $X=\varnothing$. Contributions involving additional massless scalar quanta enter at higher perturbative orders and are discussed in the radiative sector.

\subsection{Leading-order linear impulse}
%%%%%%%%%%%%%%%%%%%%%%
\label{subsec:lo_linear_impulse}
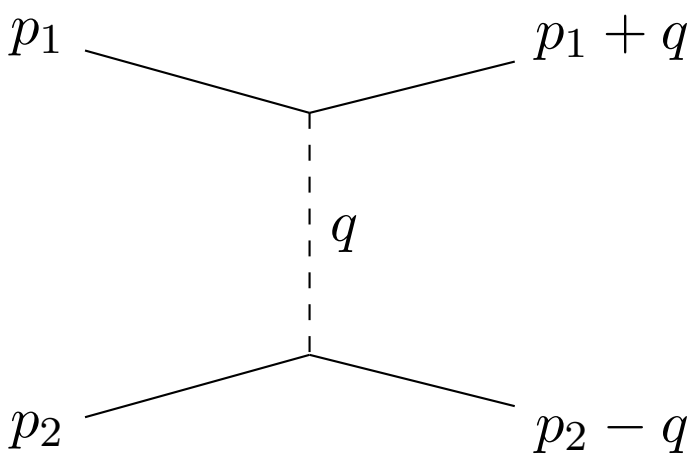
\begin{figure}[htbp]
\centering
% t-channel
\begin{tikzpicture}[baseline={(current bounding box.center)}]
\begin{feynman}
  \vertex (i1) at (-1.8, 1.3) {$p_1$};
  \vertex (i2) at (-1.8, -1.3) {$p_2$};
  \vertex (v1) at (0, 0.8);
  \vertex (v2) at (0, -0.8);
  \vertex (o1) at (2, 1.3) {$p_1 + q$};
  \vertex (o2) at (2, -1.3) {$p_2 - q$};

  \diagram* {
    (i1) -- [plain] (v1) -- [plain] (o1),
    (i2) -- [plain] (v2) -- [plain] (o2),
    (v1) -- [dashed, edge label=$q$] (v2),
  };
\end{feynman}
\end{tikzpicture}
\caption{Tree-level four-point diagram contributing to the leading-order linear impulse. The exchanged massless scalar carries momentum $q$.}
\label{fig:tree_level}
\end{figure}
%%%%%%%%%%%%%%%%%%%%%%
At leading order ($\mathcal{O}(g^2)$) in the scalar coupling $g$, elastic scattering proceeds through the exchange of a single massless scalar, as illustrated in Fig.\,\ref{fig:tree_level}. Since the four-point amplitude already starts at $\mathcal{O}(g^2)$, only the term linear in $T$, $\mathcal{I}^{\mu}_{amp}$ in eq.~\eqref{eq:lin_imp_T_form} contributes at this order. Restricting eq.~\eqref{eq:Imu_1_form} to the tree-level contribution, the LO linear impulse is given by
%%%%%%%%%%%%%%%%%%%%%%%%
\begin{align}\label{eq:LO_imp_before_scaling}
\Delta p_1^{\mu,(0)} &= \int d\Phi(p_1)d\Phi(p_2)\,\hat{d}^4q\,\hat{\delta}(2p_1\cdot q +q^2)\hat{\delta}(2p_{2}\cdot q-q^{2})\Theta(p_1^0+q^0)\Theta(p_2^0-q^0)\nonumber\\
&\quad\times e^{-ib\cdot q/\hbar}\phi_1(p_1)\phi_2(p_2)\phi_1^*(p_1+q)\phi_2^*(p_2-q)\,iq^\mu\mathcal{A}^{(0)}(p_1,p_2\rightarrow p_1+q,p_2-q)\;.
\end{align}
%%%%%%%%%%%%%%%%%%%%%%%%
To extract the classical contribution, we apply the $\hbar$-scaling prescription of eq.~\eqref{eq:kmoc_soft_scaling}, writing $q^\mu=\hbar\bar q^\mu$ while keeping the incoming massive momenta $p_i^\mu$ fixed. At leading order in $\hbar$, the shifted wave functions reduce to their unshifted counterparts, $\phi_i(p_i\pm\hbar\bar q)\simeq\phi_i(p_i)$, and the positive-energy constraints approach unity, $\Theta(p_i\pm \hbar \bar{q}^0)\rightarrow 1$. The integration measure contributes a factor $\hbar^4$, while the two on-shell delta functions contribute factors of $\hbar^{-2}$, respectively, and the momentum insertion $q^\mu$ supplies one additional power of $\hbar$. Collecting these factors, the leading contribution becomes
%%%%%%%%%%%%%%%%%%%%%%%%
\begin{align}\label{eq:LO_imp}
\Delta p_1^{\mu,(0)} &= i\hbar^3\int d\Phi(p_1)d\Phi(p_2)\,|\phi_1(p_1)|^2|\phi_2(p_2)|^2\int\hat{d}^4\bar q\,\hat{\delta}(2\bar q\cdot p_1)\hat{\delta}(2\bar q\cdot p_2)\nonumber\\
&\quad\times e^{-ib\cdot\bar q}\,\bar q^\mu\mathcal{A}^{(0)}(p_1,p_2\rightarrow p_1+\hbar\bar q,p_2-\hbar\bar q)\;.
\end{align}
%%%%%%%%%%%%%%%%%%%%%%%%
Using the coupling scaling $g\rightarrow g/\sqrt{\hbar}$ introduced in the previous section, the four-point amplitude associated with Fig.\,\ref{fig:tree_level} is given by
%%%%%%%%%%%%%%%%%%%%%%%%
\begin{equation}\label{eq:LO_amp}
\mathcal{A}^{(0)}(p_1,p_2\rightarrow p_1+\hbar\bar q,p_2-\hbar\bar q)=\frac{(-ig)^2}{\hbar}\frac{1}{\hbar^2\bar q^2}.
\end{equation}
%%%%%%%%%%%%%%%%%%%%%%%%
The resulting $\hbar^{-3}$ dependence of the tree amplitude precisely cancels the explicit $\hbar^3$ in eq.~\eqref{eq:LO_imp}, yielding a finite classical contribution,
%%%%%%%%%%%%%%%%%%%%%%%%
\begin{align}\label{eq:LO_imp_with_amp}
\Delta p_1^{\mu,(0)} &=-i g^2 \int d\Phi(p_1) d\Phi(p_2)\, |\phi_1(p_1)|^2\, |\phi_2(p_2)|^2\, \hat{d}^4\bar{q}\, \hat{\delta}(2\bar{q}\cdot p_1) \hat{\delta}(2\bar{q} \cdot p_2) e^{-ib \cdot \bar{q}} \frac{\bar{q}^{\mu}}{\bar{q}^2}.
\end{align}
%%%%%%%%%%%%%%%%%%%%%%%%
In the classical limit, the incoming wave packets become sharply localized around $p_i^\mu=M_\psi u_i^\mu$, with $u_i^2=1$. Evaluating the slowly varying kinematic factors at these classical momenta and simplifying the on-shell constraints, we obtain
%%%%%%%%%%%%%%%%%%%%%%%%
\begin{equation}\label{eq:LO_imp_velocity}
\Delta p_1^{\mu,(0)}=-\frac{ig^2}{4M_\psi^2}\int\hat{d}^4\bar q\,\hat{\delta}(u_1\cdot\bar q)\hat{\delta}(u_2\cdot\bar q)e^{-ib\cdot\bar q}\frac{\bar q^\mu}{\bar q^2}.
\end{equation}
%%%%%%%%%%%%%%%%%%%%%%%%
To evaluate the above integral, we work in the rest frame of particle~2 and choose the incoming motion of particle 1 along the $z$-axis, $u_2^\mu=(1,0,0,0)$ and $u_1^\mu=\gamma(1,0,0,\beta)$ with $\gamma^2(1-\beta^2)=1$. The leading-order on-shell delta functions then impose $\bar q^0=\bar q^3=0$, restricting the momentum transfer to the plane transverse to the incoming trajectories. Performing the $\bar q^0$ and $\bar q^3$ integrations, we obtain
%%%%%%%%%%%%%%%%%%%%%%%%
\begin{equation}\label{eq:LO_imp_transverse}
\Delta p_1^{\mu,(0)}=\frac{ig^2}{4M_\psi^2\gamma|\beta|}\int\frac{d^2\bar{\mathbf q}_\perp}{(2\pi)^2}\,e^{i\mathbf b\cdot\bar{\mathbf q}_\perp}\frac{\bar q^\mu}{\bar{\mathbf q}_\perp^2}.
\end{equation}
%%%%%%%%%%%%%%%%%%%%%%%%
The remaining two-dimensional Fourier transform is directed along the impact parameter. Evaluating it in polar coordinates gives the leading classical impulse
%%%%%%%%%%%%%%%%%%%%%%%%
\begin{equation}\label{eq:final_LO_imp}
\Delta p_1^{\mu,(0)}=\frac{g^2}{8\pi M_\psi^2\gamma|\beta|}\frac{b^\mu}{b^2}=-\frac{g^2}{8\pi M_\psi^2\sqrt{\gamma^2-1}}\frac{b^\mu}{|\mathbf{b}|^2}.
\end{equation}
%%%%%%%%%%%%%%%%%%%%%%%%
The resulting impulse, eq.~\eqref{eq:final_LO_imp}, is proportional to the impact parameter and is therefore transverse to the incoming four-momenta. Its magnitude falls as $1/\sqrt{-b^2}=1/|\mathbf b|$, reflecting the long-range nature of the interaction mediated by the massless scalar. For the equal-mass system considered here, the impulse also scales as $g^2/M_\psi^2$, indicating that, at fixed coupling and relative velocity, the momentum transferred during scattering decreases with increasing particle mass.

It is instructive to compare the result with the LO linear impulse in scalar QED. Although both theories exhibit the same impact-parameter dependence, their mass and relative-velocity dependences differ. In scalar QED, the derivative coupling of the photon to the massive scalars introduces a factor proportional to $p_1\cdot p_2$ in the four-point amplitude, which cancels the mass dependence arising from the on-shell constraints and introduces an additional factor of $\gamma$ in the numerator in the expression of the classical LO impulse. In contrast, the non-derivative Yukawa vertex carries no such momentum dependence, leaving an explicit $1/M_\psi^2$ factor and a relative-velocity dependence proportional to $(\gamma^2-1)^{-1/2}$. Consequently, while both impulses exhibit the same inverse-velocity enhancement in the non-relativistic limit, their behavior differs at relativistic velocities: the scalar Yukawa impulse decreases as $1/\gamma$, whereas the scalar-QED impulse approaches a finite value as $\gamma\to\infty$, at fixed couplings and impact parameter.

The LO result is determined entirely by single-scalar exchange. At NLO, $\mathcal{O}(g^4)$, the classical impulse receives contributions from both the one-loop four-point amplitude and the corresponding elastic unitarity cut. Their combination is necessary to cancel terms that are individually singular in the $\hbar\to 0$ limit and isolate the finite classical contribution. We examine these contributions in the following subsection.
%%%%%%%%%%%%%%%%%%%%%%%%%%%%%%%%%%%%%%%%%%%%%%%%%%%%
\subsection{Next-to-leading-order linear impulse}
\label{subsec:nlo_linear_impulse}
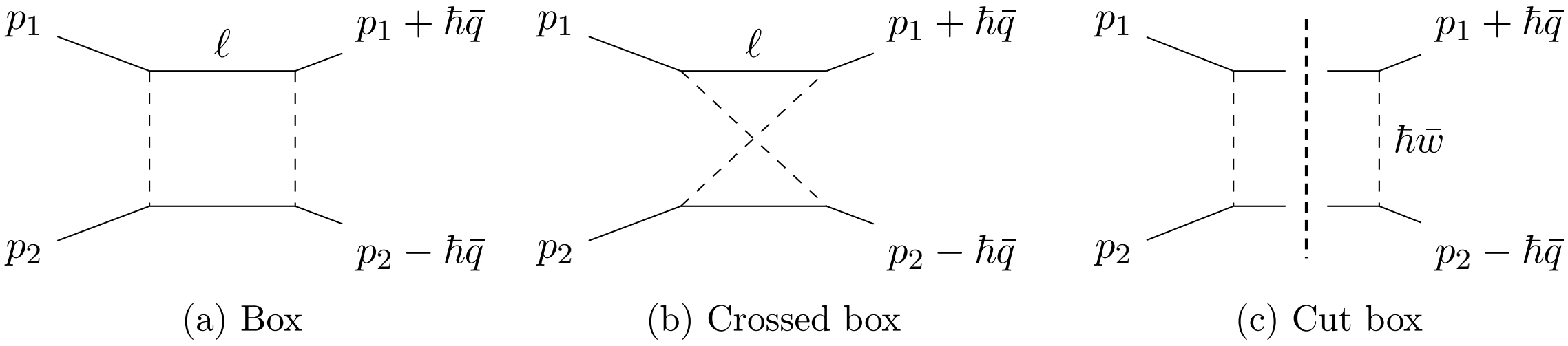
\begin{figure}[t]
\centering%------------------------------------------------
% (a) Box
%------------------------------------------------
\begin{minipage}[c]{0.31\textwidth}
\centering
\begin{tikzpicture}[baseline={(current bounding box.center)}]
\begin{feynman}
    \vertex (i1) at (-1.2,1.1) {$p_1$};
    \vertex (i2) at (-1.2,-1.1) {$p_2$};
    \vertex (a) at (0,0.65);
    \vertex (b) at (0,-0.65);
    \vertex (c) at (1.4,0.65);
    \vertex (d) at (1.4,-0.65);
    \vertex (f1) at (2.6,1.1) {$p_1+\hbar\bar q$};
    \vertex (f2) at (2.6,-1.1) {$p_2-\hbar\bar q$};

    \diagram*{
        (i1) -- [plain] (a) -- [plain, edge label=$\ell$] (c) -- [plain] (f1),
        (i2) -- [plain] (b) -- [plain] (d) -- [plain] (f2),
        (a) -- [dashed] (b),
        (c) -- [dashed] (d),
    };
\end{feynman}
\end{tikzpicture}

\vspace{0.15cm}
{\small (a) Box}
\end{minipage}
\hfill
%------------------------------------------------
% (b) Crossed box
%------------------------------------------------
\begin{minipage}[c]{0.31\textwidth}
\centering
\begin{tikzpicture}[baseline={(current bounding box.center)}]
\begin{feynman}
    \vertex (i1) at (-1.2,1.1) {$p_1$};
    \vertex (i2) at (-1.2,-1.1) {$p_2$};
    \vertex (a) at (0,0.65);
    \vertex (b) at (0,-0.65);
    \vertex (c) at (1.4,0.65);
    \vertex (d) at (1.4,-0.65);
    \vertex (f1) at (2.6,1.1) {$p_1+ \hbar\bar q$};
    \vertex (f2) at (2.6,-1.1) {$p_2-\hbar\bar q$}; 

    \diagram*{
        (i1) -- [plain] (a) -- [plain, edge label=$\ell$] (c) -- [plain] (f1),
        (i2) -- [plain] (b) -- [plain] (d) -- [plain] (f2),
        (a) -- [dashed] (d),
        (b) -- [dashed] (c),
    };
\end{feynman}
\end{tikzpicture}

\vspace{0.15cm}
{\small (b) Crossed box}
\end{minipage}
\hfill
%------------------------------------------------
% (c) Elastic two-particle cut
%------------------------------------------------
\begin{minipage}[c]{0.34\textwidth}
\centering
\begin{tikzpicture}[baseline={(current bounding box.center)}]
\begin{feynman}
    \vertex (i1) at (-1.5,1.1) {$p_1$};
    \vertex (i2) at (-1.5,-1.1) {$p_2$};

    \vertex (a) at (-0.35,0.65);
    \vertex (b) at (-0.35,-0.65);
    \vertex (c) at (1.05,0.65);
    \vertex (d) at (1.05,-0.65);

    % split points for the upper and lower cut lines
    \vertex (uL) at (0.15,0.65);
    \vertex (uR) at (0.55,0.65);
    \vertex (lL) at (0.15,-0.65);
    \vertex (lR) at (0.55,-0.65);

    \vertex (f1) at (2.2,1.1) {$p_1+\hbar\bar q$};
    \vertex (f2) at (2.2,-1.1) {$p_2-\hbar\bar q$};

    \diagram*{
        % external legs
        (i1) -- [plain] (a),
        (i2) -- [plain] (b),
        (c) -- [plain] (f1),
        (d) -- [plain] (f2),

        % exchanged scalars
        (a) -- [dashed] (b),
        (c) -- [dashed, edge label=$\hbar\bar w$] (d),

        % cut massive lines, split into two pieces
        (a) -- [plain] (uL),
        (uR) -- [plain] (c),

        (b) -- [plain] (lL),
        (lR) -- [plain] (d),
    };

    % unitarity cut line through the gap
    \draw[densely dashed, thick] (0.35,1.15) -- (0.35,-1.15);
\end{feynman}
\end{tikzpicture}

\vspace{0.15cm}
{\small (c) Cut box}
\end{minipage}

\caption{One-loop and elastic-cut topologies contributing to the next-to-leading-order classical linear impulse. The box and crossed-box diagrams contribute through the one-loop four-point amplitude in $\mathcal{I}^{\mu}_{amp}$, while the elastic two-particle cut originates from the quadratic term $\mathcal{I}^{\mu}_{cut}$.}
\label{fig:nlo_contributing_topologies}
\end{figure}

At NLO, $\mathcal{O}(g^4)$, both terms in eq.~\eqref{eq:lin_imp_T_form} are seen to contribute to the classical impulse. The term $\mathcal{I}^{\mu}_{amp}$ receives the one-loop four-point amplitude, while \(\mathcal{I}_{cut}^\mu\) involves the elastic two-particle unitarity cut arising from the product of two tree-level amplitudes. Among the one-loop topologies, only the box and crossed-box diagrams are seen to contribute to the classical limit, while vertex and self-energy corrections furnish purely quantum contributions. The relevant diagrams are illustrated in Fig.~\ref{fig:nlo_contributing_topologies}.

Factoring out the overall coupling dependence and implementing the classical momentum scaling, the NLO impulse takes the form
%%%%%%%%%%%%%%%%%%%%%%%%
\begin{equation}\label{eq:nlo_imp}
\Delta p_1^{\mu,(1)}=ig^4\int d\Phi(p_1)d\Phi(p_2)\,|\phi_1(p_1)|^2|\phi_2(p_2)|^2\int\hat{d}^4\bar q\,\hat{\delta}(2p_1\cdot\bar q)\hat{\delta}(2p_2\cdot\bar q)e^{-ib\cdot\bar q}\mathcal{I}_{\rm cl}^{\mu,(1)}.
\end{equation}
%%%%%%%%%%%%%%%%%%%%%%%%
where the impulse kernel $\mathcal{I}^{\mu,(1)}_{cl}$ is defined by
%%%%%%%%%%%%%%%%%%%%%%%%
\begin{align}\label{eq:nlo_imp_kernel}
\mathcal{I}_{\rm cl}^{\mu,(1)} &\equiv \hbar\bar q^\mu\bar{\mathcal A}^{(1)}(p_1,p_2\rightarrow p_1+\hbar\bar q,p_2-\hbar\bar q)\nonumber\\
&\quad-i\hbar^3\int\hat{d}^4\bar w\,\hat{\delta}(2p_1\cdot\bar w+\hbar\bar w^2)\hat{\delta}(2p_2\cdot\bar w-\hbar\bar w^2)\bar w^\mu\nonumber\\
&\qquad\times\bar{\mathcal A}^{(0)}(p_1,p_2\rightarrow p_1+\hbar\bar w,p_2-\hbar\bar w)\nonumber\\
&\qquad\times\bar{\mathcal A}^{(0)*}(p_1+\hbar\bar q,p_2-\hbar\bar q\rightarrow p_1+\hbar\bar w,p_2-\hbar\bar w).
\end{align}
%%%%%%%%%%%%%%%%%%%%%%%%
Here, the barred amplitudes are defined by factoring out the overall coupling and $\hbar$ dependence, as specified in eq.~\eqref{eq:scalar_yukawa_reduced_amplitudes}. The two terms in eq.~\eqref{eq:nlo_imp_kernel} arise from the one-loop four-point amplitude and the elastic two-particle unitarity cut, respectively. At NLO, no additional scalar quantum is produced, so that $X=\varnothing$ and the intermediate state consists only of the two massive particles, giving the elastic two-particle cut. As stated before, the contributing one-loop and cut topologies are shown in Fig.\,\ref{fig:nlo_contributing_topologies}. Although these contributions originate from different terms in the KMOC expansion, they must be combined to obtain a finite classical impulse, as terms individually singular in the $\hbar\to0$ limit cancel in their sum. We therefore analyse the box, crossed-box, and elastic-cut contributions in turn, first extracting their explicit expressions after $\hbar$ scaling and then combining different terms to obtain the finite NLO impulse.
%%%%%%%%%%%%%%%%%%%%%%%%
%%%%%%%%%%%%%%%%%%%%%%%%

\subsubsection*{Box and crossed-box}
\label{subsubsec:nlo_box}
We first consider the one-loop contribution arising from the box and crossed-box diagrams shown in Fig.\,\ref{fig:nlo_contributing_topologies}(a) and Fig.\,\ref{fig:nlo_contributing_topologies}(b). For the box topology, choosing the loop momentum $\ell^\mu$ as indicated in Fig.\,\ref{fig:nlo_contributing_topologies}(a) and factoring out the overall coupling dependence, the corresponding scalar integral reads
%%%%%%%%%%%%%%%%%%%%%%%%
\begin{equation}\label{eq:nlo_box_integral}
i\mathcal{B}_{\Box}\equiv\int\hat{d}^4\ell\,
\frac{1}{
\ell^2(\ell-q)^2
\left((p_1+\ell)^2-M_\psi^2+i\epsilon\right)
\left((p_2-\ell)^2-M_\psi^2+i\epsilon\right)
}\;.
\end{equation}
%%%%%%%%%%%%%%%%%%%%%%%%
To extract the classical contribution, we again rescale the momenta associated with the massless particle to their wavenumber as $q^\mu=\hbar\bar q^\mu$ and $\ell^\mu=\hbar\bar\ell^\mu$, while keeping the external massive momenta,  $p_i^\mu$, fixed. The on-shell conditions for the outgoing massive particles, $(p_1+q)^2=M_\psi^2$ and $(p_2-q)^2=M_\psi^2$, imply $p_1\cdot\bar q=-\hbar \bar q^2 /2 $ and $p_2\cdot\bar q=\hbar\bar q^2/2$. Under this rescaling, the two massless propagators scale as $\hbar^{-4}$, while the two massive propagators together contribute an additional $\hbar^{-2}$. Combining these factors with the $\hbar^4$ from the integration measure gives an overall $\hbar^{-2}$ scaling for the box integral in eq.~\eqref{eq:nlo_box_integral}. It can therefore be written as
%%%%%%%%%%%%%%%%%%%%%%%%
\begin{equation}\label{eq:nlo_box_rescaled}
\mathcal{B}_{\Box}=-\frac{i}{\hbar^2}\int\hat{d}^4\bar\ell\,
\frac{1}{
\bar\ell^2(\bar\ell-\bar q)^2
\left(2p_1\cdot\bar\ell+\hbar\bar\ell^2+i\epsilon\right)
\left(-2p_2\cdot\bar\ell+\hbar\bar\ell^2+i\epsilon\right)
}\;.
\end{equation}
%%%%%%%%%%%%%%%%%%%%%%%%
We now expand the box integral in eq.~\eqref{eq:nlo_box_rescaled} as a Laurent series in $\hbar$ about the classical limit $\hbar\rightarrow0$. Keeping the terms that contribute to the classical impulse, we find
%%%%%%%%%%%%%%%%%%%%%%%%
\begin{align}\label{eq:nlo_box_expansion}
\mathcal{B}_{\Box}&=\mathcal{B}_{\Box,-1}+\mathcal{B}_{\Box,0}+\mathcal{O}(\hbar^0),\nonumber\\
\mathcal{B}_{\Box,-1}&=\frac{i}{4\hbar^2}\int\hat{d}^4\bar\ell\,
\frac{1}{
\bar\ell^2(\bar\ell-\bar q)^2
\left(p_1\cdot\bar\ell+i\epsilon\right)
\left(p_2\cdot\bar\ell-i\epsilon\right)
},\nonumber\\
\mathcal{B}_{\Box,0}&=\frac{i}{8\hbar}\int\hat{d}^4\bar\ell\,
\frac{
p_1\cdot\bar\ell-p_2\cdot\bar\ell+2i\epsilon
}{
(\bar\ell-\bar q)^2
\left(p_1\cdot\bar\ell+i\epsilon\right)^2
\left(p_2\cdot\bar\ell-i\epsilon\right)^2
}\;.
\end{align}
%%%%%%%%%%%%%%%%%%%%%%%%
We next consider the crossed-box topology in Fig.\,\ref{fig:nlo_contributing_topologies}(b). With the same loop-momentum convention, its contribution is
%%%%%%%%%%%%%%%%%%%%%%%%
\begin{equation}\label{eq:nlo_crossed_box_integral}
i\mathcal{B}_{\times}\equiv \int\hat{d}^4\ell\,
\frac{1}{
\ell^2(\ell-q)^2
\left[(p_1+\ell)^2-M_\psi^2+i\epsilon\right]
\left[(p_2-\ell+q)^2-M_\psi^2+i\epsilon\right]
}\;.
\end{equation}
%%%%%%%%%%%%%%%%%%%%%%%%
Applying the same momentum rescaling and Laurent expanding in powers of $\hbar$, we find
%%%%%%%%%%%%%%%%%%%%%%%%
\begin{align}\label{eq:nlo_crossed_box_expansion}
\mathcal{B}_{\times}&=\mathcal{B}_{\times,-1}+\mathcal{B}_{\times,0}+\mathcal{O}(\hbar^0),\nonumber\\
\mathcal{B}_{\times,-1}&=-\frac{i}{4\hbar^2}\int\hat{d}^4\bar\ell\,
\frac{1}{
\bar\ell^2(\bar\ell-\bar q)^2
\left(p_1\cdot\bar\ell+i\epsilon\right)
\left(p_2\cdot\bar\ell+i\epsilon\right)
},\nonumber\\
\mathcal{B}_{\times,0}&=\frac{i}{8\hbar}\int\hat{d}^4\bar\ell\,
\frac{
\bar\ell^2\left(p_1\cdot\bar\ell+p_2\cdot\bar\ell+2i\epsilon\right)
-2(p_1\cdot\bar\ell)(\bar\ell\cdot\bar q)
-2i\epsilon\,\bar\ell\cdot\bar q
}{
\bar\ell^2(\bar\ell-\bar q)^2
\left(p_1\cdot\bar\ell+i\epsilon\right)^2
\left(p_2\cdot\bar\ell+i\epsilon\right)^2
}\;.
\end{align}
%%%%%%%%%%%%%%%%%%%%%%%%
The box and crossed-box contributions therefore contain terms with two distinct powers of $\hbar$. The leading terms, $\mathcal{B}_{\Box,-1}$ and $\mathcal{B}_{\times,-1}$, generate superclassical contributions proportional to $\hbar^{-1}$ in the impulse kernel after multiplication by the explicit factor $\hbar\bar q^\mu$ in eq.~\eqref{eq:nlo_imp_kernel}. In contrast, $\mathcal{B}_{\Box,0}$ and $\mathcal{B}_{\times,0}$ contribute at $\hbar^0$, corresponding to the finite classical impulse. The superclassical terms do not cancel within the one-loop contribution alone; their cancellation requires the inclusion of the elastic unitarity cut, which we evaluate next. 
%%%%%%%%%%%%%%%%%%%%%%%%%%%%%%%%%%%%%%%%%%%%%%%%
\subsubsection*{Cut-box }
\label{subsubsec:nlo_cut_box}
We now consider the contribution quadratic in the transition matrix, $\mathcal{I}^{\mu}_{cut}$, arising from the elastic two-particle intermediate state at NLO. This corresponds to the cut-box topology shown in Fig.\,\ref{fig:nlo_contributing_topologies}(c). To see the explicit cancellation with box and crossed-box superclassical terms, we define the cut-box contribution $\slashed{B}^{\mu}$ through $\left.\mathcal{I}_{\rm cl}^{\mu,(1)}\right|_{\rm cut} \equiv \hbar\,\slashed{B}^{\mu},$ and therefore we  write
%%%%%%%%%%%%%%%%%%%%%%%
\begin{align}\label{eq:nlo_cut_box_definition}
\slashed{B}^{\mu}
&\equiv -i\hbar^2\int\hat{d}^4\bar w\,
\bar w^\mu\,
\hat{\delta}(2p_1\cdot\bar w+\hbar\bar w^2)
\hat{\delta}(2p_2\cdot\bar w-\hbar\bar w^2)\nonumber\\
&\quad\times
\bar{\mathcal A}^{(0)}(p_1,p_2\rightarrow p_1+\hbar\bar w,p_2-\hbar\bar w)\,
\bar{\mathcal A}^{(0)*}(p_1+\hbar\bar q,p_2-\hbar\bar q
\rightarrow p_1+\hbar\bar w,p_2-\hbar\bar w)\;.
\end{align}
%%%%%%%%%%%%%%%%%%%%%%%%
The two tree-level amplitudes appearing in eq.~\eqref{eq:nlo_cut_box_definition} are sewn across the unitarity cut by integrating over the on-shell intermediate momenta $p_1+\hbar\bar w$ and $p_2-\hbar\bar w$. The factor $\bar w^\mu$ weights the cut contribution by the momentum transferred to particle 1 in the intermediate state. Substituting the scalar-exchange tree amplitudes, their product introduces the two massless propagators, yielding
%%%%%%%%%%%%%%%%%%%%%%%%
\begin{equation}\label{eq:nlo_cut_box_integral}
\slashed{B}^{\mu}
=-\frac{i}{\hbar^2}\int\hat{d}^4\bar w\,
\frac{\bar w^\mu\,
\hat{\delta}(2p_1\cdot\bar w+\hbar\bar w^2)
\hat{\delta}(2p_2\cdot\bar w-\hbar\bar w^2)}
{\bar w^2(\bar w-\bar q)^2}\;.
\end{equation}
%%%%%%%%%%%%%%%%%%%%%%%%
To identify the superclassical and classical contributions, we expand the on-shell delta functions in powers of $\hbar$. In particular, expanding each delta function about $\hbar=0$ gives the following expression
%%%%%%%%%%%%%%%%%%%%%%%%
\begin{align}\label{eq:nlo_cut_delta_expansion}
\hat{\delta}(2p_i\cdot\bar w\pm\hbar\bar w^2)
&=\frac{1}{2}\hat{\delta}(p_i\cdot\bar w)
\pm\frac{\hbar\bar w^2}{4}\hat{\delta}'(p_i\cdot\bar w)
+\mathcal{O}(\hbar^2)\,.
\end{align}
%%%%%%%%%%%%%%%%%%%%%%%%
Substituting eq.~\eqref{eq:nlo_cut_delta_expansion} into eq.~\eqref{eq:nlo_cut_box_integral} and relabelling the integration variable $\bar w\rightarrow\bar\ell$, we obtain the corresponding Laurent expansion of the cut-box contribution. Retaining the leading and subleading terms gives
%%%%%%%%%%%%%%%%%%%%%%%%
\begin{align}\label{eq:nlo_cut_box_expansion}
\slashed{B}^{\mu}
&=\slashed{B}_{-1}^{\mu}+\slashed{B}_{0}^{\mu}+\mathcal{O}(\hbar^0),\nonumber\\
\slashed{B}_{-1}^{\mu}
&=-\frac{i}{4\hbar^2}\int\hat{d}^4\bar\ell\,
\frac{\bar\ell^\mu\,
\hat{\delta}(p_1\cdot\bar\ell)
\hat{\delta}(p_2\cdot\bar\ell)}
{\bar\ell^2(\bar q-\bar\ell)^2},\nonumber\\
\slashed{B}_{0}^{\mu}
&=-\frac{i}{8\hbar}\int\hat{d}^4\bar\ell\,
\frac{\bar\ell^\mu\bar\ell^2
\left[
\hat{\delta}(p_2\cdot\bar\ell)\hat{\delta}'(p_1\cdot\bar\ell)
-\hat{\delta}(p_1\cdot\bar\ell)\hat{\delta}'(p_2\cdot\bar\ell)
\right]}
{\bar\ell^2(\bar q-\bar\ell)^2}\;.
\end{align}
%%%%%%%%%%%%%%%%%%%%%%%%
The cut-box contribution exhibits the same hierarchy in the $\hbar$ expansion as the box and crossed-box terms. Since it enters the impulse kernel with an additional overall factor of $\hbar$, the leading piece $\slashed{B}_{-1}^{\mu}\sim\hbar^{-2}$, generates a superclassical term at $\hbar^{-1}$ in the impulse kernel, whereas $\slashed{B}_{0}^{\mu}\sim\hbar^{-1}$ gives a factor of $\hbar^0$, which contributes at the finite classical order. We now combine these terms with the corresponding one-loop contributions to identify the finite NLO impulse.
%%%%%%%%%%%%%%%%%%%%%%%%%%%%%%%%%%%%%%%%%%%%%%%%%%%%%%%%%%%%%%%%%%%%%%%%
\subsubsection*{Classical NLO impulse}
\label{subsubsec:nlo_finite_contribution}
%%%%%%%%%%%%%%%%%%%%%%%%%%%%%%%%%%%%%%%%%%%%%%%%%%%%%%%%%%%%%%%%%%%%%%%%
We begin by examining the superclassical contributions arising from the box, crossed-box, and elastic-cut terms. As established above, $\mathcal{B}_{\Box,-1}$, $\mathcal{B}_{\times,-1}$, and $\slashed{B}_{-1}^{\mu}$ scale as $\hbar^{-2}$ and therefore generate a superclassical contribution proportional to $\hbar^{-1}$ in the impulse kernel. The corresponding part of the kernel is
%%%%%%%%%%%%%%%%%%%%%%%%
\begin{equation}\label{eq:nlo_superclassical_kernel}
\left.\mathcal{I}_{\rm cl}^{\mu,(1)}\right|_{\mathcal{O}(\hbar^{-1})}
=\hbar\slashed{B}_{-1}^{\mu}
+\hbar\bar q^\mu\left(\mathcal{B}_{\Box,-1}+\mathcal{B}_{\times,-1}\right).
\end{equation}
%%%%%%%%%%%%%%%%%%%%%%%%
We first consider the cut-box contribution. Starting from $\slashed{B}_{-1}^{\mu}$ in eq.~\eqref{eq:nlo_cut_box_expansion}, we perform the change of variable $\bar\ell'=\bar q-\bar\ell$. Using the on-shell relations $p_1\cdot\bar q=-\hbar\bar q^2/2$ and $p_2\cdot\bar q=\hbar\bar q^2/2$, we obtain
%%%%%%%%%%%%%%%%%%%%%%%%
\begin{align}\label{eq:nlo_cut_superclassical_shifted}
\slashed{B}_{-1}^{\mu}
&=-\frac{i}{4\hbar^2}\int\hat{d}^4\bar\ell'\,
\frac{
\hat{\delta}\!\left(p_1\cdot\bar\ell'+\frac{\hbar}{2}\bar q^2\right)
\hat{\delta}\!\left(p_2\cdot\bar\ell'-\frac{\hbar}{2}\bar q^2\right)
\left(\bar q^\mu-\bar\ell'^\mu\right)
}{
\bar\ell'^2(\bar q-\bar\ell')^2
}\;.
\end{align}
%%%%%%%%%%%%%%%%%%%%%%%%
At leading order in $\hbar$, the on-shell delta functions reduce to their leading expressions. Keeping the terms required at superclassical order, and averaging the original and transformed representations of the same integral, we find
%%%%%%%%%%%%%%%%%%%%%%%%
\begin{equation}\label{eq:nlo_cut_superclassical}
\slashed{B}_{-1}^{\mu}
=-\frac{i}{8\hbar^2}\int\hat{d}^4\bar\ell\,
\frac{
\bar q^\mu\,
\hat{\delta}(p_1\cdot\bar\ell)
\hat{\delta}(p_2\cdot\bar\ell)
}{
\bar\ell^2(\bar q-\bar\ell)^2
}
+\mathcal{O}(\hbar^{-1})\;.
\end{equation}
%%%%%%%%%%%%%%%%%%%%%%%%
We next turn to the superclassical one-loop contribution. Combining $\mathcal{B}_{\Box,-1}$ and $\mathcal{B}_{\times,-1}$ from eq.~\eqref{eq:nlo_box_expansion} and \eqref{eq:nlo_crossed_box_expansion}, respectively, gives
%%%%%%%%%%%%%%%%%%%%%%%%
\begin{align}\label{eq:nlo_box_crossed_superclassical_sum}
\mathcal{B}_{\Box,-1}+\mathcal{B}_{\times,-1}
&=\frac{i}{4\hbar^2}\int\hat{d}^4\bar\ell\,
\frac{1}{
\bar\ell^2(\bar\ell-\bar q)^2
\left(p_1\cdot\bar\ell+i\epsilon\right)
}
\left[
\frac{1}{p_2\cdot\bar\ell-i\epsilon}
-\frac{1}{p_2\cdot\bar\ell+i\epsilon}
\right]\nonumber\\
&=-\frac{1}{4\hbar^2}\int\hat{d}^4\bar\ell\,
\frac{
\hat{\delta}(p_2\cdot\bar\ell)
}{
\bar\ell^2(\bar\ell-\bar q)^2
\left(p_1\cdot\bar\ell+i\epsilon\right)
},
\end{align}
%%%%%%%%%%%%%%%%%%%%%%%%
where we have used the following identity
%%%%%%%%%%%%%%%%%%%%%%%%
\begin{equation}\label{eq:nlo_delta_identity}
\frac{1}{x-i\epsilon}-\frac{1}{x+i\epsilon}
=i\,\hat{\delta}(x).
\end{equation}
%%%%%%%%%%%%%%%%%%%%%%%%
To express the result in a form suitable for comparison with the cut-box contribution, we again make the substitution $\bar\ell'=\bar q-\bar\ell$. At leading order in $\hbar$, this yields an equivalent representation with the opposite $i\epsilon$ prescription for the remaining massive propagator. Averaging the two representations and relabelling the integration variable gives
%%%%%%%%%%%%%%%%%%%%%%%%
\begin{equation}\label{eq:nlo_one_loop_superclassical}
\mathcal{B}_{\Box,-1}+\mathcal{B}_{\times,-1}
=\frac{i}{8\hbar^2}\int\hat{d}^4\bar\ell\,
\frac{
\hat{\delta}(p_1\cdot\bar\ell)
\hat{\delta}(p_2\cdot\bar\ell)
}{
\bar\ell^2(\bar q-\bar\ell)^2
}
+\mathcal{O}(\hbar^{-1})\;.
\end{equation}
%%%%%%%%%%%%%%%%%%%%%%%%
Substituting eqs.\,\eqref{eq:nlo_cut_superclassical} and \eqref{eq:nlo_one_loop_superclassical} into eq.~\eqref{eq:nlo_superclassical_kernel}, we find that the superclassical terms contribution cancel exactly
%%%%%%%%%%%%%%%%%%%%%%%%
\begin{align}\label{eq:nlo_superclassical_cancellation}
\left.\mathcal{I}_{\rm cl}^{\mu,(1)}\right|_{\mathcal{O}(\hbar^{-1})}
&=-\frac{i\bar q^\mu}{8\hbar}
\int\hat{d}^4\bar\ell\,
\frac{
\hat{\delta}(p_1\cdot\bar\ell)
\hat{\delta}(p_2\cdot\bar\ell)
}{
\bar\ell^2(\bar q-\bar\ell)^2
}\nonumber\\
&\quad+\frac{i\bar q^\mu}{8\hbar}
\int\hat{d}^4\bar\ell\,
\frac{
\hat{\delta}(p_1\cdot\bar\ell)
\hat{\delta}(p_2\cdot\bar\ell)
}{
\bar\ell^2(\bar q-\bar\ell)^2
}\nonumber\\
&=0.
\end{align}
%%%%%%%%%%%%%%%%%%%%%%%%
Eq.~\eqref{eq:nlo_superclassical_cancellation} shows explicitly that the apparent $\mathcal{O}(\hbar^{-1})$ divergence cancels between the one-loop and elastic cut-box contributions. This cancellation occurs at the level of the impulse kernel, before the remaining momentum integrations are performed, and follows from combining the linear and quadratic terms in the transition matrix in the KMOC observable. The classical NLO impulse is therefore determined by the terms that remain at order $\mathcal{O}(\hbar^0)$. These receive contributions not only from $\mathcal{B}_{\Box,0}$, $\mathcal{B}_{\times,0}$, and $\slashed B_0^\mu$, but also from the subleading expansion of the nominally superclassical pieces $\mathcal{B}_{\Box,-1}+\mathcal{B}_{\times,-1}$ and $\slashed B_{-1}^\mu$, which were ignored in eqs.\,\eqref{eq:nlo_cut_superclassical} and \eqref{eq:nlo_one_loop_superclassical}. 

The details of the required expansions and rearrangements are provided in Appendix~\ref{app:nlo_impulse_details}. Upon combining the one-loop and cut-box sectors, the remaining auxiliary terms cancel, and the finite NLO impulse kernel takes the form
%%%%%%%%%%%%%%%%%%%%%%%%
\begin{equation}\label{eq:nlo_finite_kernel}
\mathcal{I}_{\rm cl}^{\mu,(1)}
=
\mathcal{K}_{\rm 1L}^{\mu,(1)}
+
\mathcal{K}_{\rm cut}^{\mu,(1)}.
\end{equation}
%%%%%%%%%%%%%%%%%%%%%%%%
The finite one-loop contribution is
%%%%%%%%%%%%%%%%%%%%%%%%
\begin{equation}\label{eq:nlo_one_loop_finite}
\mathcal{K}_{\rm 1L}^{\mu,(1)}
=
\frac{\bar q^\mu}{8M_\psi^3}
\int\hat{d}^4\bar\ell\,
\frac{\bar\ell\cdot(\bar\ell-\bar q)}
{\bar\ell^2(\bar\ell-\bar q)^2}
\left[
\frac{\hat{\delta}(u_2\cdot\bar\ell)}
{(u_1\cdot\bar\ell+i\epsilon)^2}
+
\frac{\hat{\delta}(u_1\cdot\bar\ell)}
{(u_2\cdot\bar\ell-i\epsilon)^2}
\right],
\end{equation}
%%%%%%%%%%%%%%%%%%%%%%%%
while the cut-box contribution is
%%%%%%%%%%%%%%%%%%%%%%%%
\begin{equation}\label{eq:nlo_cut_finite}
\mathcal{K}_{\rm cut}^{\mu,(1)}
=
-\frac{i}{8M_\psi^3}
\int\hat{d}^4\bar\ell\,
\frac{\bar\ell^\mu\,\bar\ell\cdot(\bar\ell-\bar q)}
{\bar\ell^2(\bar\ell-\bar q)^2}
\left[
\hat{\delta}(u_2\cdot\bar\ell)\hat{\delta}'(u_1\cdot\bar\ell)
-\hat{\delta}(u_1\cdot\bar\ell)\hat{\delta}'(u_2\cdot\bar\ell)
\right].
\end{equation}
%%%%%%%%%%%%%%%%%%%%%%%%
The derivative delta functions in eq.~\eqref{eq:nlo_cut_finite} localize the longitudinal components of the loop momentum. To evaluate them, we decompose
%%%%%%%%%%%%%%%%%%%%%%%%
\begin{equation}\label{eq:nlo_loop_decomposition}
\bar{\ell}^\mu
=
\beta_1 p_2^\mu + \beta_2 p_1^\mu + \bar{\ell}_\perp^\mu,
\qquad
p_i \cdot \bar{\ell}_\perp = 0,
\end{equation}
%%%%%%%%%%%%%%%%%%%%%%%%
where, defining $y_i = p_i \cdot \bar{\ell}$,
%%%%%%%%%%%%%%%%%%%%%%%%
\begin{equation}\label{eq:nlo_beta_coefficients}
\beta_1 = \frac{\gamma y_1 - y_2}{M_\psi^2(\gamma^2 - 1)},
\qquad
\beta_2 = \frac{\gamma y_2 - y_1}{M_\psi^2(\gamma^2 - 1)},
\qquad
\gamma = u_1 \cdot u_2.
\end{equation}
%%%%%%%%%%%%%%%%%%%%%%%%
The corresponding integration measure becomes
%%%%%%%%%%%%%%%%%%%%%%%%
\begin{equation}\label{eq:nlo_loop_measure}
\hat{d}^4 \bar{\ell}
=
\frac{1}{M_\psi^2\sqrt{\gamma^2 - 1}}\,
\hat{d}^2 \bar{\ell}_\perp\,
\hat{d}y_1\,
\hat{d}y_2.
\end{equation}
%%%%%%%%%%%%%%%%%%%%%%%%
The integrations over $y_1$ and $y_2$ can then be performed using the distributional identity $\int dx,f(x)\delta'(x)=-f'(0)$. At leading classical order, the external on-shell constraints also imply $u_i\cdot\bar q=0$, restricting the momentum transfer to the plane transverse to both incoming four-velocities. The cut-box kernel consequently reduces to
%%%%%%%%%%%%%%%%%%%%%%%%
\begin{equation}\label{eq:nlo_cut_kernel_transverse}
\mathcal{K}_{\rm cut}^{\mu,(1)}
=
-\frac{i(\gamma+1)}
{8M_\psi^3(\gamma^2-1)^{3/2}}
\left(u_1^\mu-u_2^\mu\right)
\int\hat{d}^2\bar\ell_\perp\,
\frac{\bar\ell_\perp\cdot(\bar\ell_\perp-\bar q_\perp)}
{\bar\ell_\perp^2(\bar\ell_\perp-\bar q_\perp)^2}.
\end{equation}
%%%%%%%%%%%%%%%%%%%%%%%%
The remaining loop integral is likewise restricted to the transverse plane. Introducing $\bar k_\perp=\bar q_\perp-\bar\ell_\perp$, the convolution can be expressed in terms of the two-dimensional Fourier integrals encountered in the LO calculation. The details are given in Appendix~\ref{app:nlo_impulse_details}, yielding
%%%%%%%%%%%%%%%%%%%%%%%%
\begin{equation}\label{eq:nlo_cut_impulse_final}
\Delta p_{1,\rm cut}^{\mu,(1)}
=
\frac{g^4(\gamma+1)}
{128\pi^2M_\psi^5(\gamma^2-1)^2b^2}
\left(u_1^\mu-u_2^\mu\right).
\end{equation}
%%%%%%%%%%%%%%%%%%%%%%%%
It remains to evaluate the finite one-loop contribution in eq.~\eqref{eq:nlo_finite_kernel}. After using the on-shell delta function to perform one longitudinal loop integration, the remaining massive propagator poles lie in the same half-plane. Closing the contour in the opposite half-plane, with the appropriate prescriptions and boundary behavior, gives
%%%%%%%%%%%%%%%%%%%%%%%%
\begin{equation}\label{eq:nlo_one_loop_vanishes}
\Delta p_{1,\rm 1L}^{\mu,(1)}=0.
\end{equation}
%%%%%%%%%%%%%%%%%%%%%%%%
Consequently, the finite NLO impulse is entirely determined by the cut-box remainder,
%%%%%%%%%%%%%%%%%%%%%%%%
\begin{equation}\label{eq:nlo_imp_final}
\Delta p_1^{\mu,(1)}
=
\frac{-g^4(\gamma+1)}
{128\pi^2M_\psi^5(\gamma^2-1)^2|\mathbf b|^2}
\left(u_1^\mu-u_2^\mu\right).
\end{equation}
%%%%%%%%%%%%%%%%%%%%%%%%
Eq.\,\eqref{eq:nlo_imp_final} displays a qualitatively different structure LO result. While the LO impulse is transverse to the incoming trajectories and directed along the impact parameter $b^\mu$, with a $1/|\mathbf b|$ dependence, the NLO contribution lies in the plane spanned by the incoming four-velocities and is proportional to $u_1^\mu-u_2^\mu$. It also falls more rapidly with the impact parameter, scaling as $1/|\mathbf b|^2$, and exhibits an overall dependence of $g^4/M_\psi^5$ for equal-mass scattering.

This result highlights the role of the unitarity cut in the KMOC construction. Although the one-loop and cut contributions each contain superclassical terms, these cancel in the complete impulse kernel, leaving a finite classical contribution. In the present calculation, the remaining finite one-loop contribution vanishes, so the NLO impulse is entirely determined by the elastic-cut remainder.

At NLO, the scattering remains elastic, with no additional on-shell scalar in the final state. Radiation first appears at the NNLO, where the intermediate-state sum admits a massless scalar and the corresponding tree-level five-point amplitude generates the leading radiated momentum. We turn to the corresponding radiated-momentum observable in the following section.
%%%%%%%%%%%%%%%%%%%%%%%%%%%%%%%%%%%%%%%%%%%%%%%%%%%%%%%%%%%%%%%%%%%%%%%%
\section{Radiated momentum}
\label{sec:radiated_momentum}
%%%%%%%%%%%%%%%%%%%%%%%%%%%%%%%%%%%%%%%%%%%%%%%%%%%%%%%%%%%%%%%%%%%%%%%%
Having determined the conservative linear impulse till $\mathcal{O}(g^4)$, we now turn to the momentum carried away by radiation. Unlike the NLO impulse, for which only elastic intermediate states contribute, the leading radiative observable involves on-shell intermediate states containing an emitted massless scalar. The corresponding emission process is described by a tree-level five-point amplitude at $\mathcal{O}(g^3)$, giving a leading radiated momentum at $\mathcal{O}(g^6)$.

Following the KMOC construction of observing radiated momenta~\cite{KMOC2019}, we obtain the total radiated momenta from the expectation value of the radiation-momentum operator $\mathbb{K}^\mu$. Since the incoming state contains only the two massive particles and no radiation, $\mathbb{K}^\mu|\psi\rangle=0$. Writing $S=1+iT$, the terms linear in $T$ consequently vanish, leaving
%%%%%%%%%%%%%%%%%%%%%%%%
\begin{equation}\label{eq:radiated_momentum_expectation}
R^\mu
=
\langle\psi|T^\dagger\mathbb{K}^\mu T|\psi\rangle.
\end{equation}
%%%%%%%%%%%%%%%%%%%%%%%%
Inserting a complete set of on-shell states between the two transition operators makes the structure of the radiative contribution in eq.~\eqref{eq:radiated_momentum_expectation} explicit. These intermediate states contain the two outgoing massive particles, with momenta $r_1^\mu$ and $r_2^\mu$, together with a massless scalar of momentum $k^\mu$ and, in general, any other additional radiated quanta collectively denoted by $X$. The insertion therefore implements a sum over the allowed radiative final states through the corresponding on-shell unitarity cuts. The radiated momentum can be expressed as
%%%%%%%%%%%%%%%%%%%%%%%%
\begin{align}\label{eq:radiated_momentum_states}
R^\mu
&=
\sum_X
\int d\Phi(k)\,d\Phi(r_1)\,d\Phi(r_2)
\prod_{i=1,2}d\Phi(p_i)\,d\Phi(p_i')
\nonumber\\
&\quad\times
e^{ib\cdot(p_1-p_1')/\hbar}\,
k_X^\mu\,
\phi_1(p_1)\phi_2(p_2)
\phi_1^*(p_1')\phi_2^*(p_2')
\nonumber\\
&\quad\times
\langle p_1'p_2'|T^\dagger|k,r_1,r_2,X\rangle
\langle k,r_1,r_2,X|T|p_1p_2\rangle .
\end{align}
%%%%%%%%%%%%%%%%%%%%%%%%
Here, $k_X^\mu$ denotes the total momentum carried by the radiated state, including the explicitly resolved scalar momentum $k^\mu$ and any additional massless quanta in $X$. Introducing the momentum transfers $w_i^\mu=r_i^\mu-p_i^\mu$, we reorganize the phase-space integrals such that the two amplitudes combine into a modulus squared. This motivates the definition of the radiation kernel
%%%%%%%%%%%%%%%%%%%%%%%%
\begin{align}\label{eq:radiation_kernel_general}
\mathcal{R}(k,r_X)
&=
\hbar^{3/2}
\prod_{i=1,2}
\int\hat{d}^4w_i\,
\hat{\delta}(2p_i\cdot w_i+w_i^2)
\Theta(p_i^0+w_i^0)
\nonumber\\
&\quad\times
\hat{\delta}^{(4)}(w_1+w_2-k-r_X)
e^{ib\cdot w_1/\hbar}
\nonumber\\
&\quad\times
\mathcal{A}
(p_1+w_1,p_2+w_2
\rightarrow p_1,p_2,k,r_X).
\end{align}
%%%%%%%%%%%%%%%%%%%%%%%%
The kernel encodes the amplitude for producing the specified on-shell radiative state, including the momentum transfers to the massive particles and the associated impact-parameter phase. The product of this kernel with its complex conjugate incorporates the corresponding unitarity-cut contribution. The classical radiated momentum can consequently be written in the compact form as
%%%%%%%%%%%%%%%%%%%%%%%%
\begin{equation}\label{eq:radiated_momentum_kernel_general}
R^\mu_{\rm cl}
=
\hbar^{-3}
\sum_X
\int d\Phi(p_1)d\Phi(p_2)\,|\phi_1(p_1)|^2|\phi_2(p_2)|^2
\int d\Phi(k)\,
k_X^\mu
\left|\mathcal{R}(k,r_X)\right|^2 .
\end{equation}
%%%%%%%%%%%%%%%%%%%%%%%% 
The factors of $\hbar$ in eqs.\,\eqref{eq:radiation_kernel_general} and \eqref{eq:radiated_momentum_kernel_general} are chosen such that the radiation kernel has a finite classical limit.
%%%%%%%%%%%%%%%%%%%%%%%%%%%%%%%%%%%%%%%%%%%%%%%%%%%%%%%%%%%%%%%%%%%%%%%%%%%%%%%%%%%%%
\subsection{Leading-order radiated momentum}
\label{subsec:lo_radiated_momentem}
At leading radiative order, the relevant on-shell intermediate state consists of the two massive particles and a single emitted massless scalar, corresponding to $X=\varnothing$. Following the classical scaling prescription, we introduce the rescaled momenta
%%%%%%%%%%%%%%%%%%%%%%%%
\begin{equation}\label{eq:radiation_hbar_scaling}
w_i^\mu \rightarrow \hbar\bar w_i^\mu,
\qquad
k^\mu \rightarrow \hbar\bar k^\mu,
\end{equation}
%%%%%%%%%%%%%%%%%%%%%%%%
while keeping the incoming massive momenta fixed. At leading order in $(\hbar)$, the massive-particle on-shell constraints reduce to
$\hat{\delta}(2p_i\cdot w_i+w_i^2) \rightarrow \hbar^{-1}\hat{\delta}(2p_i\cdot\bar w_i)$.

Extracting the overall coupling dependence from the tree-level five-point amplitude, the leading radiation kernel becomes
%%%%%%%%%%%%%%%%%%%%%%%%
\begin{align}\label{eq:lo_radiation_kernel}
\mathcal{R}^{(0)}(\bar k)
&=
\hbar^2
\int\hat{d}^4\bar w_1\,
\hat{d}^4\bar w_2\,
\hat{\delta}(2p_1\cdot\bar w_1)
\hat{\delta}(2p_2\cdot\bar w_2)
\nonumber\\
&\quad\times
\hat{\delta}^{(4)}
(\bar w_1+\bar w_2-\bar k)
e^{ib\cdot\bar w_1}
\nonumber\\
&\quad\times
\bar{\mathcal A}^{(0)}
(p_1+\hbar\bar w_1,
p_2+\hbar\bar w_2
\rightarrow
p_1,p_2,\hbar\bar k).
\end{align}
%%%%%%%%%%%%%%%%%%%%%%%%
Here, $\bar{\mathcal A}^{(0)}$ denotes the five-point tree amplitude with the overall coupling factor $g^3 \hbar^{-3/2}$ removed, following the convention in eq.~\eqref{eq:scalar_yukawa_reduced_amplitudes}. The leading classical radiated momentum is obtained by integrating the squared radiation kernel over the on-shell phase space of the emitted scalar, weighted by its four-momentum,
%%%%%%%%%%%%%%%%%%%%%%%%
\begin{equation}\label{eq:lo_radiated_momentum}
R_{\rm cl}^{\mu,(0)}
=
g^6
\int d\Phi(\bar k)\,
\bar k^\mu
\left|
\mathcal{R}^{(0)}(\bar k)
\right|^2.
\end{equation}
%%%%%%%%%%%%%%%%%%%%%%%%

%%%%%%%%%%%%%%%%%%%%%%%%%%%%%%%%%%%%%%%%%%%%%%%%%%%%%%%%%%%%%%%%%%%%%%%%
\begin{figure}[t]
\centering

%========================================================
% (a)
%========================================================
\begin{minipage}[c]{0.48\textwidth}
\centering

\begin{tikzpicture}[baseline={(current bounding box.center)}]
\begin{feynman}
  \vertex (i1) at (-2,1.5) {$p_1+w_1$};
  \vertex (i2) at (-2,-1.5) {$p_2+w_2$};
  \vertex (v1) at (0,1);
  \vertex (v2) at (0,-1);
  \vertex (p1) at (0,0);
  \vertex (p2) at (1.5,0);
  \vertex (o1) at (2,1.5) {$p_1$};
  \vertex (o2) at (2,-1.5) {$k$};

  \diagram* {
    (i1) -- [plain] (v1) -- [plain] (o1),
    (i2) -- [plain] (v2) -- [dashed] (o2),
    (v1) -- [dashed,edge label=$k-w_2$] (p1),
    (v2) -- [plain,edge label=$-k+p_2+w_2$] (p1),
    (p1) -- [plain, edge label'=$p_2$] (p2)
  };
\end{feynman}
\end{tikzpicture}

\vspace{0.15cm}
{\small (a)}
\end{minipage}
\hfill
%========================================================
% (b)
%========================================================
\begin{minipage}[c]{0.48\textwidth}
\centering
\begin{tikzpicture}[baseline={(current bounding box.center)}]
\begin{feynman}
  \vertex (i1) at (-2.2,1.4) {$p_1+w_1$};
  \vertex (i2) at (-2.2,-1.4) {$p_2+w_2$};

  \vertex (v1) at (-0.1,1.0);
  \vertex (v2) at (-0.1,-1.0);
  \vertex (v3) at (1.0,-1.0);

  \vertex (o1) at (2.2,1.4) {$p_1$};
  \vertex (o2) at (2.2,-0.2) {$p_2$};
  \vertex (k)  at (2.2,-1.8) {$k$};

  \diagram*{
    (i1) -- [plain] (v1) -- [plain] (o1),
    (i2) -- [plain] (v2) -- [plain, edge label'={$k+p_2$}] (v3)
         -- [plain] (o2),
    (v1) -- [dashed, edge label={$k-w_2$}] (v2),
    (v3) -- [dashed] (k),
  };
\end{feynman}
\end{tikzpicture}

\vspace{0.15cm}
{\small (b)}
\end{minipage}

\vspace{0.45cm}

%========================================================
% (c)
%========================================================
\begin{minipage}[c]{0.48\textwidth}
\centering
\begin{tikzpicture}[baseline={(current bounding box.center)}]
\begin{feynman}
  \vertex (i1) at (-2,1.5) {$p_1+w_1$};
  \vertex (i2) at (-2,-1.5) {$p_2+w_2$};
  \vertex (v1) at (0,1);
  \vertex (v2) at (0,-1);
  \vertex (p1) at (0,0);
  \vertex (p2) at (1.5,0);
  \vertex (o1) at (1.6,1.5) {$k$};
  \vertex (o2) at (2,-1.5) {$p_2$};

  \diagram* {
    (i1) -- [plain] (v1) -- [dashed] (o1),
    (i2) -- [plain] (v2) -- [plain] (o2),
    (v1) -- [plain, edge label=$p_1-w_2$] (p1),
    (v2) -- [dashed, edge label=$w_2$] (p1),
    (p1) -- [plain, edge label'=$p_1$] (p2)
  };
\end{feynman}
\end{tikzpicture}

\vspace{0.15cm}
{\small (c)}
\end{minipage}
\hfill
%========================================================
% (d)
%========================================================
\begin{minipage}[c]{0.48\textwidth}
\centering
\begin{tikzpicture}[baseline={(current bounding box.center)}]
\begin{feynman}
  \vertex (i1) at (-2.2,1.4) {$p_1+w_1$};
  \vertex (i2) at (-2.2,-1.4) {$p_2+w_2$};

  \vertex (v1) at (-0.1,1.0);
  \vertex (v2) at (-0.1,-1.0);
  \vertex (v3) at (1.0,1.0);

  \vertex (o1) at (2.2,0.2) {$p_1$};
  \vertex (o2) at (2.2,-1.4) {$p_2$};
  \vertex (k)  at (2.2,1.8) {$k$};

  \diagram*{
    (i1) -- [plain] (v1) -- [plain, edge label={$k+p_1$}] (v3)
         -- [plain] (o1),
    (i2) -- [plain] (v2) -- [plain] (o2),
    (v1) -- [dashed, edge label={$w_2$}] (v2),
    (v3) -- [dashed] (k),
  };
\end{feynman}
\end{tikzpicture}

\vspace{0.15cm}
{\small (d)}
\end{minipage}

\caption{Tree-level five-point topologies contributing to the leading radiated momentum in scalar Yukawa theory. Solid lines denote the massive complex scalar $\psi$, while dashed lines denote the massless scalar $\phi$. The emitted scalar of momentum $k^\mu$ can be radiated from either massive line, before or after the exchange interaction.}
\label{fig:lo_radiation_topologies}
\end{figure}
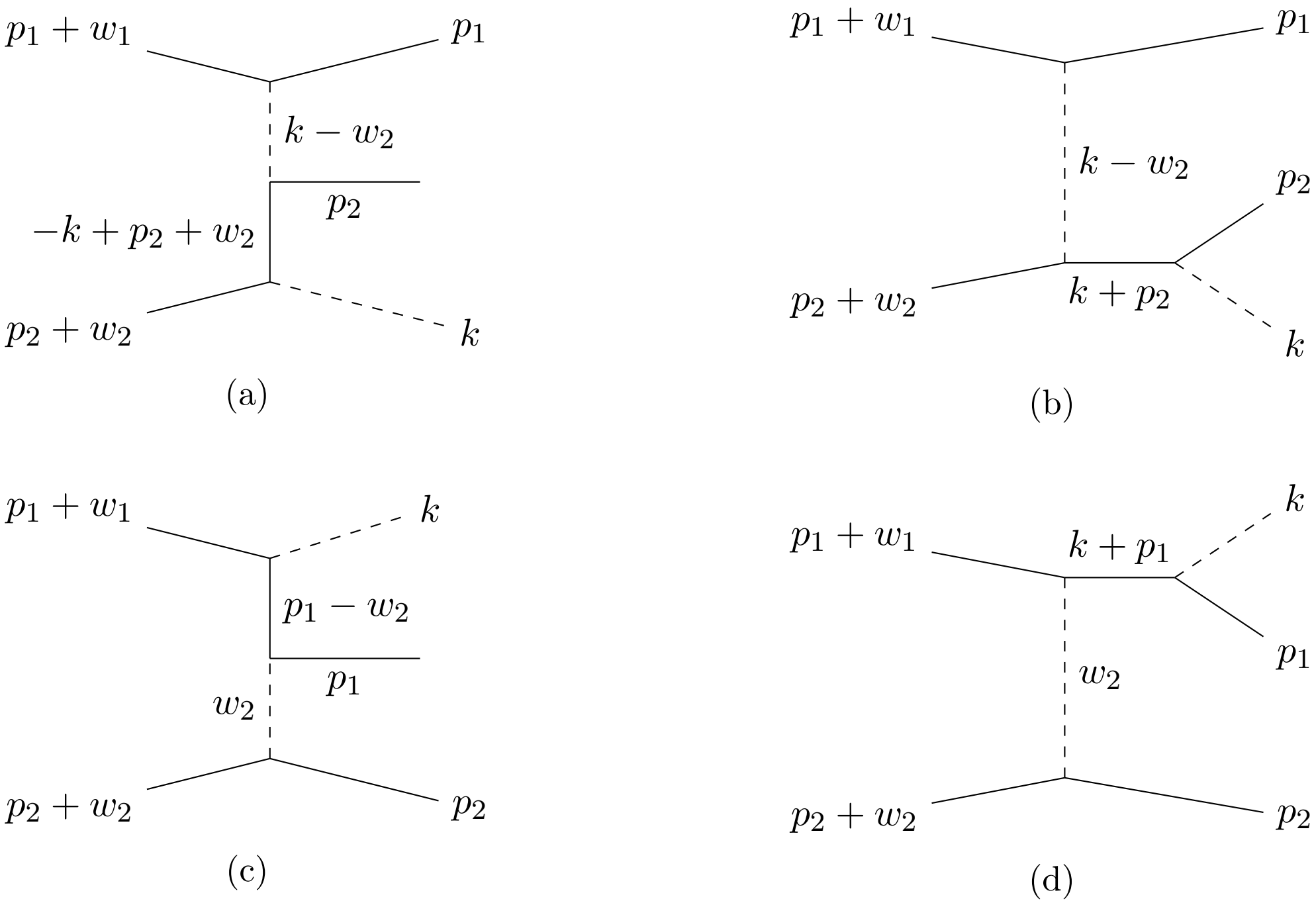
%%%%%%%%%%%%%%%%%%%%%%%%%%%%%%%%%%%%%%%%%%%%%%%%%%%%%%%%%%%%%%%%%%%%%%%%
The overall $g^6$ follows directly from the square of the tree-level five-point amplitude, which is of order $g^3$. We now determine the explicit radiation kernel for scalar Yukawa theory.

The five-point tree amplitude receives contributions from four diagrams, corresponding to the emission of the massless scalar from either massive particle, before or after the exchange interaction. These topologies are illustrated in Fig.\,\ref{fig:lo_radiation_topologies}. Summing the four contributions and factoring out the overall coupling dependence, we obtain the expression for the tree-level five-point amplitude, given by
%%%%%%%%%%%%%%%%%%%%%%%%
\begin{align}\label{eq:lo_five_point_amplitude}
\bar{\mathcal A}^{(0)}
&(p_1+w_1,p_2+w_2\rightarrow p_1,p_2,k)
\nonumber\\
&=
-\frac{1}
{(k-w_2)^2
\left[(-k+p_2+w_2)^2-M_\psi^2\right]}
-\frac{1}
{(k-w_2)^2
\left[(k+p_2)^2-M_\psi^2\right]}
\nonumber\\
&\quad
-\frac{1}
{w_2^2
\left[(p_1-w_2)^2-M_\psi^2\right]}
-\frac{1}
{w_2^2
\left[(k+p_1)^2-M_\psi^2\right]}.
\end{align}
%%%%%%%%%%%%%%%%%%%%%%%%
Delta functions present in radiation kernel imposes $\bar w_1+\bar w_2=\bar k,~p_1\cdot\bar w_1=0,~\text{and}~p_2\cdot\bar w_2=0.$ Together with $p_i^2=M_\psi^2$ and the rescaling in eq.~\eqref{eq:radiation_hbar_scaling}, these relations simplify the propagators in eq.\,\eqref{eq:lo_five_point_amplitude}. Keeping the leading term in the $\hbar$ expansion gives
%%%%%%%%%%%%%%%%%%%%%%%%
\begin{equation}\label{eq:lo_five_point_classical}
\bar{\mathcal A}^{(0)}
=
\frac{1}{2\hbar^2}
\left[
\frac{\bar k^2-\bar k\cdot\bar w_1}
{\bar w_2^2(p_1\cdot\bar k)^2}
+
(1\leftrightarrow2)
\right]
+\mathcal{O}(\hbar^{-1}).
\end{equation}
%%%%%%%%%%%%%%%%%%%%%%%%
Here $(1\leftrightarrow2)$ denotes the simultaneous interchange of the two massive-particle labels and their associated momentum transfers, i.e., $p_1\leftrightarrow p_2$ and $\bar w_1\leftrightarrow\bar w_2$.

Since the emitted scalar is massless, $\bar k^2=0$, the amplitude reduces to
%%%%%%%%%%%%%%%%%%%%%%%%
\begin{equation}\label{eq:lo_five_point_classical_onshell}
\bar{\mathcal A}^{(0)}
=
-\frac{1}{2\hbar^2}
\left[
\frac{\bar k\cdot\bar w_1}
{\bar w_2^2(p_1\cdot\bar k)^2}
+
(1\leftrightarrow2)
\right]
+\mathcal{O}(\hbar^{-1}).
\end{equation}
%%%%%%%%%%%%%%%%%%%%%%%%
Substituting this into eq.~\eqref{eq:lo_radiation_kernel}, we obtain the leading classical radiation kernel, given by
%%%%%%%%%%%%%%%%%%%%%%%%
\begin{align}\label{eq:lo_radiation_kernel_final}
\mathcal{R}^{(0)}(\bar k)
&=
\frac{1}{2}
\int\hat{d}^4\bar w_1\,
\hat{d}^4\bar w_2\,
\hat{\delta}(2p_1\cdot\bar w_1)
\hat{\delta}(2p_2\cdot\bar w_2)
\nonumber\\
&\quad\times
\hat{\delta}^{(4)}
(\bar w_1+\bar w_2-\bar k)
e^{ib\cdot\bar w_1}
\left[
-\frac{\bar k\cdot\bar w_1}
{\bar w_2^2(p_1\cdot\bar k)^2}
+
(1\leftrightarrow2)
\right].
\end{align}
%%%%%%%%%%%%%%%%%%%%%%%%
Eq.\,\eqref{eq:lo_radiation_kernel_final} contains the complete leading classical information for single-scalar emission. The two terms correspond to radiation sourced by the two massive particles, while the delta functions impose their classical on-shell conditions and overall momentum conservation.

For the equal-mass system considered here, writing $p_i^\mu=M_\psi u_i^\mu$, the radiation kernel may equivalently be written as
%%%%%%%%%%%%%%%%%%%%%%%%
\begin{align}\label{eq:lo_radiation_kernel_velocity}
\mathcal{R}^{(0)}(\bar k)
&=
\frac{1}{2M_\psi^4}
\int\hat{d}^4\bar w_1\,
\hat{d}^4\bar w_2\,
\hat{\delta}(2u_1\cdot\bar w_1)
\hat{\delta}(2u_2\cdot\bar w_2)
\nonumber\\
&\quad\times
\hat{\delta}^{(4)}
(\bar w_1+\bar w_2-\bar k)
e^{ib\cdot\bar w_1}
\left[
-\frac{\bar k\cdot\bar w_1}
{\bar w_2^2(u_1\cdot\bar k)^2}
+
(1\leftrightarrow2)
\right].
\end{align}
%%%%%%%%%%%%%%%%%%%%%%%%
The leading radiated four-momentum then follows by substituting eq.~\eqref{eq:lo_radiation_kernel_velocity} into
eq.\,\eqref{eq:lo_radiated_momentum} and integrating over the on-shell phase space of the emitted scalar. Eq.\,\eqref{eq:lo_radiation_kernel_velocity} contains the complete leading classical information for single-scalar emission in the scattering process. The two terms correspond to radiation sourced by the two massive particles, while the delta functions restrict the momentum transfers to the classical on-shell trajectories and enforce overall momentum conservation. The phase $e^{ib\cdot\bar w_1}$ retains the dependence on the relative separation of the incoming particles and, after squaring the kernel, controls the interference between the different emission contributions.

The phase-space representation in eq.~\eqref{eq:lo_radiated_momentum}, together with the kernel in eq.~\eqref{eq:lo_radiation_kernel_velocity}, therefore provides the leading classical description of scalar radiation generated during the scattering. It also makes clear that radiated momentum first enters at $\mathcal{O}(g^6)$, where momentum can be carried away from the two-particle system by an on-shell massless scalar.

Having examined the linear impulse and leading radiated momentum, we now turn to orbital angular momentum. In contrast to the linear impulse, orbital angular momentum also probes the spatial structure of the scattering process, making it sensitive to the impact-parameter dependence of the asymptotic states.

%%%%%%%%%%%%%%%%%%%%%%%%%%%%%%%%%%%%%%%%%%%%%%%%
\section{Angular momentum impulse}
%%%%%%%%%%%%%%%%%%%%%%%%%%%%%%%%%%%%%%%%%%%%%%%%
\label{sec:ang_mom_soft_dress}
The orbital angular impulse provides a complementary observable to the linear impulse in classical two-body scattering. In theories involving long-range interactions, it is particularly sensitive to the infrared structure of the asymptotic states, since the conservation of total angular momentum requires accounting for both the mechanical angular momentum of the scattering particles and the angular momentum carried by the field. In gravitational scattering, the definition of the angular-momentum flux is sensitive to the choice of Bondi–Metzner–Sachs (BMS) frame \cite{Bonga:2018gzr}, while in electrodynamics, the angular-momentum flux receives contributions from the interference between Coulombic and radiative field components \cite{Ashtekar:2017wgq}. Consequently, in perturbative scattering at large impact parameters, the angular momentum flux becomes non-trivial at a lower order in the coupling than the energy-momentum flux\cite{Damour2020, Saketh2021}. In gravity, the relation between the mechanical angular impulse and the angular-momentum flux therefore requires a consistent choice of asymptotic BMS frame \cite{VenezianoVilkovisky2022} to be consistent with each other.

This raises the question of how the choice of asymptotic frame and the associated long-range field configuration are encoded within the KMOC formalism. In Ref.\cite{Elkhidir2025}, it was demonstrated that an appropriate coherent dressing of the incoming state generates a non-vanishing contribution to the angular impulse at next-to-leading order (NLO) or $\mathcal{O}(g^4)$, while leaving the leading energy-momentum flux unchanged. The dressing employed in this construction differs from the standard Faddeev–Kulish dressing and incorporates a non-trivial background of soft radiation. More recently, Ref.\cite{Elkhidir2026} demonstrated that an analogous dressing-induced contribution to the mechanical angular impulse arises in scalar-mediated interactions, despite the absence of gauge redundancy. The appearance of this contribution in a scalar theory suggests that the connection between asymptotic soft dressing and angular momentum is not restricted to theories possessing a local gauge symmetry.

Motivated by these developments, we first evaluate the angular momentum carried by the massless scalar field through future null infinity and establish that the corresponding flux is non-vanishing at $\mathcal{O}(g^4)$. We then compute the mechanical angular impulse within KMOC using undressed incoming states and examine its sensitivity to the order in which the classical on-shell limit is implemented. The essential ambiguity concerns whether the classical
on-shell constraints are imposed before or after the loop integration. We show that imposing these constraints
before performing the loop integration is consistent with angular-momentum conservation within the undressed
KMOC formalism. Subsequently, building on the asymptotic dressing construction of Ref.~\cite{Elkhidir2026}, we derive the covariant dressing-induced mechanical angular impulse directly from the perturbative KMOC expectation value, without invoking an eikonal resummation of the scattering amplitudes. The resulting expression includes both the spatial and boost components of the angular-momentum tensor. Finally, in the centre-of-momentum frame, we compare the total spatial dressing-induced angular impulse with the independently computed scalar-field angular-momentum flux.

We begin by determining the angular momentum carried by the massless scalar field through future null infinity. This calculation proceeds analogously to the gravitational flux calculation done in \cite{Damour2020}. Away from the massive sources, the stress-energy tensor associated with the massless scalar field is given by
%%%%%%%%%%%%%%%%%%%%%5%
\begin{equation}
\begin{split}
\label{stresstensor}
T_{\mu\nu}^{\phi}
=
\partial_\mu\phi\,\partial_\nu\phi
-\frac12\eta_{\mu\nu}\,\partial_\rho\phi\,\partial^\rho\phi .
\end{split}
\end{equation}
%%%%%%%%%%%%%%%%%%%%%%%
Near future null infinity, we use retarded coordinates where $\hat{\bf{n}}$ specifies a direction on the unit two-sphere. The spacetime coordinates may then be parametrised as $x^\mu=ut^\mu+r k^\mu$, with 
%%%%%%%%%%%%%%%%%%%%%%%
\begin{equation}
t^\mu=(1,\mathbf{0}),\qquad n^\mu=(1,\hat{\mathbf n}),\qquad \hat{\mathbf n}^2=1.
\end{equation}
%%%%%%%%%%%%%%%%%%%%%%%
Near future null infinity, \(\mathscr{I}^+\), the massless scalar field admits an asymptotic expansion in inverse powers of the radial coordinate $r$. At fixed retarded time $u$, its leading behaviour is
%%%%%%%%%%%%%%%%%%%%%%%
\begin{equation}
\begin{split}
\label{fieldexpansionatfutinf}
\phi(u,r,\hat{\mathbf n})
=
\frac{1}{r}\Phi(u,\hat{\mathbf n})
+\mathcal O(r^{-2}) \,,
\end{split}
\end{equation}
%%%%%%%%%%%%%%%%%%%%%%%
where $\Phi(u,\hat{\mathbf n})$ denotes the asymptotic scalar-field data. The corresponding retarded-time and angular derivatives are
%%%%%%%%%%%%%%%%%%%%%%%
\begin{equation}
\begin{split}
\partial_u\phi=\frac{1}{r}\partial_u\Phi+\mathcal O(r^{-2}),\qquad
\partial_A\phi=\frac{1}{r}D_A\Phi+\mathcal O(r^{-2}),
\end{split}
\end{equation}
%%%%%%%%%%%%%%%%%%%%%%%
where $D_A$ is the covariant derivative on the unit two-sphere. The spatial components of the angular momentum carried by the scalar field through $\mathscr I^+$ are obtained by integrating the corresponding angular-momentum current over a large sphere and subsequently taking the limit $r\rightarrow\infty$,
%%%%%%%%%%%%%%%%%%%%%%%
\begin{equation}
\begin{split}
\Delta J_{\phi,\rm out}^{ij}
=
\lim_{r\to\infty}
\int du\,r^2d\Omega\,(x \wedge T_{\phi})^{ij}.
\end{split}
\end{equation}
%%%%%%%%%%%%%%%%%%%%%%%
Here, we have used the notation $(A \wedge B)^{ij}=A^iB^j-A^jB^i$. Using, $x^i=r\hat n^i$ and keeping the leading finite contribution at large $r$ from eq.~\eqref{fieldexpansionatfutinf}, this becomes
%%%%%%%%%%%%%%%%%%%%%%%
\begin{equation}
\begin{split}
\label{angnlophiform}
\Delta J_{\phi,\rm out}^{ij}
=
-\int du\,d\Omega\,
(\hat n \wedge D^A\hat n)^{ij}\,
\partial_u\Phi(u,\hat{\mathbf n})\,D_A\Phi(u,\hat{\mathbf n}) .
\end{split}
\end{equation}
%%%%%%%%%%%%%%%%%%%%%%%
Equivalently, in vector notation,
%%%%%%%%%%%%%%%%%%%%%%%
\begin{equation}
\begin{split}
\label{angfluxvectornotaion}
\Delta \mathbf J_{\phi,\rm out}
=
-\int du\,d\Omega\,
\partial_u\Phi(u,\hat{\mathbf n})\,
\Big(\hat{\mathbf n}\times\nabla_{S^2}\Phi(u,\hat{\mathbf n})\Big).
\end{split}
\end{equation}
%%%%%%%%%%%%%%%%%%%%%%%
The structure of eq.~\eqref{angfluxvectornotaion} allows the angular-momentum flux to receive contributions from both the time-dependent and time-independent components of the asymptotic scalar field. To identify the leading non-vanishing contribution, we expand the scalar-field data perturbatively in the coupling $g$,
%%%%%%%%%%%%%%%%%%%%%%%
\begin{equation}
\begin{split}
\Phi(u,\hat{\mathbf n})
=
\Phi^{(0)}(\hat{\mathbf n})
+
\Phi^{(1)}(u,\hat{\mathbf n})
+\cdots .
\end{split}
\end{equation}
%%%%%%%%%%%%%%%%%%%%%%%
The leading term, $\Phi^{(0)}(\hat{\mathbf n}) \propto \mathcal{O}(g)$, is the Coulombic scalar field sourced by the massive particles moving along their unperturbed trajectories and is independent of the retarded time. The leading perturbation to the particle trajectories arises at $\mathcal{O}(g^2)$, generating a time-dependent correction $\Phi^{(1)}(u,\hat{\mathbf n}) \propto \mathcal{O}(g^3)$ to the asymptotic scalar field. 

Consequently, the leading contribution to the angular-momentum flux originates from the interference between $\Phi^{(0)}(\hat{\mathbf n})$ and $\Phi^{(1)}(u,\hat{\mathbf n})$ and therefore contributes at $\mathcal{O}(g^4)$. In contrast, the energy-momentum flux is quadratic in the retarded-time derivative of the scalar field and hence first contributes at $\mathcal{O}(g^6)$, consistent with the amplitude-based power counting established in Section~\ref{sec:radiated_momentum}.

For the two massive particles moving along their unperturbed straight-line trajectories, the leading term is the $u$-independent Coulombic scalar field is given by
%%%%%%%%%%%%%%%%%%%%%%%
\begin{equation}
\begin{split}
\label{leadingtermfieldexpatfutinf}
\Phi^{(0)}(\hat{\mathbf n})
=
-\frac{g}{8M_{\psi}\pi}
\left[
\frac{1}{k\cdot v_1}
+
\frac{1}{k\cdot v_2}
\right].
\end{split}
\end{equation}
%%%%%%%%%%%%%%%%%%%%%%%
To obtain the first perturbative correction, we parametrise the particle trajectories in accordance with our choice of initial conditions as

\begin{equation}
\begin{aligned}
x_1^\mu(\tau_1)&=b^\mu+v_1^\mu\tau_1+z_1^\mu(\tau_1),\\
x_2^\mu(\tau_2)&=v_2^\mu\tau_2+z_2^\mu(\tau_2),
\end{aligned}
\end{equation}

where $z_a^\mu(\tau_a)=\mathcal{O}(g^2)$, for $a=1,2$, denotes the leading perturbation to the corresponding unperturbed straight-line trajectory. The first correction to the asymptotic scalar field then takes the form
%%%%%%%%%%%%%%%%%%%%%%%
\begin{equation}
\begin{split}
\label{firstcorrectiontofieldexpatfutinf}
\Phi^{(1)}(u,\hat{\mathbf n})
=
\frac{g}{8M_{\psi}\pi}
\left[
\frac{k\cdot \dot z_1(u)}{(k\cdot v_1)^2}
+
\frac{k\cdot \dot z_2(u)}{(k\cdot v_2)^2}
\right].
\end{split}
\end{equation}
%%%%%%%%%%%%%%%%%%%%%%%
Here, $\dot z_a(u)$ denotes the leading perturbation to the four-velocity of particle $a$, evaluated at the corresponding retarded point on its worldline. Therefore, the net change in the radiative scalar data is
%%%%%%%%%%%%%%%%%%%%%%%
\begin{equation}
\begin{split}
\label{changeinfieldfutinf}
\Delta\Phi^{(1)}(\hat{\mathbf n})
=
\frac{g}{8M_{\psi}\pi}
\left[
\frac{k\cdot \Delta v_1}{(k\cdot v_1)^2}
+
\frac{k\cdot \Delta v_2}{(k\cdot v_2)^2}
\right].
\end{split}
\end{equation}
%%%%%%%%%%%%%%%%%%%%%%%
Here, $\Delta v_a^\mu$ is the leading change in the asymptotic four-velocity of particle $a$ induced by the scattering. Plugging eq.~\eqref{leadingtermfieldexpatfutinf} and eq.~\eqref{changeinfieldfutinf} into eq.~\eqref{angnlophiform} and using \(\Delta v_a^\mu=\Delta p_a^{\mu,(0)}/M_{\psi}\) along with $\Delta p_2^{\mu,(0)}=-\Delta p_1^{\mu,(0)}$, we get the expression for the outgoing angular flux in the spatial vector notation given by
%%%%%%%%%%%%%%%%%%%%%%%
\begin{equation}
\begin{split}
\label{angfluxvectornotation}
\Delta \mathbf J_{\phi,\rm out}
=
\frac{g^2}{(8\pi)^2 M_{\psi}^3}
\int d\Omega\, k\cdot\Delta p^{(0)}_{1\rm}
\left[
\frac{1}{(k\cdot v_1)^2}
-
\frac{1}{(k\cdot v_2)^2}
\right]
\left[
\frac{\hat{\mathbf n}\times\mathbf u_1}{(k\cdot v_1)^2}
+
\frac{\hat{\mathbf n}\times\mathbf u_2}{(k\cdot v_2)^2}
\right],
\end{split}
\end{equation}
%%%%%%%%%%%%%%%%%%%%%%%
where \(\mathbf u_a\) is the spatial part of \(v_a^\mu\). In the centre-of-momentum frame, we take
%%%%%%%%%%%%%%%%%%%%%%%
\begin{equation}
\begin{split}
\mathbf u_1=\gamma_{cm}\beta_{cm}\hat{\mathbf z},\qquad
\mathbf u_2=-\gamma_{cm}\beta_{cm}\hat{\mathbf z},\qquad
\Delta \mathbf p_1^{(0)} \cdot\hat{\mathbf z}=0 .
\end{split}
\end{equation}
%%%%%%%%%%%%%%%%%%%%%
With this choice of kinematics, the angular integrals in eq.~\eqref{angfluxvectornotation} can be evaluated explicitly, yielding
%%%%%%%%%%%%%%%%%%%%%%%
\begin{equation}
\begin{split}
\label{angflux1}
\Delta \mathbf J_{\phi,\rm out}
=
-\frac{g^2}{(8\pi)^2 M_{\psi}^3}
\left(
\frac{4\pi}{3}
-
\mathcal I_{12}
\right) (\Delta \mathbf p_1^{(0)} \times (\mathbf u_1-\mathbf u_2))\,,
\end{split}
\end{equation}
%%%%%%%%%%%%%%%%%%%%%%%
where the value of the mixed angular integral, $\mathcal I_{12}$ is given by
%%%%%%%%%%%%%%%%%%%%%%%
\begin{equation}
\begin{split}
\label{arctanint}
\mathcal I_{12}
=
\pi(1-\beta_{cm}^2)^2
\frac{(1+\beta_{cm}^2)\operatorname{arctanh}\beta_{cm}-\beta_{cm}}{\beta_{cm}^3}.
\end{split}
\end{equation}
%%%%%%%%%%%%%%%%%%%%%%%
Substituting the leading-order linear impulse obtained in eq.~\eqref{eq:final_LO_imp} in eq.~\eqref{angflux1}, gives
%%%%%%%%%%%%%%%%%%%%%%%
\begin{equation}
\begin{split}
\label{angfluxfinal}
\Delta \mathbf J_{\phi,\rm out}
=
\frac{g^4}{(8\pi)^3 M_{\psi}^5  \gamma_{cm}}\,
\left(
\frac{4\pi}{3}
-
\mathcal I_{12}
\right)
\frac{\mathbf b\times\hat{\mathbf z}}{|\mathbf b|^2}\,
\end{split}
\end{equation}
%%%%%%%%%%%%%%%%%%%%%%%
Eq.~\eqref{angfluxfinal} gives the leading angular momentum carried by the scalar field through future null infinity in the centre-of-momentum frame. The flux is perpendicular to the scattering plane, with its magnitude scaling inversely with the impact parameter. Notably, it is non-vanishing at $\mathcal{O}(g^4)$, despite the absence of an energy-momentum flux at this order.

Having established this non-vanishing flux, we now examine whether the corresponding change in the mechanical angular momentum is captured by the KMOC formalism with undressed incoming states, which we shall henceforth refer
to as the undressed KMOC formalism. The details of the calculation are presented in Appendix~\ref{app:ang_mom}. Here, we quote the resulting expression for the total mechanical angular impulse at NLO,
%%%%%%%%%%%%%%%%%%%%%%%
\begin{align}\label{totangimp}
&\Delta J_{\rm tot}^{\mu\nu,(1)}
=(b_1\wedge\Delta p_1^{(1)})^{\mu\nu}
+\frac{g^4}{16M_\psi^5}\int_{q,\ell}
\frac{e^{-ib\cdot q}\delta_2(q)}{\ell^2(q-\ell)^2}\\
&\Bigg\{
\delta'_1(q)[u_1\wedge(q-\ell)]^{\mu\nu}
\ell\cdot(q-\ell)
\left[\frac{\delta_2(\ell)}{(u_1\cdot\ell+i\epsilon)^2}
+\frac{\delta_1(\ell)}{(u_2\cdot\ell-i\epsilon)^2}\right]
+\delta_1(q)\delta_2(\ell)
\frac{(\ell\wedge q)^{\mu\nu}}{(u_1\cdot\ell+i\epsilon)^2}
\Bigg\}
\nonumber\\
&\quad+(b_2\wedge\Delta p_2^{(1)})^{\mu\nu}
+\frac{g^4}{16M_\psi^5}\int_{q,\ell}
\frac{e^{-ib\cdot q}\delta_1(q)}{\ell^2(q-\ell)^2}\\
&\Bigg\{
-\delta'_2(q)[u_2\wedge(q-\ell)]^{\mu\nu}
\ell\cdot(q-\ell)
\left[\frac{\delta_1(\ell)}{(u_2\cdot\ell-i\epsilon)^2}
+\frac{\delta_2(\ell)}{(u_1\cdot\ell+i\epsilon)^2}\right]
+\delta_2(q)\delta_1(\ell)
\frac{(\ell\wedge q)^{\mu\nu}}{(u_2\cdot\ell-i\epsilon)^2}
\Bigg\}.
\end{align}
%%%%%%%%%%%%%%%%%%%%%%%
where
%%%%%%%%%%%%%%%%%%%%%%%
\begin{equation}
\delta_{i}(q) = \hat \delta(v_{i}\cdot q),\quad
\delta'_{i}(q) = \frac{\partial \hat \delta(v_{i}\cdot q)}{\partial (v_{i}\cdot q)},\quad (\ell\cdot v_{i})_{\pm} = \ell\cdot v_{i} \pm i\epsilon,\ \ (a\wedge b)^{\mu\nu} = a^{\mu}b^{\nu}-a^{\nu}b^{\mu}\,.
\end{equation}
%%%%%%%%%%%%%%%%%%%%%%%
The first two lines of the above expression correspond to the angular impulse of particle 1, while the remaining terms describe that of particle 2. The presence of derivatives of the on-shell delta functions, $\delta_{i}'(q)$, introduces a subtlety in the evaluation of the integrals, giving rise to an apparent order-of-limits ambiguity. One may either perform integration by parts and impose the on-shell constraints prior to evaluating the remaining integrals, or carry out the loop integration before imposing these constraints. As we shall demonstrate, the two prescriptions yield distinct results. We first adopt the former prescription and evaluate the mechanical angular impulse within the undressed KMOC formalism.

To facilitate the subsequent analysis, we introduce the notation
%%%%%%%%%%%%%%%%%%%%%%%
\begin{align}
&\kappa=\gamma^2-1,\qquad s=\sqrt{\kappa},\qquad
\eta=\operatorname{arccosh}\gamma,\\
&G_\varepsilon(b)=\frac{\Gamma(-\varepsilon)}
{4\pi^{1-\varepsilon}}(\mu^2|b|^2)^\varepsilon,\qquad
H_\varepsilon=\frac{2\varepsilon G_\varepsilon^2(b)}
{\kappa^2|b|^2},\qquad
F_b=\frac{1}{8\pi^2\kappa^2|b|^2}.
\end{align}
%%%%%%%%%%%%%%%%%%%%%%%
The integrals are evaluated in dimensional regularisation with $D=4-2\varepsilon$, where $\mu$ denotes the regularisation scale. Expanding $H_\varepsilon$ about $\varepsilon=0$, we obtain
%%%%%%%%%%%%%%%%%%%%%%%
\begin{align}
H_\varepsilon
=F_b\left[\frac{1}{\varepsilon}+2L_b\right]
+\mathcal{O}(\varepsilon),\qquad
L_b=\gamma_E+\log(\pi\mu^2|b|^2).
\end{align}
%%%%%%%%%%%%%%%%%%%%%%%
Although $H_\varepsilon$ is infrared divergent, the combination $\varepsilon H_\varepsilon$ is finite and satisfies
$\lim_{\varepsilon\rightarrow0}\varepsilon H_\varepsilon=F_b$. We now write the angular momentum impulse as
%%%%%%%%%%%%%%%%%%%%%%%
\begin{align}
\label{totalcontribution}
\Delta J_i^{(1)\mu\nu}
=(b_i\wedge\Delta p_i^{(1)})^{\mu\nu}
+\Delta\widetilde{J}_i^{(1)\mu\nu}.
\end{align}
%%%%%%%%%%%%%%%%%%%%%%%
Decomposing $q^{\mu}$ into its longitudinal and transverse components, we evaluate the derivative delta functions by integration by parts and impose the resulting on-shell constraints before performing the loop integrations. Using the integrals given in \cite{Kalin2020,bautista2023softconstraintskmocformalism}, we obtain
%%%%%%%%%%%%%%%%%%%%%%%
\begin{equation}\label{par1contribution}
\Delta\widetilde{J}_1^{\mu\nu,(1)}
=-\frac{g^4}{16M_\psi^5}\left\{\gamma H_\varepsilon[(u_1+u_2)\wedge b]^{\mu\nu}+\varepsilon(1+\gamma)H_\varepsilon(u_1\wedge b)^{\mu\nu}\right\}.
\end{equation}
%%%%%%%%%%%%%%%%%%%%%%%
The corresponding contribution for particle 2 is obtained by interchanging the particle labels $1\leftrightarrow2$ and taking $b\rightarrow-b$,
%%%%%%%%%%%%%%%%%%%%%%%
\begin{equation}\label{par2contribution}
\Delta\widetilde{J}_2^{\mu\nu,(1)}
=\frac{g^4}{16M_\psi^5}\left\{\gamma H_\varepsilon[(u_1+u_2)\wedge b]^{\mu\nu}+\varepsilon(1+\gamma)H_\varepsilon(u_2\wedge b)^{\mu\nu}\right\}.
\end{equation}
%%%%%%%%%%%%%%%%%%%%%%%
Although the individual angular impulses depend on the choice of reference origin through $b_{i}$, their sum is invariant under a common translation at the order considered here, owing to the conservation of total mechanical momentum. Summing eqs.~\eqref{par1contribution} and \eqref{par2contribution}, both the terms proportional to $(u_1+u_2 \wedge b)^{\mu\nu}$ and the infrared-divergent terms cancel, leaving
%%%%%%%%%%%%%%%%%%%%%%%
\begin{equation}\label{withxtaken0}
\Delta\widetilde{J}_{\rm tot}^{\mu\nu,(1)}
=-\frac{g^4(1+\gamma)}{128\pi^2M_\psi^5(\gamma^2-1)^2|b|^2}[(u_1-u_2)\wedge b]^{\mu\nu}.
\end{equation}
We now include the contributions proportional to the linear impulse. The NLO linear impulse was already obtained in the previous section and is
%%%%%%%%%%%%%%%%%%%%%%%
\begin{equation}
\Delta p_1^{\mu,(1)}
=-\frac{g^4(1+\gamma)}{128\pi^2M_\psi^5(\gamma^2-1)^2|b|^2}(u_1-u_2)^\mu.
\end{equation}
%%%%%%%%%%%%%%%%%%%%%%
Plugging this into eq.~\eqref{totalcontribution}, we see that this term is equal and opposite to the term given in eq.~\eqref{withxtaken0}, and hence, we see that the angular momentum impulse as given in eq.~\eqref{totalcontribution} at NLO evaluates to zero,
%%%%%%%%%%%%%%%%%%%%%%%
\begin{align}
\label{finalundangimp}
\Delta J_{\rm tot}^{(1)\mu\nu}
=\Delta J_1^{(1)\mu\nu}+\Delta J_2^{(1)\mu\nu}=0.
\end{align}
%%%%%%%%%%%%%%%%%%%%%%%
Thus, the total mechanical angular impulse vanishes at NLO, consistent with angular-momentum conservation within the undressed KMOC formalism, in which there is no angular momentum flux for the massless scalar at this order.
%%%%%%%%%%%%%%%%%%%%%%%%%%%%%
\subsection{Order of limits ambiguity}
\label{subsec:orderoflimitsamb}
%%%%%%%%%%%%%%%%%%%%%%%%%%%%
We now examine the alternative prescription within the undressed KMOC formalism, in which $x=q\cdot u_1\neq 0$
is retained during the loop integration. We decompose the momentum transfer as
%%%%%%%%%%%%%%%%%%%%%%%
\begin{align}
q^\mu=q_\perp^\mu+\frac{x}{\kappa}
(\gamma v_2^\mu-v_1^\mu),\qquad
q_\perp\cdot v_1=q_\perp\cdot v_2=0.
\end{align}
%%%%%%%%%%%%%%%%%%%%%%%
As discussed in \cite{Mogull:2025cfn}, retaining \(x\neq0\) can be interpreted as introducing an additional scale into the loop integrals. For this reason, an additional region to consider is where $\ell\sim (x,\vec{x})$ where $|x|\ll |q_\perp|$. To determine its contribution, we first consider the angular impulse of particle 1. Excluding the term proportional to the NLO linear impulse, we write
%%%%%%%%%%%%%%%%%%%%%%%
\begin{align}
\label{angimpexcludinglinearimpulse}
\Delta\widetilde{J}_1^{(1)\mu\nu}
=\frac{g^4}{16M_{\psi}^4}
\left(\frac{\mathcal{I}_1^{\mu\nu}}{M_{\psi}}
+\frac{\mathcal{I}_2^{\mu\nu}}{M_{\psi}}
+\frac{\mathcal{I}_3^{\mu\nu}}{M_{\psi}}\right).
\end{align}
%%%%%%%%%%%%%%%%%%%%%%%
where the three tensor integrals are defined as
%%%%%%%%%%%%%%%%%%%%%%%
\begin{align}
\mathcal{I}_1^{\mu\nu}
&=\int_{q,\ell}
\frac{e^{-iq\cdot b}\delta'_1(q)\delta_2(q)\delta_2(\ell)}
{\ell^2(q-\ell)^2}
[v_1\wedge(q-\ell)]^{\mu\nu}
\frac{(q-\ell)\cdot\ell}{(\ell\cdot v_1)_+^2},\label{5391}\\
\mathcal{I}_2^{\mu\nu}
&=\int_{q,\ell}
\frac{e^{-iq\cdot b}\delta'_1(q)\delta_2(q)\delta_1(\ell)}
{\ell^2(q-\ell)^2}
[v_1\wedge(q-\ell)]^{\mu\nu}
\frac{(q-\ell)\cdot\ell}{(\ell\cdot v_2)_-^2},\label{5392}\\
\mathcal{I}_3^{\mu\nu}
&=\int_{q,\ell}
\frac{e^{-iq\cdot b}\delta_1(q)\delta_2(q)\delta_2(\ell)}
{\ell^2(q-\ell)^2}
\frac{(\ell\wedge q)^{\mu\nu}}{(\ell\cdot v_1)_+^2}\label{5393}.
\end{align}
%%%%%%%%%%%%%%%%%%%%%%%
The first two integrals contain derivatives of the external on-shell delta functions and are therefore sensitive to the longitudinal momentum dependence of the loop integrals near $x=0$. To evaluate the contributions from the additional momentum region, we introduce the following master-integral families \cite{Mogull:2025cfn}
%%%%%%%%%%%%%%%%%%%%%%%
\begin{align}
I_{abc}(q)&=\int_\ell
\frac{\delta_2(\ell)}
{(\ell^2)^a((q-\ell)^2)^b(\ell\cdot v_1)_+^c},\\
J_{abc}^{(-)}(q)&=\int_\ell
\frac{\delta_1(\ell)}
{(\ell^2)^a((q-\ell)^2)^b(\ell\cdot v_2)_-^c}.
\end{align}
%%%%%%%%%%%%%%%%%%%%%%%
The master integrals relevant to this region are $I_{011}$, $J_{010}$ and $J_{011}^{(-)}$. With the propagator prescriptions specified above, their small-$x$ expansions are given by
%%%%%%%%%%%%%%%%%%%%%%%
\begin{align}
I(x)\equiv I_{011}(x)
&=\frac{i}{8\pi s}
\left[\frac{1}{\varepsilon}+L_x+i\pi\right]
+\mathcal{O}(\varepsilon),\label{masterint1}\\
\frac{J_0(x)}{x}\equiv\frac{J_{010}(x)}{x}
&=-\frac{i}{4\pi}+\mathcal{O}(\varepsilon),\label{masterint2}\\
J_-(x)\equiv J_{011}^{(-)}(x)
&=-\frac{i}{8\pi s}
\left[\frac{1}{\varepsilon}+L_x+i\pi-2\eta\right]
+\mathcal{O}(\varepsilon)\label{masterint3},
\end{align}
%%%%%%%%%%%%%%%%%%%%%%%
where
%%%%%%%%%%%%%%%%%%%%%%%
\begin{align}
L_x=\log(4\pi)-\gamma_E
+2\log\left(\frac{\mu s}{|x|}\right).
\end{align}
%%%%%%%%%%%%%%%%%%%%%%%
The master integrals involving squared worldline propagators are related to the above as follows
%%%%%%%%%%%%%%%%%%%%%%%
\begin{align}
x I_{012}(x)=2\varepsilon I_{011}(x),
\end{align}
%%%%%%%%%%%%%%%%%%%%%%%
This relation illustrates that an explicit factor of $x$ in the numerator need not suppress the corresponding integral in the on-shell limit. The infrared pole in $I_{011}$ compensates the factor of $\varepsilon$, leaving a finite contribution when the four-dimensional limit is taken before $x\rightarrow0$. The contributions from the additional momentum region can be organised in terms of two quantities,
%%%%%%%%%%%%%%%%%%%%%%%
\begin{align}
P_I&=\frac{2i\varepsilon(1-2\varepsilon)G_\varepsilon(b)}
{s\kappa|b|^2}I(x),\\
P_J&=-\frac{2i\varepsilon(1-2\varepsilon)G_\varepsilon(b)}
{s\kappa|b|^2}
\left[\frac{J_0(x)}{x}+\gamma J_-(x)\right].
\end{align}
%%%%%%%%%%%%%%%%%%%%%%%
Substituting the master-integral expansions in eqs.\eqref{masterint1}-\eqref{masterint3}, we obtain
%%%%%%%%%%%%%%%%%%%%%%%
\begin{align}
P_I&=\frac{F_b}{2}
\left[\frac{1}{\varepsilon}+L_x+L_b+i\pi-2\right]
+\mathcal{O}(\varepsilon),\\
P_J&=\gamma P_I+F_b(s-\gamma\eta)
+\mathcal{O}(\varepsilon).
\end{align}
%%%%%%%%%%%%%%%%%%%%%%%
Although $P_I$ and $P_J$ are infrared divergent, their particular linear combination is finite,
%%%%%%%%%%%%%%%%%%%%%%%
\begin{align}
\label{finitePcomb}
P_J-\gamma P_I
=F_b(s-\gamma\eta)+\mathcal{O}(\varepsilon).
\end{align}
%%%%%%%%%%%%%%%%%%%%%%%
This finite, $x$-independent combination determines the additional contribution to the total mechanical angular impulse, as shown below. Evaluating the integrals in eq.~\eqref{5391}-\eqref{5393}, while retaining the contributions from the additional momentum region, we obtain
%%%%%%%%%%%%%%%%%%%%%%%
\begin{align}
\mathcal{I}_1^{\mu\nu}&=\left[-(1+\varepsilon)H_\varepsilon+P_I\right](u_1\wedge b)^{\mu\nu},\\
\mathcal{I}_2^{\mu\nu}&=\left[-\gamma(1+\varepsilon)H_\varepsilon+P_J\right](u_1\wedge b)^{\mu\nu}.
\end{align}
%%%%%%%%%%%%%%%%%%%%%%%
The remaining tensor integral is unchanged and evaluates to
%%%%%%%%%%%%%%%%%%%%%%%
\begin{equation}
\mathcal{I}_3^{\mu\nu}=(H_\varepsilon-P_I)[(u_1-\gamma u_2)\wedge b]^{\mu\nu}.
\end{equation}
%%%%%%%%%%%%%%%%%%%%%%%
Combining the three tensor integrals according to eq.~\eqref{angimpexcludinglinearimpulse}, we obtain
%%%%%%%%%%%%%%%%%%%%%%%
\begin{equation}\label{551}
\Delta\widetilde{J}_1^{\mu\nu,(1)}
=-\frac{g^4}{16M_\psi^5}\Big\{
\gamma(H_\varepsilon-P_I)[(u_1+u_2)\wedge b]^{\mu\nu}
+\left[\varepsilon(1+\gamma)H_\varepsilon-(P_J-\gamma P_I)\right](u_1\wedge b)^{\mu\nu}
\Big\}.
\end{equation}
%%%%%%%%%%%%%%%%%%%%%%%
The corresponding expression for the second particle is obtained by interchanging the particle labels
$1\leftrightarrow 2$ and taking $b\to-b$, we obtain
%%%%%%%%%%%%%%%%%%%%%%%
\begin{equation}\label{552}
\Delta\widetilde{J}_2^{\mu\nu,(1)}
=\frac{g^4}{16M_\psi^5}\Big\{
\gamma(H_\varepsilon-P_I)[(u_1+u_2)\wedge b]^{\mu\nu}
+\left[\varepsilon(1+\gamma)H_\varepsilon-(P_J-\gamma P_I)\right](u_2\wedge b)^{\mu\nu}
\Big\}.
\end{equation}
%%%%%%%%%%%%%%%%%%%%%%%
where 
%%%%%%%%%%%%%%%%%%%%%%%
\begin{align}
H_\varepsilon-P_I
=\frac{F_b}{2}
\left[\frac{1}{\varepsilon}+3L_b-L_x-i\pi+2\right]
+\mathcal{O}(\varepsilon).
\end{align}
%%%%%%%%%%%%%%%%%%%%%%%
Using the finite combination in eq.~\eqref{finitePcomb}, summing the individual contributions and taking the $\varepsilon\rightarrow 0$, we obtain
\begin{equation}\label{finalangimpincludingsoftregion}
\Delta\widetilde{J}_{\rm tot}^{\mu\nu,(1)}
=\frac{g^4}{128\pi^2M_\psi^5\kappa^2|b|^2}\left[s-\gamma\eta-(1+\gamma)\right][(u_1-u_2)\wedge b]^{\mu\nu}.
\end{equation}
The infrared divergences cancel as they are the first terms in eq.~\eqref{551} and eq.~\eqref{552}. Comparing eq.~\eqref{finalangimpincludingsoftregion} with eq.~\eqref{withxtaken0}, we identify an additional finite contribution arising from retaining the longitudinal scale \(x\) during the loop integration. The NLO linear impulse, however, remains unchanged under the two prescriptions. Its contribution to the total angular impulse remains
%%%%%%%%%%%%%%%%%%%%%%%
\begin{equation}
\Delta p_1^{\mu,(1)}
=-\frac{g^4(1+\gamma)}{128\pi^2M_\psi^5(\gamma^2-1)^2|b|^2}(u_1-u_2)^\mu.
\end{equation}
%%%%%%%%%%%%%%%%%%%%%%%
As in the previous calculation, this contribution cancels the term proportional to $((u_{1}-u_{2})\wedge b)^{\mu\nu}$ in eq.~\eqref{finalangimpincludingsoftregion}. However, the additional contribution survives, yielding a non-vanishing total mechanical angular impulse at NLO,
%%%%%%%%%%%%%%%%%%%%%%%
\begin{align}\label{563}
\Delta J_{\rm tot}^{(1)\mu\nu}
=\frac{g^4}
{128M_{\psi}^4\pi^2|b|^2(\gamma^2-1)^2}
\left[\sqrt{\gamma^2-1}
-\gamma\operatorname{arccosh}\gamma\right]
\left[\left(\frac{v_1}{M_{\psi}}-\frac{v_2}{M_{\psi}}\right)
\wedge b\right]^{\mu\nu}.
\end{align}
%%%%%%%%%%%%%%%%%%%%%%%
We note that in this calculation we took the $\varepsilon\rightarrow 0$ limit before we took the on-shell limit $x\rightarrow 0$. The previous calculation corresponds to the reverse ordering and this is precisely the order-of-limits ambiguity that we discussed at the start of the calculation.

We end this part of the discussion by arguing that within the undressed KMOC formalism, the second approach is inconsistent with angular momentum conservation for the system and thus the first prescription is the correct approach. Assuming there is no incoming radiation in the initial state, it is not difficult to see that the flux of any quantity, for the three species (graviton, photon and scalar) of massless particles, radiated out to null infinity starts at NNLO or $\mathcal{O}(g^6)$ as shown in Section~\ref{sec:radiated_momentum}, where the radiated momenta appear first at $\mathcal{O}(g^6)$. This is because the global observable, schematically, would depend on the scattering amplitudes as follows 
%%%%%%%%%%%%%%%%%%%%%%%
\begin{equation}
    A^{*}_{5}\times A_{5}\,.
\end{equation}
%%%%%%%%%%%%%%%%%%%%%%%
This contribution arises at $\mathcal{O}(G^{3})$ in gravity, $\mathcal{O}(e^{6})$ in electrodynamics, and $\mathcal{O}(g^6)$ in scalar Yukawa theory. Thus, we see that eq.~\eqref{563} is in contradiction with angular momentum conservation. Thus, the first approach of imposing the on-shell condition first and then evaluating the integrals is consistent with angular momentum conservation and is the correct prescription.

Moreover, it is also important to note that the second approach of treating $x=q\cdot v_{1}$ as a new physical scale is not completely justifiable within the KMOC formalism, as observables are evaluated using on-shell scattering amplitudes. This had already been pointed out in \cite{Biswas:2024ept}, which, instead, uses causal response functions to compute the angular momentum impulse. In contrast, the worldline QFT formulation of \cite{Mogull:2025cfn} describes particle trajectories at finite proper time, providing a natural setting for retaining such a scale during the loop integration.
 
The discrepancy between the vanishing total mechanical angular impulse obtained within the undressed KMOC
formalism, eq.~\eqref{finalundangimp}, and the non-vanishing scalar-field angular-momentum flux in eq.~\eqref{angfluxfinal} motivates a refinement of the asymptotic-state description within the KMOC. Following the construction developed in~\cite{elkhidir2024radiationreactionloop, Elkhidir2026}, we now investigate the effect of coherent soft dressing on the mechanical angular impulse at NLO.

In theories involving massless mediators, the asymptotic massive particles are accompanied by long-range fields. The soft components of these fields can be incorporated into the asymptotic states through coherent dressings rather than described by bare Fock states~\cite{Chung:1965zza, Kulish:1970ut}. This raises a distinct question from the mechanical calculation: how are classical scattering observables modified when the asymptotic soft sector is incorporated directly into the incoming state?

Unlike the linear-momentum operator, which acts multiplicatively in momentum space, the orbital angular-momentum operator contains derivatives with respect to the particle momenta. In position space, the same effect may be interpreted as a shift of the coordinate data conjugate to the momentum, and hence of the effective impact parameter entering the orbital angular momentum~\cite{Elkhidir2026}. The angular impulse therefore provides a natural probe of the asymptotic soft cloud.

Our objective is to isolate the dressing-induced contribution to the mechanical angular impulse and evaluate it directly within the perturbative KMOC formalism using the soft-dressing prescription given in~\cite{Elkhidir2026}. We therefore replace the bare incoming massive-particle state with one accompanied by a coherent cloud of soft mediators. The corresponding dressed one-particle state is given by
%%%%%%%%%%%%%%%%%%%%%%%%
\begin{equation}\label{eq:dressing_general}
|p,\mathrm{dressed}\rangle
=
\exp\!\left[
i\int d\Phi(k,p)\,
A^\dagger(p)A(p)
\left(
F_p(k)a^\dagger(k)
+\bar F_p(k)a(k)
\right)
\right]
|p\rangle .
\end{equation}
%%%%%%%%%%%%%%%%%%%%%%%%
Here, $A^\dagger(p)$ and $A(p)$ create and annihilate the massive scalar, while $a^\dagger(k)$ and $a(k)$ act on the massless mediator sector. The shape function $F_p(k)$ specifies the coherent soft cloud associated with a massive particle of momentum $p$.

In the asymptotic region, the long-range field sourced by the massive particle becomes time-independent. Its Fourier transform is therefore localized at zero frequency, motivating the dressing profile
%%%%%%%%%%%%%%%%%%%%%%%%
\begin{equation}\label{eq:zero_frequency_shape}
F_p(k)
=
\hat{\delta}(\omega)\,T_p(n),
\qquad
k^\mu=\omega n^\mu,
\qquad
n^\mu=(1,\hat{\mathbf{x}}).
\end{equation}
%%%%%%%%%%%%%%%%%%%%%%%%
with $T_p(n)$ real. The dressing may then be expressed through the Hermitian soft charge
%%%%%%%%%%%%%%%%%%%%%%%%
\begin{equation}\label{eq:soft_dressing_charge}
Q_s[T]
=
\int d\Phi(k,p)\,
A^\dagger(p)A(p)\,
\hat{\delta}(\omega)\,T_p(n)
\left[
a^\dagger(k)+a(k)
\right].
\end{equation}
%%%%%%%%%%%%%%%%%%%%%%%%
The corresponding dressed two-particle state is then
%%%%%%%%%%%%%%%%%%%%%%%%
\begin{equation}\label{eq:soft_dressed_initial_state}
|\psi[T]\rangle
=
e^{iQ_s[T]}|\psi\rangle ,
\end{equation}
%%%%%%%%%%%%%%%%%%%%%%%%
where $|\psi\rangle$ is the undressed KMOC state introduced in eq.~\eqref{eq:kmoc_initial_state}.

The soft charge is not conserved independently under scattering. Following Ref.~\cite{Elkhidir2026}, we introduce a compensating hard charge $Q_h[T]$ such that the total asymptotic charge
%%%%%%%%%%%%%%%%%%%%%%%%
\begin{equation}\label{eq:total_asymptotic_charge}
Q[T]
=
Q_s[T]+Q_h[T]
\end{equation}
%%%%%%%%%%%%%%%%%%%%%%%%
is conserved, i.e.
%%%%%%%%%%%%%%%%%%%%%%%%
\begin{equation}\label{eq:conserved_asymptotic_charge}
[\mathbb{S},Q[T]]
=
0.
\end{equation}
%%%%%%%%%%%%%%%%%%%%%%%%
Equivalently,
%%%%%%%%%%%%%%%%%%%%%%%%
\begin{equation}\label{eq:hard_soft_commutator_relation}
[\mathbb{S},Q_h[T]]
=
-
[\mathbb{S},Q_s[T]].
\end{equation}
%%%%%%%%%%%%%%%%%%%%%%%%
The variation of the hard charge thus compensates for that of the soft charge, ensuring conservation of the total asymptotic charge.

The commutator of the soft charge may be separated according to whether the soft mediator attaches to a massless or massive external leg,
%%%%%%%%%%%%%%%%%%%%%%%%
\begin{equation}\label{eq:soft_commutator_decomposition}
[\mathbb{S},Q_s[T]]
=
C_0+C_M .
\end{equation}
%%%%%%%%%%%%%%%%%%%%%%%%
Correspondingly, we can do the same for $Q_h$ i.e., we can write
% and correspondingly define
%%%%%%%%%%%%%%%%%%%%%%%%
\begin{equation}\label{eq:app_hard_charge_decomposition}
Q_h
=
Q_{h,0}+Q_{h,M},
\end{equation}
%%%%%%%%%%%%%%%%%%%%%%%%
In scalar Yukawa theory, the massless scalar has no self-interaction, so the massless-sector contribution vanishes, i.e., $C_0=0=Q_{h,0}$. The compensating hard charge is therefore determined entirely by the massive sector,
%%%%%%%%%%%%%%%%%%%%%%%%
\begin{equation}\label{eq:scalar_yukawa_massless_soft_sector}
Q_h=Q_{h,M},
\qquad
[S,Q_{h,M}]=-C_M.
\end{equation}
%%%%%%%%%%%%%%%%%%%%%%%%
The explicit construction and expression for $Q_h$, including the separation into same-leg and different-leg attachments, are presented in Appendix \ref{app:hard_charge_derivation}.

Before proceeding to the angular impulse, we examine the effect of the coherent dressing on the asymptotic scalar-field data. Following the construction of Ref.~\cite{Elkhidir2025}, the expectation value of the scalar field in the outgoing dressed state at leading classical radiative order is given by
%%%%%%%%%%%%%%%%%%%%%%%%
\begin{equation}
\begin{aligned}
\langle\Phi(u,n)\rangle_{\rm sd}
&=\langle\psi|e^{-iQ_s}S^\dagger
\Phi(u,n)Se^{iQ_s}|\psi\rangle\\
&=\langle\Phi(u,n)\rangle_{\rm und}
+\Phi_{\rm C}(n),
\end{aligned}
\end{equation}
%%%%%%%%%%%%%%%%%%%%%%%%
where $\Phi_{\rm C}(n)$ denotes the additional Coulombic field generated by the coherent soft dressing. Since the dressing profile or the shape function in eq.~\eqref{eq:zero_frequency_shape} has support only at zero frequency, $\Phi_C(n)$ is independent of the retarded time. Consequently,
%%%%%%%%%%%%%%%%%%%%%%%%
\begin{equation}
\begin{aligned}
\Delta\Phi_{\rm sd}^{(1)}(n)
&=\left.\int_{-\infty}^{+\infty}du\,
\partial_u\big(\langle\Phi(u,n)\rangle_{\rm und}
+\Phi_{\rm C}(n)\big)\right|_{\mathcal O(g^3)}\\
&=\Delta\Phi_{\rm und}^{(1)}(n),
\end{aligned}
\end{equation}
%%%%%%%%%%%%%%%%%%%%%%%%
Thus, although the coherent dressing modifies the Coulombic component of the asymptotic scalar field, it leaves the leading scalar memory, given in eq.~\eqref{changeinfieldfutinf}, unchanged. Nevertheless, such a modification can affect the angular-momentum flux, which depends on both the Coulombic field and the scalar memory.

A related feature arises in gravity, where the phase associated with the massless hard charge approaches unity in the soft limit. Nevertheless, the momentum derivatives in the orbital angular-momentum operator act non-trivially on this phase, yielding an additional contribution at $\mathcal O(G^4)$ associated with nonlinear memory \cite{Elkhidir2025}. In the scalar Yukawa theory considered here, the absence of elementary self-interactions of the massless mediator, and hence of the corresponding massless hard charge, precludes an analogous contribution through this mechanism.
%%%%%%%%%%%%%%%%%%%%%%%%%%%%%%%%%%%%%%%%%%%%%%%%%%%%%%%%%%%%%%%%%%%%%%%%
\subsection{Hard-charge eigenvalue for the incoming state}
\label{subsec:hard_charge_eigenvalue}
%%%%%%%%%%%%%%%%%%%%%%%%%%%%%%%%%%%%%%%%%%%%%%%%%%%%%%%%%%%%%%%%%%%%%%%%
We now specialize the asymptotic dressing to scalar Yukawa theory. Following Ref.~\cite{Elkhidir2026}, we choose 
%%%%%%%%%%%%%%%%%%%%%%%%
\begin{equation}\label{eq:scalar_yukawa_dressing_profile}
F_p(k)
=
-\frac{g}{2}\,
\hat{\delta}(2p\cdot k).
\end{equation}
%%%%%%%%%%%%%%%%%%%%%%%%
Comparing with this fixes the function $T_p(n)$ entering the soft charge. Defining the integrals
%%%%%%%%%%%%%%%%%%%%%%%%
\begin{equation}\label{eq:hard_charge_I_reduced}
\mathcal{I}_p(P)
=
-\frac{g^2}{2}\,\mathcal{I}(p,P) 
\end{equation}
%%%%%%%%%%%%%%%%%%%%%%%%
where
%%%%%%%%%%%%%%%%%%%%%%%%
\begin{equation}\label{eq:hard_charge_I_kinematic}
\mathcal{I}(p,P)
=
\int d\Phi(l)\,
\frac{\hat{\delta}(2p\cdot l)}
{2P\cdot l+i\epsilon},
\end{equation}
%%%%%%%%%%%%%%%%%%%%%%%%
and similarly
%%%%%%%%%%%%%%%%%%%%%%%%
\begin{equation}\label{eq:hard_charge_J_reduced}
\mathcal{I}_{self,p}(p)
=
-\frac{g^2}{2}\,\mathcal{I}_{self}(p),
\end{equation}
%%%%%%%%%%%%%%%%%%%%%%%%
with
%%%%%%%%%%%%%%%%%%%%%%%%
\begin{equation}\label{eq:hard_charge_J_kinematic}
\mathcal{I}_{self}(p)
=
\frac{1}{p^2-M_\psi^2}
\int d\Phi(l)\,
\hat{\delta}\!\left((p-l)^2-M_\psi^2\right).
\end{equation}
%%%%%%%%%%%%%%%%%%%%%%%%
The functions $\mathcal{I}(p,P)$ and $\mathcal{I}_{self}(p)$ therefore contain only the kinematic dependence of the hard charge.

Factoring out the coupling dependence, the hard-charge action on the incoming two-particle state can be written as
%%%%%%%%%%%%%%%%%%%%%%%%
\begin{equation}\label{eq:hard_charge_action_definition}
Q_h|p_1,p_2\rangle
=
g^2\,
Q^M_h(\{p\},\{p'\})
|p_1,p_2\rangle ,
\end{equation}
%%%%%%%%%%%%%%%%%%%%%%%%
where
%%%%%%%%%%%%%%%%%%%%%%%%
\begin{align}\label{eq:hard_charge_reduced_eigenvalue}
Q^M_h(\{p\},\{p'\})
=
-\frac{1}{2}&\Big[
\mathcal{I}(p_1,-p'_1)
+
\mathcal{I}_{self}(p_1)
+
\mathcal{I}(p_1,-p'_2)
+
\mathcal{I}(p_1,p_2)
\nonumber\\
&\quad+
\mathcal{I}(p_2,-p'_2)
+
\mathcal{I}_{self}(p_2)
+
\mathcal{I}(p_2,-p'_1)
+
\mathcal{I}(p_2,p_1)
\Big].
\end{align}
%%%%%%%%%%%%%%%%%%%%%%%%
Here, $\{p\}=(p_1,p_2)$ are the momenta in the initial bra state and $\{p'\}=(p'_1,p'_2)$ denote its conjugate, respectively. Although $Q_h$ acts on the incoming state, its eigenvalue retains a dependence on the outgoing kinematics through the soft attachments appearing in the conserved-charge construction. This dependence will become explicit through the momentum transfer introduced below.

Using the on-shell conditions for the massive external particles, the hard-charge factor can be expanded in the small momentum transfer. Combining the same-leg and different-leg contributions, we obtain
% Adding the two sectors and restoring the overall factor in eq.\,\eqref{eq:hard_charge_action_definition}, we obtain
%%%%%%%%%%%%%%%%%%%%%%%%
\begin{align}\label{eq:hard_charge_q_expansion}
Q_h|p_1,p_2\rangle
&=
\frac{g^2}{16\pi M_\psi^4}
\left[
\frac{1}{\gamma^2\beta^2}
-
\frac{\operatorname{arctanh}(\beta)}
{\gamma^2\beta^3}
+
\frac{1}{3}
\right]
q^2
|p_1,p_2\rangle
+
\mathcal{O}(q^4).
\end{align}
%%%%%%%%%%%%%%%%%%%%%%%%
The derivation is provided in Appendix \ref{app:hard_charge_derivation}. 
We see that the hard-charge eigenvalue begins at quadratic order in the momentum transfer. This $q^2$ dependence will be the relevant ingredient in the dressing-induced angular impulse, since the orbital angular-momentum operator acts through derivatives with respect to the hard momenta.

%%%%%%%%%%%%%%%%%%%%%%%%%%%%%%%%%%%%%%%%%%%%%%%%%%%%%%%%%%%%%%%%%%%%%%%%
\subsection{Dressing-induced angular impulse}
\label{subsec:dressing_induced_angular_impulse}
%%%%%%%%%%%%%%%%%%%%%%%%%%%%%%%%%%%%%%%%%%%%%%%%%%%%%%%%%%%%%%%%%%%%%%%%
Having determined the action of the hard charge on the incoming two-particle state, we now evaluate the corresponding modification of the orbital angular impulse. For the dressed state defined in eq.~\eqref{eq:soft_dressed_initial_state}, the change in the angular momentum of particle 1 is
%%%%%%%%%%%%%%%%%%%%%%%%
\begin{equation}\label{eq:dressed_angular_impulse}
\left\langle \Delta J_1^{\mu\nu}\right\rangle
=
\langle\psi[T]|
\mathbb{S}^\dagger
\mathbb{J}_1^{\mu\nu}
\mathbb{S}
|\psi[T]\rangle
-
\langle\psi[T]|
\mathbb{J}_1^{\mu\nu}
|\psi[T]\rangle .
\end{equation}
%%%%%%%%%%%%%%%%%%%%%%%%
The corresponding expression for the mechanical angular impulse evaluated using the undressed KMOC prescription is discussed in Appendix~\ref{app:ang_mom}. Here, our aim is to isolate the additional contribution generated by the soft dressing.

Using $|\psi[T]\rangle=e^{iQ_s[T]}|\psi\rangle$ together with the conservation of the total asymptotic charge,
$[\mathbb{S}, Q_s+Q_h]=0$, the dressing operators may be commuted through the scattering matrix. It is therefore convenient to introduce the transformed angular-momentum operator
%%%%%%%%%%%%%%%%%%%%%%%%
\begin{equation}\label{eq:dressed_angular_momentum_operator}
\widetilde{\mathbb{J}}_1^{\mu\nu}
\equiv
e^{-iQ[T]}
\mathbb{J}_1^{\mu\nu}
e^{iQ[T]}.
\end{equation}
%%%%%%%%%%%%%%%%%%%%%%%%
Writing $\mathbb{S}=1+i\mathbb{T}$ and using unitarity gives the usual KMOC decomposition,
%%%%%%%%%%%%%%%%%%%%%%%%
\begin{align}\label{eq:dressed_angular_impulse_T_decomposition}
\left\langle \Delta J_1^{\mu\nu}\right\rangle
&=
i\langle\psi|
e^{iQ_h[T]}
\left[
\widetilde{\mathbb{J}}_1^{\mu\nu},
\mathbb{T}
\right]
e^{-iQ_h[T]}
|\psi\rangle
\nonumber\\
&\quad+
\langle\psi|
e^{iQ_h[T]}
\mathbb{T}^\dagger
\left[
\widetilde{\mathbb{J}}_1^{\mu\nu},
\mathbb{T}
\right]
e^{-iQ_h[T]}
|\psi\rangle .
\end{align}
%%%%%%%%%%%%%%%%%%%%%%%%
At the leading order relevant for the dressing-induced contribution considered here, only the term linear in $\mathbb{T}$ contributes. Hence,
%%%%%%%%%%%%%%%%%%%%%%%%
\begin{equation}\label{eq:leading_dressed_angular_impulse}
\left\langle \Delta J_1^{\mu\nu}\right\rangle_{\mathrm{LO}}
=
i\langle\psi|
e^{iQ_h[T]}
\left[
\widetilde{\mathbb{J}}_1^{\mu\nu},
\mathbb{T}
\right]
e^{-iQ_h[T]}
|\psi\rangle .
\end{equation}
%%%%%%%%%%%%%%%%%%%%%%%%
The effect of the coherent cloud is therefore encoded entirely in the transformation of the orbital angular-momentum operator $\mathbb{J}_1^{\mu\nu}$ under the conserved asymptotic charge.

Although the two massive particles belong to the same scalar species, we distinguish them by their respective incoming wave packets. Accordingly, the orbital angular-momentum operator $\mathbb{J}_1^{\mu\nu}$ acts only on the momentum associated with particle 1 and is given by
%%%%%%%%%%%%%%%%%%%%%%%%
\begin{equation}\label{eq:orbital_angular_momentum_operator}
\mathbb{J}_1^{\mu\nu}
=
i\hbar
\int d\Phi(p)\,
A^\dagger(p)
\left(
p\wedge\partial_p
\right)^{\mu\nu}
A(p),
\end{equation}
%%%%%%%%%%%%%%%%%%%%%%%%
where
\(
(A\wedge B)^{\mu\nu}
\equiv
A^\mu B^\nu-A^\nu B^\mu
\).
The transformed operator in eq.~\eqref{eq:dressed_angular_momentum_operator} is obtained from the action of the conserved charge $Q=Q_s+Q_h$ on the massive creation and annihilation operators.

The transformation of the creation and annihilation operators follows from the Baker-Campbell-Hausdorff expansion,
%%%%%%%%%%%%%%%%%%%%%%%%
\begin{equation}\label{eq:dressed_creation_operator}
e^{-iQ[T]}A^\dagger(p)e^{iQ[T]}
=
A^\dagger(p)\,
e^{-iS(p)}
e^{\,-iQ_h^M(p)},
\end{equation}
%%%%%%%%%%%%%%%%%%%%%%%%
and
%%%%%%%%%%%%%%%%%%%%%%%%
\begin{equation}\label{eq:dressed_annihilation_operator}
e^{-iQ[T]}A(p)e^{iQ[T]}
=
A(p)\,
e^{iS(p)}
e^{iQ_h^M(p)}\,,
\end{equation}
%%%%%%%%%%%%%%%%%%%%%%%%
where we have defined the hard-charge in eq.~\eqref{eq:app_massive_hard_charge} and $S(p)$ is defined as
%%%%%%%%%%%%%%%%%%%%%%%%
\begin{equation}\label{eq:soft_dressing_phase}
S(p)
=
-\frac{g}{2\sqrt{\hbar}}
\int d\Phi(k)\,
\left[
a^\dagger(k)+a(k)
\right]
\hat{\delta}(2p\cdot k).
\end{equation}
%%%%%%%%%%%%%%%%%%%%%%%%
Substituting eqs.~\eqref{eq:dressed_creation_operator} and \eqref{eq:dressed_annihilation_operator} into eq.~\eqref{eq:orbital_angular_momentum_operator}, the momentum derivative acts not only on the hard annihilation operator but also on the two dressing phases. Applying the product rule gives
%%%%%%%%%%%%%%%%%%%%%%%%
\begin{align}\label{eq:transformed_angular_momentum_split}
\widetilde{\mathbb{J}}_1^{\mu\nu}
&=
\mathbb{J}_1^{\mu\nu}
+
i \hbar
\int d\Phi(p)\,
A^\dagger(p)
e^{-iS(p)} e^{\,-iQ_h^M(p)}
\left(
p\wedge\partial_p
\right)^{\mu\nu}
A(p)
e^{iS(p)} e^{\,iQ_h^M(p)}
\nonumber\\
&\equiv
\mathbb{J}_1^{\mu\nu}
+
\mathbb{J}_{1,\mathrm{sd}}^{\mu\nu}.
\end{align}
%%%%%%%%%%%%%%%%%%%%%%%%
The first term is the ordinary mechanical orbital angular momentum, whose KMOC contribution is discussed in App.~\ref{app:ang_mom}. The second term,
$\mathbb{J}_{1,\mathrm{sd}}^{\mu\nu}$, is generated entirely by the asymptotic dressing and is the quantity of interest here. It contains two possible sources of dressing dependence: the explicit coherent soft cloud through $S(p)$ and the momentum dependence of the compensating hard charge through $Q_h^M(p)$.
Substituting the decomposition in eq.~\eqref{eq:transformed_angular_momentum_split} into eq.~\eqref{eq:leading_dressed_angular_impulse}, the first term reproduces the ordinary mechanical angular impulse discussed in App.~\ref{app:ang_mom}. The additional contribution induced by the dressing is therefore
%%%%%%%%%%%%%%%%%%%%%%%%
\begin{equation}\label{eq:dressing_induced_angular_impulse_definition}
\left\langle\Delta J_1^{\mu\nu}\right\rangle_{\mathrm{sd}}
=
i\langle\psi|
e^{iQ_h[T]}
\left[
\mathbb{J}_{1,\mathrm{sd}}^{\mu\nu},
\mathbb{T}
\right]
e^{-iQ_h[T]}
|\psi\rangle .
\end{equation}
%%%%%%%%%%%%%%%%%%%%%%%%
Using the incoming wave-packet state, this becomes
%%%%%%%%%%%%%%%%%%%%%%%%
\begin{align}\label{eq:dressing_induced_angular_impulse_wavepacket}
\left\langle\Delta J_1^{\mu\nu}\right\rangle_{\mathrm{sd}}
&=
i
\int
d\Phi(p'_1)d\Phi(p'_2)d\Phi(p_1)d\Phi(p_2)\,
\phi(p_1,p_2)\phi^*(p'_1,p'_2)
e^{-ib\cdot(p'_1-p_1)/\hbar}
\nonumber\\
&\quad\times
\langle p'_1,p'_2|
e^{iQ_h[T]}
\left[
\mathbb{J}_{1,\mathrm{sd}}^{\mu\nu},
\mathbb{T}
\right]
e^{-iQ_h[T]}
|p_1,p_2\rangle .
\end{align}
%%%%%%%%%%%%%%%%%%%%%%%%
From eq.~\eqref{eq:transformed_angular_momentum_split}, the dressing correction contains derivatives of both the explicit soft phase $S(p)$ and the hard-charge eigenvalue $Q_h^M(p)$. In particular,
%%%%%%%%%%%%%%%%%%%%%%%%
\begin{equation}
\begin{aligned}
\label{eq:dressing_induced_angular_impulse_commutator}
\left\langle\Delta J_1^{\mu\nu}\right\rangle_{\mathrm{sd}}
&=
-\hbar
\int
d\Phi(p'_1)d\Phi(p'_2)d\Phi(p_1)d\Phi(p_2)d\Phi(p)\,
\phi(p_1,p_2)\phi^*(p'_1,p'_2)
e^{-ib\cdot(p'_1-p_1)/\hbar}
\nonumber\\
&\quad\times
\bra{ p'_1,p'_2}e^{iQ_h[T]}
\left[
A^\dagger(p)
e^{-iS(p)-iQ_h^M(p)}\right.\\
& \left. \quad \quad \quad \times
\left(
p\wedge\partial_p
\right)^{\mu\nu}
A(p)
e^{iS(p)+iQ_h^M(p)},
\mathbb{T}
\right]
e^{-iQ_h[T]}\ket{p_1,p_2} .
\end{aligned}
\end{equation}
%%%%%%%%%%%%%%%%%%%%%%%%
The derivative of the explicit soft phase is
%%%%%%%%%%%%%%%%%%%%%%%%
\begin{equation}\label{eq:soft_phase_derivative}
\frac{\partial S(p)}{\partial p_\nu}
=
-\frac{g}{\sqrt{\hbar}}
\int d\Phi(k)\,
k^\nu
\left[
a^\dagger(k)+a(k)
\right]
\hat{\delta}'(2p\cdot k).
\end{equation}
%%%%%%%%%%%%%%%%%%%%%%%%
Following the procedure outlined in Sections~\ref{sec:linimp} and \ref{sec:radiated_momentum}, we insert a complete set of intermediate on-shell states and express the resulting matrix elements in terms of scattering amplitudes. 
Using the explicit expressions derived in Appendix~\ref{app:soft_factorization}, and adopting the reversed-transition prescription for the primed coefficient, we evaluate the relevant dressing contributions at $\mathcal{O}(g^4)$. The momentum derivatives are performed before imposing the momentum-transfer relations. Introducing $q=p_1'-p_1=p_2-p_2'$ and expanding to linear order in $q$, we obtain
%%%%%%%%%%%%%%%%%%%%%%%%
\begin{align}\label{eq:dressing_induced_impulse_preclassical}
\left\langle\Delta J_1^{\mu\nu}\right\rangle_{\mathrm{sd}}
&=
-i g^2 C(\gamma)
\int d\Phi(p_1)d\Phi(p_2)\,
|\phi_1(p_1)|^2|\phi_2(p_2)|^2
\int\hat d^4q\,
\hat{\delta}(2p_1\cdot q+q^2)
\hat{\delta}(2p_2\cdot q-q^2)
\nonumber\\
&\quad\times
e^{-ib\cdot q/\hbar}\,
\mathcal{A}^{(0)}
(p_1,p_2\rightarrow p_1+q,p_2-q)
(p_1\wedge q)^{\mu\nu}\,,
\end{align}
%%%%%%%%%%%%%%%%%%%%%%%%
where
%%%%%%%%%%%%%%%%%%%%%%%%
\begin{equation}\label{eq:hard_charge_C_gamma}
C(\gamma)
\equiv
\frac{1}{16\pi M_\psi^4}
\left[
\frac{1}{\gamma^2\beta^2}
-
\frac{\operatorname{arctanh}(\beta)}
{\gamma^2\beta^3}
+
\frac{1}{3}
\right].
\end{equation}
%%%%%%%%%%%%%%%%%%%%%%%%
Thus, the entire leading soft-dressing correction is controlled by the quadratic momentum-transfer dependence of the hard charge and reduces to a single antisymmetric structure, $(p_1\wedge q)^{\mu\nu}$.

To extract the classical contribution, we rescale the momentum mismatch as
$q^\mu=\hbar\bar q^\mu$, $g \to g/\sqrt{\hbar}$ and use the tree-level four-point amplitude in eq.~\eqref{eq:LO_amp}. Keeping the leading term in the $\hbar\rightarrow0$ limit gives
%%%%%%%%%%%%%%%%%%%%%%%%
\begin{align}\label{eq:dressing_induced_impulse_classical_integral}
\left\langle\Delta J_1^{\mu\nu}\right\rangle_{\mathrm{sd}}
&=
i g^4 C(\gamma)
\int d\Phi(p_1)d\Phi(p_2)\,
|\phi_1(p_1)|^2|\phi_2(p_2)|^2
\nonumber\\
&\quad\times
\int\hat d^4\bar q\,
\hat{\delta}(2p_1\cdot\bar q)\,
\hat{\delta}(2p_2\cdot\bar q)\,
e^{-ib\cdot\bar q}\,
\frac{(p_1\wedge\bar q)^{\mu\nu}}
{\bar q^2}.
\end{align}
%%%%%%%%%%%%%%%%%%%%%%%%
The remaining Fourier integral is of the same form encountered in the leading-order linear impulse. Consequently, the dressing-induced angular impulse takes the form
%%%%%%%%%%%%%%%%%%%%%%%%
\begin{equation}\label{eq:soft_dressing_angular_impulse_final}
\left\langle\Delta J_1^{\mu\nu}\right\rangle_{\mathrm{sd}}
=
-\frac{g^4}{8\pi\gamma|\beta|\,M_\psi^2\,b^2}\,
C(\gamma)\,
(p_1\wedge b)^{\mu\nu},
\end{equation}
%%%%%%%%%%%%%%%%%%%%%%%%
where $C(\gamma)$ is defined in eq.~\eqref{eq:hard_charge_C_gamma}. Equivalently,
%%%%%%%%%%%%%%%%%%%%%%%%
\begin{align}\label{eq:soft_dressing_angular_impulse_explicit}
\left\langle\Delta J_1^{\mu\nu}\right\rangle_{\mathrm{sd}}
&=
-\frac{g^4}
{128\pi^2M_\psi^6\gamma|\beta|\,b^2}
\left[
\frac{1}{\gamma^2\beta^2}
-
\frac{\operatorname{arctanh}(\beta)}
{\gamma^2\beta^3}
+
\frac{1}{3}
\right]
(p_1\wedge b)^{\mu\nu}.
\end{align}
%%%%%%%%%%%%%%%%%%%%%%%%
The result is obtained directly from the perturbative angular-momentum expectation value in the KMOC framework, without invoking an eikonal resummation of the scattering amplitudes. The calculation therefore makes explicit how the momentum dependence of the compensating hard charge enters the mechanical angular impulse through the momentum derivatives in the orbital angular-momentum operator.

In the COM frame, with equal and opposite velocities, the spatial part of the angular impulse due to soft-dressing is given by
%%%%%%%%%%%%%%%%%%%%%%%%
\begin{align}
\label{eq:soft_dressing_angular_impulse_in_com}
\left\langle\Delta \mathbf J_1\right\rangle_{\mathrm{sd}}
&=
\frac{g^4}{2(8\pi)^3 M_{\psi}^5  \gamma_{cm}}\,
\left(
\frac{4\pi}{3}
-
\mathcal I_{12}
\right)
\frac{\hat{\mathbf{z}}\times \mathbf b}{|\mathbf b|^2}\,= -\frac{1}{2}\Delta \mathbf J_{\phi,\rm out}\,,
\end{align} 
%%%%%%%%%%%%%%%%%%%%%%%%
where $\mathcal I_{12}$ is defined in eq.~\eqref{arctanint}.

As a consistency check of our perturbative calculation, we have independently reproduced the dressing-induced
shift in the impact parameter following the eikonal construction of Ref.~\cite{Elkhidir2026}. The spatial angular impulse inferred from this shift agrees with our result in eq.~\eqref{eq:soft_dressing_angular_impulse_in_com}.

Several features of eq.~\eqref{eq:soft_dressing_angular_impulse_final} are worth emphasizing. First, the dressing-induced contribution starts at $\mathcal{O}(g^4)$. This follows directly from the structure of the calculation: the momentum-dependent hard-charge phase begins at $\mathcal{O}(g^2)$, while the scattering amplitude supplying the impulse contributes a further factor of $g^2$. The effect is therefore parametrically distinct from the leading mechanical angular impulse of the undressed state discussed in App.~\ref{app:ang_mom}.

An important point is that this effect does not rely on a local gauge symmetry. In gauge theory and gravity, coherent dressings are closely related to large gauge transformations and BMS transformations, respectively, whereas the scalar Yukawa theory considered here possesses no analogous gauge redundancy. Nevertheless, the same soft-factorization mechanism generates a non-trivial shift of the scattering data. This illustrates that the connection between asymptotic dressing and angular momentum is more general than its gauge-theory realization and is already present in a simple long-range scalar theory~\cite{Elkhidir2026}.

Finally, the correction arises from the asymptotic state itself rather than from an additional real-radiation process. In the elastic matrix element considered above, the explicit coherent-cloud contribution proportional to $\partial_p S(p)$ vanishes, while the surviving effect is entirely encoded in the compensating hard charge. The dressed angular impulse therefore cleanly separates the influence of the asymptotic soft sector from the mechanical angular-momentum transfer generated by the hard scattering.
%%%%%%%%%%%%%%%%%%%%%%%%%%%%%%%%%%%%%%%%%%%%%%%%%%%%%%%%%%%%%%%%%%%%%%%%
\section{Summary and discussion}
\label{sec:discussion_summary}
%%%%%%%%%%%%%%%%%%%%%%%%%%%%%%%%%%%%%%%%%%%%%%%%%%%%%%%%%%%%%%%%%%%%%%%%
We have investigated classical scattering observables in scalar Yukawa theory using the KMOC formalism. For two equal-mass particles interacting through a massless scalar mediator, we evaluated the linear impulse through next-to-leading order, derived the leading classical radiation kernel, and computed the dressing-induced orbital angular impulse. The analysis exhibits the cancellation of superclassical contributions in the NLO impulse and demonstrates how the momentum dependence of an asymptotic hard-charge phase generates a nontrivial angular-momentum contribution at $\mathcal{O}(g^4)$.

We first considered the linear impulse, beginning with the leading-order contribution arising from single massless-scalar exchange, given by eq.~\eqref{eq:final_LO_imp},
%%%%%%%%%%%%%%%%%%%%%%%%
\begin{equation}\label{eq:summary_LO_impulse}
\Delta p_1^{\mu,(0)}
=
-\frac{g^2}
{8\pi M_\psi^2\sqrt{\gamma^2-1}}
\frac{b^\mu}{|\mathbf{b}|^2}.
\end{equation}
%%%%%%%%%%%%%%%%%%%%%%%%
The resulting impulse is transverse to the incoming trajectories and directed toward the other particle, reflecting the attractive nature of the scalar-mediated interaction. Its magnitude exhibits the characteristic $1/|\mathbf{b}|$ dependence associated with long-range scattering. Unlike scalar QED, the non-derivative Yukawa interaction retains an explicit dependence on the masses of the scattering particles and lacks the additional relativistic factor of $\gamma$ arising from the momentum-dependent scalar–photon vertex.

At next-to-leading order, the calculation involves both the one-loop four-point amplitude and the elastic two-particle unitarity cut. We demonstrated that the superclassical terms cancel upon combining these contributions, yielding a finite classical result. The finite one-loop contribution vanishes in the present calculation, so that the NLO impulse arises entirely from the elastic unitarity-cut contribution, yielding the result in eq.~\eqref{eq:nlo_imp_final}, given by the following expression
%%%%%%%%%%%%%%%%%%%%%%%%
\begin{equation}\label{eq:summary_NLO_impulse}
\Delta p_1^{\mu,(1)}
=
\frac{-g^4(\gamma+1)}
{128\pi^2M_\psi^5(\gamma^2-1)^2|\mathbf b|^2}
\left(
u_1^\mu-u_2^\mu
\right).
\end{equation}
%%%%%%%%%%%%%%%%%%%%%%%%
The cancellation of the superclassical terms illustrates the essential role of unitarity in extracting a finite classical observable within the KMOC framework. The NLO impulse also exhibits a distinct kinematic structure compared with the leading-order result. While the LO impulse is transverse to the incoming momenta and falls as (1/|b|), the NLO contribution lies in the plane spanned by the incoming four-velocities and decreases as $1/|\mathbf b|^2$.

We also determined the leading contribution to the radiated momentum. Since the incoming state contains no massless scalar quanta, the radiated-momentum observable receives contributions only from the term quadratic in the transition matrix. The leading radiative process is described by the tree-level five-point amplitude at $\mathcal{O}(g^3)$, yielding a radiated momentum at $\mathcal{O}(g^6)$. We derived the corresponding classical radiation kernel, which contains the contributions from emission by either of the two massive particles and retains their interference through the impact-parameter phase. These results establish the perturbative hierarchy
%%%%%%%%%%%%%%%%%%%%%%%%
\begin{equation}\label{eq:summary_perturbative_hierarchy}
\Delta p_{\rm LO}\sim g^2,
\qquad
\Delta p_{\rm NLO}\sim g^4,
\qquad
R^\mu_{\rm LO}\sim g^6.
\end{equation}
%%%%%%%%%%%%%%%%%%%%%%%%
This hierarchy distinguishes the orders at which elastic momentum-transfer corrections and real scalar radiation first contribute to the corresponding observables.

We also evaluated the mechanical angular impulse at NLO within the undressed KMOC formalism. The presence of derivatives of the on-shell delta functions, $\delta_{i}'(q)$, introduces an order-of-limits ambiguity in the evaluation of the relevant integrals. As discussed in Section~\ref{subsec:orderoflimitsamb}, imposing the classical on-shell constraints before performing the loop integration yields a vanishing total mechanical angular impulse as given by eq.~\eqref{finalundangimp},
%%%%%%%%%%%%%%%%%%%%%%%%
\begin{equation}
    \Delta J_{\mathrm{tot}}^{(1)\mu\nu}
    = \Delta J_1^{(1)\mu\nu}+\Delta J_2^{(1)\mu\nu}=0.
\end{equation}
%%%%%%%%%%%%%%%%%%%%%%%%
This result is consistent with angular-momentum conservation within the undressed KMOC formalism, in which there is no angular-momentum flux for the massless scalar at this order. Reversing the order of these limits, however, gives rise to an additional finite contribution to the total mechanical angular impulse, which is inconsistent with angular-momentum conservation within the undressed KMOC formulation.

We subsequently investigated the influence of coherent soft dressing on the orbital angular impulse. To account for the infrared structure associated with the massless scalar interaction, we constructed asymptotic scattering states dressed by coherent clouds of soft scalar quanta. Within this construction, we introduced a soft charge $Q_s[T]$ and a corresponding hard charge $Q_h[T]$, which together define the conserved asymptotic charge, satisfying
%%%%%%%%%%%%%%%%%%%%%%%%
\begin{equation}\label{eq:summary_conserved_charge}
Q[T]=Q_s[T]+Q_h[T],
\qquad
[\mathbb S,Q[T]]=0.
\end{equation}
%%%%%%%%%%%%%%%%%%%%%%%%
For the scalar Yukawa theory considered here, the absence of self-interactions of the massless mediator simplifies the hard-charge construction, whose contribution is determined by the soft massless mediator getting attached to the massive external legs. Evaluating the action of the hard charge on the two-particle state, we obtain an eigenvalue whose leading non-trivial dependence is quadratic in the momentum mismatch $q$, given by eq.~\eqref{Qhexpansioninq}
%%%%%%%%%%%%%%%%%%%%%%%%
\begin{align}\label{eq:summary_hard_charge}
Q_h|p_1,p_2\rangle
&=
\frac{g^2}{16\pi M_\psi^4}
\left[
\frac{1}{\gamma^2\beta^2}
-
\frac{\operatorname{arctanh}(\beta)}
{\gamma^2\beta^3}
+
\frac{1}{3}
\right]
q^2
|p_1,p_2\rangle
+
\mathcal{O}(q^4).
\end{align}
%%%%%%%%%%%%%%%%%%%%%%%%
The momentum dependence of the hard charge is particularly significant for orbital angular momentum, whose momentum-space representation involves derivatives with respect to the massive-particle momenta. Consequently, the asymptotic dressing can modify the angular-momentum observable through derivatives of the hard-charge phase involved in the expression of the orbital angular momentum, generating a finite, non-vanishing correction to the orbital angular impulse. The resulting dressing-induced contribution is given by eq.~\eqref{eq:soft_dressing_angular_impulse_explicit},
%%%%%%%%%%%%%%%%%%%%%%%
\begin{align}\label{eq:summary_soft_dressed_angular_impulse}
\left\langle
\Delta J_1^{\mu\nu}
\right\rangle_{\mathrm{sd}}
&=
-\frac{g^4}
{128\pi^2M_\psi^6\gamma|\beta|\,b^2}
\left[
\frac{1}{\gamma^2\beta^2}
-
\frac{\operatorname{arctanh}(\beta)}
{\gamma^2\beta^3}
+
\frac{1}{3}
\right]
(p_1\wedge b)^{\mu\nu}.
\end{align}
%%%%%%%%%%%%%%%%%%%%%%%%
The correction has the orbital tensor structure $(p_1\wedge b)^{\mu\nu}$, reflecting its dependence on the incoming momentum and the transverse separation of the scattering particles. Its magnitude decreases as (1/|b|), demonstrating that the dressing-induced contribution retains a long-range dependence on the scattering geometry. Moreover, the correction appears at $\mathcal{O}(g^4)$, whereas the leading radiated momentum begins at $\mathcal{O}(g^6)$. This difference highlights that orbital angular momentum can be sensitive to the infrared structure of asymptotic states even at perturbative orders where real scalar radiation does not yet contribute to the radiated-momentum observable.

Importantly, this correction arises from the momentum dependence of the asymptotic hard-charge phase rather than from the emission of finite-energy scalar quanta. It therefore captures an effect of the soft dressing on the definition and expectation value of orbital angular momentum, distinct from the radiative momentum carried away during scattering.

The dressing-induced angular impulse also admits a direct physical interpretation in terms of the angular momentum carried by the scalar field. Computing the flux through $\mathscr{I}^+$ from the scalar stress tensor, eqs.\eqref{stresstensor}--\eqref{angfluxvectornotaion}, we found that it is already non-zero at $\mathcal{O}(g^4)$. It is sourced by the change in the Coulombic scalar field, $\Delta\Phi^{(1)}$, induced by the leading-order impulse, and not by real emission, which enters the radiated momentum only at $\mathcal{O}(g^6)$. In the centre-of-momentum frame, the flux is given by eq.~\eqref{angfluxfinal}
%%%%%%%%%%%%%%%%%%%%%
\begin{equation}
\begin{split}
\Delta \mathbf J_{\phi,\rm out}
=
\frac{g^4}{(8\pi)^3 M_{\psi}^5  \gamma_{cm}}\,
\frac{1}{|\mathbf b|^2}\,
\left(
\frac{4\pi}{3}
-
\mathcal I_{12}
\right)
\mathbf b\times\hat{\mathbf z}\,,
\end{split}
\end{equation}
%%%%%%%%%%%%%%%%%%%%%%%%%
with $\mathcal I_{12}$ defined in eq.~\eqref{arctanint}. The undressed asymptotic-state calculation does not capture this dressing-dependent contribution. Incorporating the coherent soft dressing together with its compensating hard charge yields a non-vanishing mechanical angular impulse whose spatial component compensates the scalar-field angular-momentum flux in the configuration considered, as given by eq.~\eqref{eq:soft_dressing_angular_impulse_in_com}
%%%%%%%%%%%%%%%%%%%%%%
\begin{align}
\left\langle\Delta \mathbf J_1\right\rangle_{\mathrm{sd}}
&=
\frac{g^4}{2(8\pi)^3 M_{\psi}^5  \gamma_{cm}}\,
\frac{1}{|\mathbf b|^2}\,
\left(
\frac{4\pi}{3}
-
\mathcal I_{12}
\right)
(\hat{\mathbf{z}}\times \mathbf b)= -\frac{1}{2}\Delta \mathbf J_{\phi,\rm out}.
\end{align} 
%%%%%%%%%%%%%%%%%%%%%%%%
The two calculations are independent: one is based on the coherent soft dressing of the incoming state within the KMOC formalism, while the other is based on the classical stress-energy tensor. Nevertheless, both yield the same velocity dependence. For the equal-mass configuration considered here, the total spatial dressing-induced mechanical angular impulse exactly compensates the scalar-field angular-momentum flux through future null infinity, establishing spatial angular-momentum conservation at $\mathcal{O}(g^4)$ in the centre-of-momentum frame. Furthermore, the spatial components of the dressing-induced angular impulse agree with the result obtained in Ref.~\cite{Elkhidir2026}, providing an additional consistency check of our perturbative calculation.

In summary, the different observables studied here probe complementary aspects of classical scattering. The LO impulse captures the direct long-range momentum transfer, the NLO calculation demonstrates the interplay between virtual and unitarity contributions in obtaining the classical limit, the radiation kernel describes the first real-emission process, and the soft-dressed angular impulse reveals the sensitivity of orbital observables to the infrared structure of the asymptotic state. 

Although the angular momentum carried by the scalar field was obtained here from the classical stress tensor, an independent derivation of this flux directly within the KMOC framework, through the expectation value of the scalar-field angular-momentum operator, would be particularly interesting. Such a calculation would provide an independent amplitude-based check of existing results for angular momentum radiated by scalar fields in binary systems \cite{hait2026determinationangularmomentumradiated}, while establishing a correspondence between the scattering-amplitude description and radiation generated by classical orbital motion. Furthermore, investigating the relationship between the angular momentum carried by the scalar field and the changes in the orbital angular momentum of both massive particles could provide a more complete understanding of angular-momentum conservation in long-range scalar interactions.

\acknowledgments

The authors acknowledge the use of \texttt{Mathematica}~\cite{Mathematica} for symbolic computations and algebraic simplifications. AI tools, ChatGPT (OpenAI) and Claude (Anthropic), were used in a limited and targeted manner to assist in the evaluation of specific integrals arising in the calculation of the undressed mechanical angular impulse, particularly in subsection~\ref{subsec:orderoflimitsamb} and verification of the calculation in Appendix~\ref{app:ang_mom}. Brijanshi acknowledges support from the Indian Institute of Science Education and Research, Pune. A.M. would like to thank Alok Laddha, Samim Akhtar and Nirmal Ghorai for discussions during the course of this project. A.T. thanks the organisers and participants of the Amplitudes 2026 conference at Queen Mary University of London, and StarDust 2026, the astroparticle physics discussion meeting, at TIFR, Mumbai, for hospitality and discussions.

\appendix

%%%%%%%%%%%%%%%%%%%%%%%%%%%%%%%%%%%%%%%%%%%%%%%%
\section{Details of the NLO impulse}
\label{app:nlo_impulse_details}
%%%%%%%%%%%%%%%%%%%%%%%%%%%%%%%%%%%%%%%%%%%%%%%%
In this appendix we collect the intermediate steps used in deriving the finite NLO kernel and in evaluating the cut-box contribution quoted in Section~\ref{subsec:nlo_linear_impulse}. We begin with the subleading terms that survive after the cancellation of the superclassical $\mathcal O(\hbar^{-1})$ contribution.

After the shift $\bar\ell'=\bar q-\bar\ell$, the one-loop superclassical piece can be written as
%%%%%%%%%%%%%%%%%%%%%%%%
\begin{equation}\label{eq:app_nlo_one_loop_shifted}
\mathcal{B}_{\Box,-1}+\mathcal{B}_{\times,-1}
=
-\frac{1}{4\hbar^2}
\int\hat{d}^4\bar\ell'\,
\frac{
\hat{\delta}\!\left(\frac{\hbar}{2}\bar q^2-p_2\cdot\bar\ell'\right)
}{
\bar\ell'^2(\bar\ell'-\bar q)^2
\left(-\frac{\hbar}{2}\bar q^2-p_1\cdot\bar\ell'+i\epsilon\right)
}.
\end{equation}
%%%%%%%%%%%%%%%%%%%%%%%%
Expanding to the first subleading order gives
%%%%%%%%%%%%%%%%%%%%%%%%
\begin{equation}\label{eq:app_nlo_one_loop_subleading}
\left[\mathcal{B}_{\Box,-1}+\mathcal{B}_{\times,-1}\right]_{\mathcal O(\hbar^{-1})}
=
-\frac{1}{8\hbar}
\int\hat{d}^4\bar\ell\,
\frac{
\bar q^2
\left[
\hat{\delta}(p_2\cdot\bar\ell)
-i\epsilon\,\hat{\delta}'(p_2\cdot\bar\ell)
+(p_1\cdot\bar\ell)\hat{\delta}'(p_2\cdot\bar\ell)
\right]
}{
\bar\ell^2(\bar\ell-\bar q)^2
(p_1\cdot\bar\ell-i\epsilon)^2
}.
\end{equation}
%%%%%%%%%%%%%%%%%%%%%%%%
Similarly, the cut-box term gives
%%%%%%%%%%%%%%%%%%%%%%%%
\begin{equation}\label{eq:app_nlo_cut_subleading}
\left[\slashed B_{-1}^{\mu}\right]_{\mathcal O(\hbar^{-1})}
=
\frac{i}{8\hbar}
\int\hat{d}^4\bar\ell\,
\frac{
(\bar\ell^\mu-\bar q^\mu)\bar q^2
\left[
\hat{\delta}(p_2\cdot\bar\ell)\hat{\delta}'(p_1\cdot\bar\ell)
-\hat{\delta}(p_1\cdot\bar\ell)\hat{\delta}'(p_2\cdot\bar\ell)
\right]
}{
\bar\ell^2(\bar\ell-\bar q)^2
}.
\end{equation}
%%%%%%%%%%%%%%%%%%%%%%%%
Combining eqs.\,\eqref{eq:app_nlo_one_loop_subleading} and \eqref{eq:app_nlo_cut_subleading} with the explicit $\mathcal{B}_{\Box,0}$, $\mathcal{B}_{\times,0}$, and $\slashed B_0^\mu$ terms, and using
%%%%%%%%%%%%%%%%%%%%%%%%
\begin{equation}\label{eq:app_nlo_delta_prime_identity}
\frac{i}{(x-i\epsilon)^2}
-\frac{i}{(x+i\epsilon)^2}
=
\hat{\delta}'(x),
\end{equation}
%%%%%%%%%%%%%%%%%%%%%%%%
one obtains the finite kernels given in eqs.\,\eqref{eq:nlo_one_loop_finite} and \eqref{eq:nlo_cut_finite}. Terms that appear with opposite signs in the one-loop and cut-box sectors cancel in their sum; they have therefore not been displayed separately here.

To evaluate the cut-box kernel, we substitute $p_1^2=p_2^2=M_\psi^2$ and decompose the loop momentum as
%%%%%%%%%%%%%%%%%%%%%%%%
\begin{equation}\label{eq:app_nlo_loop_decomposition}
\bar\ell^\mu
=
\beta_1p_2^\mu+\beta_2p_1^\mu+\bar\ell_\perp^\mu,
\qquad
p_i\cdot\bar\ell_\perp=0,
\qquad
y_i=p_i\cdot\bar\ell.
\end{equation}
%%%%%%%%%%%%%%%%%%%%%%%%
Solving for the longitudinal coefficients gives
%%%%%%%%%%%%%%%%%%%%%%%%
\begin{equation}\label{eq:app_nlo_beta_coefficients}
\beta_1
=
\frac{(p_1\cdot p_2)y_1-M_\psi^2y_2}{D},
\qquad
\beta_2
=
\frac{(p_1\cdot p_2)y_2-M_\psi^2y_1}{D},
\qquad
D=(p_1\cdot p_2)^2-M_\psi^4.
\end{equation}
%%%%%%%%%%%%%%%%%%%%%%%%
The measure consequently becomes
%%%%%%%%%%%%%%%%%%%%%%%%
\begin{equation}\label{eq:app_nlo_loop_measure}
\hat{d}^4\bar\ell
=
\frac{1}{\sqrt D}\,
\hat{d}^2\bar\ell_\perp\,
\hat{d}y_1\,
\hat{d}y_2.
\end{equation}
%%%%%%%%%%%%%%%%%%%%%%%%
For the derivative delta functions we use
%%%%%%%%%%%%%%%%%%%%%%%%
\begin{equation}\label{eq:app_nlo_delta_derivative}
\int dx\,f(x)\hat{\delta}^{(n)}(x)
=
(-1)^n f^{(n)}(0).
\end{equation}
%%%%%%%%%%%%%%%%%%%%%%%%
Applying this identity to the cut-box kernel gives
%%%%%%%%%%%%%%%%%%%%%%%%
\begin{align}\label{eq:app_nlo_cut_derivatives}
\left.
\frac{\partial f^\mu}{\partial y_1}
\right|_{y_i=0}
&=
\frac{
\left[(p_1\cdot p_2)p_2^\mu-M_\psi^2p_1^\mu\right]
\bar\ell_\perp\cdot(\bar\ell_\perp-\bar q_\perp)
}{
D\,\bar\ell_\perp^2(\bar\ell_\perp-\bar q_\perp)^2
},
\nonumber\\
\left.
\frac{\partial f^\mu}{\partial y_2}
\right|_{y_i=0}
&=
\frac{
\left[(p_1\cdot p_2)p_1^\mu-M_\psi^2p_2^\mu\right]
\bar\ell_\perp\cdot(\bar\ell_\perp-\bar q_\perp)
}{
D\,\bar\ell_\perp^2(\bar\ell_\perp-\bar q_\perp)^2
}.
\end{align}
%%%%%%%%%%%%%%%%%%%%%%%%
where
%%%%%%%%%%%%%%%%%%%%%%%%
\begin{equation}\label{eq:app_nlo_f_function}
f^\mu
=
\frac{\bar\ell^\mu\,\bar\ell\cdot(\bar\ell-\bar q)}
{\bar\ell^2(\bar\ell-\bar q)^2}.
\end{equation}
%%%%%%%%%%%%%%%%%%%%%%%%
It follows that
%%%%%%%%%%%%%%%%%%%%%%%%
\begin{equation}\label{eq:app_nlo_cut_kernel_general}
\mathcal{K}_{\rm cut}^{\mu,(1)}
=
\frac{i}{8D^{3/2}}
\left[
(p_1\cdot p_2+M_\psi^2)p_2^\mu
-(p_1\cdot p_2+M_\psi^2)p_1^\mu
\right]
\int\hat{d}^2\bar\ell_\perp\,
\frac{
\bar\ell_\perp\cdot(\bar\ell_\perp-\bar q_\perp)
}{
\bar\ell_\perp^2(\bar\ell_\perp-\bar q_\perp)^2
}.
\end{equation}
%%%%%%%%%%%%%%%%%%%%%%%%
The external on-shell delta functions similarly restrict $\bar q^\mu$ to the transverse plane and provide a second factor $D^{-1/2}$. Introducing
$\bar k_\perp=\bar q_\perp-\bar\ell_\perp$, the remaining convolution factorizes into two identical Fourier integrals,
%%%%%%%%%%%%%%%%%%%%%%%%
\begin{equation}\label{eq:app_nlo_fourier}
\int\hat{d}^2k_\perp\,
e^{-ib\cdot k_\perp}
\frac{k_\perp^\mu}{k_\perp^2}
=
-\frac{i}{2\pi}\frac{b^\mu}{b^2}.
\end{equation}
%%%%%%%%%%%%%%%%%%%%%%%%
This yields
%%%%%%%%%%%%%%%%%%%%%%%%
\begin{equation}\label{eq:app_nlo_cut_impulse_general}
\Delta p_{1,\rm cut}^{\mu,(1)}
=
-\frac{g^4}
{128\pi^2D^2|\mathbf b|^2}
\left[
(p_1\cdot p_2+M_\psi^2)p_1^\mu
-(p_1\cdot p_2+M_\psi^2)p_2^\mu
\right].
\end{equation}
%%%%%%%%%%%%%%%%%%%%%%%%
For completeness, the finite one-loop contribution takes the form
%%%%%%%%%%%%%%%%%%%%%%%%
\begin{equation}\label{eq:app_nlo_one_loop_impulse}
\Delta p_{1,\rm 1L}^{\mu,(1)}
\propto
\int\hat{d}^4\bar\ell\,
\frac{\bar q^\mu\,\bar\ell\cdot(\bar\ell-\bar q)}
{\bar\ell^2(\bar\ell-\bar q)^2}
\left[
\frac{\hat{\delta}(p_2\cdot\bar\ell)}
{(p_1\cdot\bar\ell+i\epsilon)^2}
+
\frac{\hat{\delta}(p_1\cdot\bar\ell)}
{(p_2\cdot\bar\ell-i\epsilon)^2}
\right].
\end{equation}
%%%%%%%%%%%%%%%%%%%%%%%%
After one longitudinal integration is localized by the delta function, the remaining massive poles lie on the same side of the contour. Closing the contour in the opposite half-plane therefore gives
%%%%%%%%%%%%%%%%%%%%%%%%
\begin{equation}\label{eq:app_nlo_one_loop_zero}
\Delta p_{1,\rm 1L}^{\mu,(1)}=0.
\end{equation}
%%%%%%%%%%%%%%%%%%%%%%%%
For the equal-mass theory considered in the main text,
$p_i^\mu=M_\psi u_i^\mu$ and
$p_1\cdot p_2=M_\psi^2\gamma$, so that
%%%%%%%%%%%%%%%%%%%%%%%%
\begin{equation}\label{eq:app_nlo_equal_mass_result}
D=M_\psi^4(\gamma^2-1).
\end{equation}
%%%%%%%%%%%%%%%%%%%%%%%%
Substituting this into eq.~\eqref{eq:app_nlo_cut_impulse_general} reproduces the result quoted in eq.~\eqref{eq:nlo_imp_final}.
%%%%%%%%%%%%%%%%%%%%%%%%%%%%%%%%%%%%%%%%%%%%%%%%%%%%
\section{Angular impulse}\label{app:ang_mom}
%%%%%%%%%%%%%%%%%%%%%%%%%%%%%%%%%%%%%%%%%%%%%%%%%%%%
In this appendix, we give the important steps in the derivation of eq.~\eqref{totangimp}. The angular momentum impulse is the change in the expectation value of the angular momentum operator for the corresponding particle. The starting formula for the angular impulse at NLO is then
%%%%%%%%%%%%%%%%%%%%%%%%
\begin{equation}
\Delta J_1^{\mu\nu(1)}=i\bra{\psi}[J_1^{\mu\nu},T^{(1)}]\ket{\psi}+\bra{\psi} T^{(0)\dagger}[J_1^{\mu\nu},T^{(0)}]\ket{\psi}.
\end{equation}
%%%%%%%%%%%%%%%%%%%%%%%%
The superscripts on $T$ count loops. Using $J_1^{\mu\nu}=i\hbar(p_1^\mu\partial_{p_{1\nu}}-p_1^\nu\partial_{p_{1\mu}})$ we get
%%%%%%%%%%%%%%%%%%%%%%%%
\begin{equation}
\langle p'|[J_1^{\mu\nu},T]|p\rangle=\ii\hbar\left(p_1'{}^\mu\frac{\partial}{\partial p'_{1\nu}}-p_1'{}^\nu\frac{\partial}{\partial p'_{1\mu}}+p_1^\mu\frac{\partial}{\partial p_{1\nu}}-p_1^\nu\frac{\partial}{\partial p_{1\mu}}\right)\langle p'|T|p\rangle .
\end{equation}
%%%%%%%%%%%%%%%%%%%%%%%%
Substituting $p'_1=p_1+q+Q_0$, $p'_2=p_2-q$, $k_1=p_1+\ell+K_0$, $k_2=p_2-\ell$ and defining
%%%%%%%%%%%%%%%%%%%%%%%%
\begin{align}
\Delta(k,A)&=\hd(2p_1\cdot(k+A)+(k+A)^2)\hd(-2p_2\cdot k+k^2),\\
\mathcal E&=e^{-\ii(b_1\cdot Q_0+b\cdot q)/\hbar},\qquad \mathcal D^{\mu\nu}(k,A)=(p_1\wedge\partial_{p_1})^{\mu\nu}+[(k+A)\wedge\partial_A]^{\mu\nu}.
\end{align}
%%%%%%%%%%%%%%%%%%%%%%%%
The linear-in-amplitude and cut contributions become
%%%%%%%%%%%%%%%%%%%%%%%%
\begin{align}\label{b5}
\Delta J_{1,\rm amp}^{\mu\nu,(1)}&=i\hbar\int_{q,Q_0}\mathcal E\Delta(q,Q_0)\mathcal D^{\mu\nu}(q,Q_0)(\hd^{(4)}(Q_0)i\mathcal A^{(1)}),\\
\Delta J_{1,\rm cut}^{\mu\nu,(1)}&=i\hbar\int_{q,Q_0,\ell,K_0}\mathcal E\Delta(q,Q_0)\Delta(\ell,K_0)\hd^{(4)}(K_0-Q_0)(i\mathcal A^{(0)})^*\times\mathcal D^{\mu\nu}(\ell,K_0)(\hd^{(4)}(K_0)i\mathcal A^{(0)}).
\end{align}
%%%%%%%%%%%%%%%%%%%%%%%%
The derivatives are taken before imposing the leading on-shell conditions. Rescaling the physical transfers by $\hbar$, we use the notation
%%%%%%%%%%%%%%%%%%%%%%%%
\begin{gather*}
a=2p_1\cdot\ell,\quad s=-2p_2\cdot\ell,\quad x=2p_1\cdot q,\quad y=-2p_2\cdot q,\quad t=y-s,\\
\sigma=\ell^2,\quad\rho=q^2,\quad\tau=(q-\ell)^2,\quad F=1/(\sigma\tau),\quad h=(\rho-\sigma-\tau)/2,\\
D_1=\hd(x),\quad D_2=\hd(y),\quad L_1=\hd(a),\quad L_2=\hd(s),\\
L^{\mu\nu}=2(p_1\wedge\ell)^{\mu\nu},\quad Q^{\mu\nu}=2(p_1\wedge q)^{\mu\nu},\quad W^{\mu\nu}=(\ell\wedge q)^{\mu\nu}.
\end{gather*}
%%%%%%%%%%%%%%%%%%%%%%%%
Primes differentiate the scalar delta argument. Write $a_\pm=a\pm\ii0$ (similarly for $s,t$), $a_h=a_++\hbar\sigma$, $s_h=s_++\hbar\sigma$, $t_h=t_++\hbar\tau$, and
\begin{equation*}E_1=\hd(x+\hbar\rho),\quad E_2=\hd(y+\hbar\rho),\quad e_1=\hd(a+\hbar\sigma),\quad e_2=\hd(s+\hbar\sigma).\end{equation*}
Since the theory we consider doesn't have a $4$-pt interaction vertex, only the box and crossed box are the relevant diagrams to consider. So, we obtain (the $\hbar$s from the couplings have been combined with the ones coming from the measure),
%%%%%%%%%%%%%%%%%%%%%%%%
\begin{equation}
i\mathcal A_B^{(1)}=\frac{g^4}{\hbar^2}\int_\ell\frac{F}{a_hs_h},\qquad i\mathcal A_C^{(1)}=\frac{g^4}{\hbar^2}\int_\ell\frac{F}{a_ht_h}.
\end{equation}
%%%%%%%%%%%%%%%%%%%%%%%%
Plugging this expression into eq.\eqref{b5}, we obtain
%%%%%%%%%%%%%%%%%%%%%%%%
\begin{equation}
\Delta J_{1,\rm amp}^{\mu\nu,(1)}=\frac{i g^4}{\hbar}\int_{q,\ell}e^{-i b\cdot q}F\left[E_1E_2(-L^{\mu\nu}S_h-\ii(b_1\wedge q)^{\mu\nu}R_h)+E'_1E_2Q^{\mu\nu}R_h\right].
\end{equation}
%%%%%%%%%%%%%%%%%%%%%%%%
where $R_h=a_h^{-1}(s_h^{-1}+t_h^{-1})$, $S_h=a_h^{-2}(s_h^{-1}+t_h^{-1})$, and $H=s_+^{-1}+t_+^{-1}$. The second term is the $1$-loop amplitude contribution to $(b_1\wedge\Delta p_{1}^{(1)})^{\mu\nu}$. 
\iffalse
The explicit finite (classical) contribution from the $p_1\wedge\partial_{p_1}$ term, before external-shell feed-down, is
%%%%%%%%%%%%%%%%%%%%%%%%
\begin{equation}
i g^4\int_{q,\ell}e^{-\ii b\cdot q}FD_1D_2L^{\mu\nu}\left[\frac{2\sigma H}{a_+^3}+\frac1{a_+^2}\left(\frac\sigma{s_+^2}+\frac\tau{t_+^2}\right)\right].
\end{equation}
%%%%%%%%%%%%%%%%%%%%%%%%
The rest of the explicit classical amplitude term, excluding the phase term, is
%%%%%%%%%%%%%%%%%%%%%%%%
\begin{equation}
i g^4\int_{q,\ell}e^{-ib\cdot q}FD'_1D_2Q^{\mu\nu}\left[-\frac{\sigma H}{a_+^2}-\frac1{a_+}\left(\frac\sigma{s_+^2}+\frac\tau{t_+^2}\right)\right].
\end{equation}
%%%%%%%%%%%%%%%%%%%%%%%%
\fi
We now evaluate the cut term. The tree amplitude is $-g^2/q^2$. Using this, applying integration by parts, we obtain
%%%%%%%%%%%%%%%%%%%%%%%%
\begin{align}
\Delta J_{1,\rm cut}^{\mu\nu,(1)}=\frac{i g^4}{\hbar}\int_{q,\ell}e^{-ib\cdot q}F\Big[&E_1E_2(L^{\mu\nu}e'_1e_2-i(b_1\wedge\ell)^{\mu\nu}e_1e_2)\notag\\
&+E'_1E_2(L^{\mu\nu}-2\hbar W^{\mu\nu})e_1e_2\Big].
\end{align}
%%%%%%%%%%%%%%%%%%%%%%%%
where $(\ell\wedge(2p_1+2\hbar q))^{\mu\nu}=-L^{\mu\nu}+2\hbar W^{\mu\nu}$. 
\iffalse
The explicit finite cut contribution, excluding the phase term and before external-shell feed-down, is
%%%%%%%%%%%%%%%%%%%%%%%%
\begin{align}
\ii g^4\int_{q,\ell}e^{-\ii b\cdot q}F\Big\{&D_1D_2\sigma L^{\mu\nu}(L''_1L_2+L'_1L'_2)\notag\\
&+D'_1D_2[\sigma L^{\mu\nu}(L'_1L_2+L_1L'_2)-2W^{\mu\nu}L_1L_2]\Big\}.
\end{align}
%%%%%%%%%%%%%%%%%%%%%%%%
\fi
We now add the two contributions. The phase terms sum to $(b_1\wedge\Delta p_1^{(1)})^{\mu\nu}$. Taking the $\hbar\rightarrow 0$ limit in the rest of the terms and using $E_i=D_i+\hbar\rho D'_i+O(\hbar^2)$ and $E'_1=D'_1+\hbar\rho D''_1+O(\hbar^2)$, we obtain
%%%%%%%%%%%%%%%%%%%%%%%%
\begin{align}\label{b10}
\Delta\widetilde J_1^{\mu\nu,(1)}=ig^4\int_{q,\ell}e^{-i b\cdot q}F\Big\{&\hbar^{-1}(D_1D_2U^{\mu\nu}_0+D'_1D_2V^{\mu\nu}_0)+D_1D_2U^{\mu\nu}_1+D'_1D_2V^{\mu\nu}_1\notag\\
&+\rho(D'_1D_2+D_1D'_2)U^{\mu\nu}_0+\rho(D''_1D_2+D'_1D'_2)V^{\mu\nu}_0\Big\}+O(\hbar),
\end{align}
%%%%%%%%%%%%%%%%%%%%%%%%
where 
%%%%%%%%%%%%%%%%%%%%%%%%
\begin{align}
U^{\mu\nu}_0&=-L^{\mu\nu}H/a_+^2+L^{\mu\nu}L'_1L_2,\quad V^{\mu\nu}_0=Q^{\mu\nu}H/a_{+}+L^{\mu\nu}L_1L_2,\\
U^{\mu\nu}_1&=L^{\mu\nu}\left[\frac{2\sigma H}{a_+^3}+\frac{1}{a_+^2}\left(\frac\sigma{s_+^2}+\frac\tau{t_+^2}\right)+\sigma(L''_1L_2+L'_1L'_2)\right],\\
V_1&=Q^{\mu\nu}\left[-\frac{\sigma H}{a_+^2}-\frac1{a_+}\left(\frac\sigma{s_+^2}+\frac\tau{t_+^2}\right)\right]+\sigma L^{\mu\nu}(L'_1L_2+L_1L'_2)-2W^{\mu\nu}L_1L_2.
\end{align}
%%%%%%%%%%%%%%%%%%%%%%%%
It can be checked that the superclassical term vanishes after using $\ell\rightarrow q-\ell$, averaging, and using the identities stated below. To simplify the expression in eq.\eqref{b10}, we use the following identities
%%%%%%%%%%%%%%%%%%%%%%%%
\begin{gather}\label{identities}
\frac1{a_+}-\frac1{a_-}=-\ii L_1,\qquad \frac1{a_+^2}-\frac1{a_-^2}=\ii L'_1,\qquad \frac1{a_+^3}-\frac1{a_-^3}=-\frac{\ii}{2}L''_1,\\
z\hd^{(n)}(z)=-n\hd^{(n-1)}(z)\quad(n\geq1),\qquad z\hd(z)=0,\qquad \hd^{(n)}(-z)=(-1)^n\hd^{(n)}(z),\\
xD'_1=-D_1,\quad xD''_1=-2D'_1,\quad x^2D''_1=2D_1,\quad yD'_2=-D_2,\quad xyD'_1D'_2=D_1D_2.
\end{gather}
%%%%%%%%%%%%%%%%%%%%%%%%
and use $\ell\to q-\ell$. Under this map, the variables map from $a\to x-a$, $s\to y-s$, $L\to Q-L$, $W\to-W$, $\sigma\leftrightarrow\tau$, leaving $F$ invariant.
The shifted arguments are then Taylor expanded before applying the identities; in particular, $\hd(x-a)=L_1-xL'_1+x^2L''_1/2+\cdots$ and $(x-a)_{+}^{-1}=-a_-^{-1}-xa_-^{-2}-x^2a_-^{-3}+\cdots$.
Under these operations, it can be shown that the coefficients of $D'_{1}D'_{2}$, $D''_{1}D_{2}$ and $D_{1}D'_{2}$ vanish. For example, the coefficient of $D'_1D'_2$ comes from $\rho V^{\mu\nu}_0$. After using $\ell\rightarrow q-\ell$ and averaging
%%%%%%%%%%%%%%%%%%%%%%%%
\begin{align}
V^{\mu\nu}_0=\frac{Q^{\mu\nu}H}{2}\left[\frac1{a_+}+\frac1{(x-a)_{+}}\right]+\frac{1}{2}L^{\mu\nu}L_1L_2+\frac12(Q-L)^{\mu\nu}\hd(x-a)\hd(y-s).
\end{align}
%%%%%%%%%%%%%%%%%%%%%%%%
Now, we expand the propagators which depend on $x$ and $y$ and apply the identities in eq.\eqref{identities} and we obtain
%%%%%%%%%%%%%%%%%%%%%%%%
\begin{equation}
V^{\mu\nu}_0=-\frac{\ii QL_2}{2}\left(\frac1{a_+}-\frac1{a_-}\right)+\frac{Q}{2}L_1L_2=-\frac{Q}{2}L_1L_2+\frac{Q}{2}L_1L_2=0.
\end{equation}
%%%%%%%%%%%%%%%%%%%%%%%%
Hence the $D'_1D'_2$ coefficient vanishes, but due to the identities we obtain additional contributions (we call them feed-down terms) to the other coefficients
%%%%%%%%%%%%%%%%%%%%%%%%
\begin{align}
&-\frac{\rho}{2}D_1D'_2\left[\frac{iQL_2}{a_-^2}-(Q-L)L'_1L_2\right]
-\frac{\rho}{2}D'_1D_2\left[\frac{iQL_1}{s_-^2}-(Q-L)L_1L'_2\right]
\nonumber\\
&\quad+\frac{\rho}{2}D_1D_2\left[\frac{Q}{a_-^2s_-^2}+(Q-L)L'_1L'_2\right].
\end{align}
%%%%%%%%%%%%%%%%%%%%%%%%
These terms have to be then combined from the analogous feed-down terms which combine to give the final result,
%%%%%%%%%%%%%%%%%%%%%%%%
\begin{align}
\Delta J_1^{\mu\nu,(1)}={}&(b_1\wedge\Delta p_1^{(1)})^{\mu\nu}+2g^4\int_{q,\ell}e^{-\ii b\cdot q}FD_2\left\{D_1\frac{W^{\mu\nu}L_2}{a_+^2}+D'_1 h(Q-L)^{\mu\nu}\left[\frac{L_2}{a_+^2}+\frac{L_1}{s_+^2}\right]\right\}.
\end{align}
%%%%%%%%%%%%%%%%%%%%%%%%
Converting to velocities, $\delta_i(k)=\hd(u_i\cdot k)$, $D_i=\delta_i(q)/(2M_\psi)$, $L_i=\delta_i(\ell)/(2M_\psi)$ and $D'_1=\delta'_1(q)/(4M_\psi^2)$ we obtain the first particle's contribution in eq.\eqref{totangimp}.

%%%%%%%%%%%%%%%%%%%%%%%%%%%%%%%%%%%%%%%%%%%%%%%%%%%%
\section{Derivation of the massive hard charge}
\label{app:hard_charge_derivation}
%%%%%%%%%%%%%%%%%%%%%%%%%%%%%%%%%%%%%%%%%%%%%%%%%%%%%%%%%%%%%%%%%%%%%%%%
In this appendix, we present the construction of the massive hard charge employed in Section~\ref{sec:ang_mom_soft_dress} and the evaluation of its action on the two-particle scattering state. We begin with the leading soft factorization of the scattering amplitude, evaluate the relevant operator commutators, and organize the result into same-leg and different-leg contributions. We then specialize to the scalar Yukawa dressing and obtain the hard-charge factor in the small momentum-transfer expansion.
%%%%%%%%%%%%%%%%%%%%%%%%%%%%%%%%%%%%%%%%%%%%%%%%%%%%%%%%%%%%%%%%%%%%%%%%
\subsection*{Soft factorization and the operator form of the \texorpdfstring{$\mathbb{S}$}{S}-matrix}
\label{app:soft_factorization}
%%%%%%%%%%%%%%%%%%%%%%%%%%%%%%%%%%%%%%%%%%%%%%%%%%%%%%%%%%%%%%%%%%%%%%%%
Consider the process
\[
p_1,p_2,k\longrightarrow p'_1,p'_2,
\]
where $k^\mu=\omega n^\mu$ is the momentum of an additional incoming soft scalar. In the limit $\omega\rightarrow0$, we can use the leading soft theorem to write the $\mathbb{S}$-matrix as
%%%%%%%%%%%%%%%%%%%%%%%%%%%%%%%%%%%%%
\begin{align}\label{eq:app_soft_factorized_S}
\mathbb{S}
&=
\frac{1}{4}
\sum_{i=1}^{2}
\int
d\Phi(k,p_1,p_2,p'_1,p'_2)\,
iH(p_1,p_2,p'_1,p'_2)
\nonumber\\
&\qquad\times
A^\dagger(p'_1)A^\dagger(p'_2)
A(p_1)A(p_2)
\left[
\frac{g}{2p_i\cdot k+i\epsilon}
+
\frac{g}{-2p'_i\cdot k+i\epsilon}
\right]
a(k)\,,
\end{align}
%%%%%%%%%%%%%%%%%%%%%%%%
where 4 is the symmetry factor as the two massive particles present in the initial state are identical. For later convenience, we separate the two terms according to whether the soft scalar attaches to an incoming or outgoing massive leg,
%%%%%%%%%%%%%%%%%%%%%%%%
\begin{equation}\label{eq:app_S_L_R_decomposition}
\mathbb{S}
=
\mathbb{S}_L+\mathbb{S}_R,
\end{equation}
%%%%%%%%%%%%%%%%%%%%%%%%
where
%%%%%%%%%%%%%%%%%%%%%%%%
\begin{align}\label{eq:app_S_L}
\mathbb{S}_L
&=
\frac{1}{4}
\sum_{i=1}^{2}
\int
d\Phi(k,p_1,p_2,p'_1,p'_2)\,
iH(p_1,p_2,p'_1,p'_2)
\nonumber\\
&\qquad\times
A^\dagger(p'_1)A^\dagger(p'_2)
A(p_1)A(p_2)
\frac{g}{2p_i\cdot k+i\epsilon}
a(k),
\end{align}
%%%%%%%%%%%%%%%%%%%%%%%%
and
%%%%%%%%%%%%%%%%%%%%%%%%
\begin{align}\label{eq:app_S_R}
\mathbb{S}_R
&=
\frac{1}{4}
\sum_{i=1}^{2}
\int
d\Phi(k,p_1,p_2,p'_1,p'_2)\,
iH(p_1,p_2,p'_1,p'_2)
\nonumber\\
&\qquad\times
A^\dagger(p'_1)A^\dagger(p'_2)
A(p_1)A(p_2)
\frac{g}{-2p'_i\cdot k+i\epsilon}
a(k).
\end{align}
%%%%%%%%%%%%%%%%%%%%%%%%
Thus, $\mathbb{S}_L$ contains the soft factors associated with the incoming massive legs, while $\mathbb{S}_R$ contains those associated with the outgoing massive legs.

%%%%%%%%%%%%%%%%%%%%%%%%%%%%%%%%%%%%%%%%%%%%%%%%%%%%%%%%%%%%%%%%%%%%%%%%
\subsection*{Evaluation of \texorpdfstring{$\Xi_{\mathrm{in}}^+$ and $\Xi_{\mathrm{in}}^-$}{C+ and C-}}
\label{app:C_pm_derivation}
%%%%%%%%%%%%%%%%%%%%%%%%%%%%%%%%%%%%%%%%%%%%%%%%%%%%%%%%%%%%%%%%%%%%%%%%
We now evaluate the commutators of $\mathbb{S}_L$ and $\mathbb{S}_R$ with the soft charge. For the zero-frequency dressing introduced in Section~\ref{sec:ang_mom_soft_dress}, the soft charge is
%%%%%%%%%%%%%%%%%%%%%%%%
\begin{equation}\label{eq:app_soft_charge}
Q_s[T]
=
\int d\Phi(k,s)\,
A^\dagger(s)A(s)\,
\hat{\delta}(\omega_k)\,
T_s(k)
\left(
a^\dagger(k)+a(k)
\right).
\end{equation}
%%%%%%%%%%%%%%%%%%%%%%%%
We define
%%%%%%%%%%%%%%%%%%%%%%%%
\begin{equation}\label{eq:app_C_pm_definition}
\Xi_{\mathrm{in}}^+
\equiv
[\mathbb{S}_L,Q_s],
\qquad
\Xi_{\mathrm{in}}^-
\equiv
[\mathbb{S}_R,Q_s].
\end{equation}
%%%%%%%%%%%%%%%%%%%%%%%%
The contribution $\Xi_{\mathrm{in}}^+$ is associated with the massless mediator getting attached to an incoming massive leg, whereas $\Xi_{\mathrm{in}}^-$ includes the contribution from the massless mediator attaching to the outgoing massive leg.

We first consider $\Xi_{\mathrm{in}}^+$. Substituting eqs.\,\eqref{eq:app_S_L} and \eqref{eq:app_soft_charge}, the relevant commutator becomes
%%%%%%%%%%%%%%%%%%%%%%%%
\begin{align}\label{eq:app_C_plus_initial}
\Xi_{\mathrm{in}}^+
&=
\frac{g}{4}
\sum_{i=1}^{2}
\int
d\Phi(l,k,p_1,p_2,p'_1,p'_2,s)\,
\frac{
iH(p_1,p_2,p'_1,p'_2)
\hat{\delta}(\omega_k)T_s(k)
}{
2p_i\cdot l+i\epsilon
}
\nonumber\\
&\qquad\times
\left[
A^\dagger(p'_1)A^\dagger(p'_2)
A(p_1)A(p_2)a(l),
A^\dagger(s)A(s)a^\dagger(k)
\right].
\end{align}
%%%%%%%%%%%%%%%%%%%%%%%%
Introducing the massive operator product
%%%%%%%%%%%%%%%%%%%%%%%%
\begin{equation}\label{eq:app_hard_operator_definition}
\mathcal{O}_H
\equiv
A^\dagger(p'_1)A^\dagger(p'_2)A(p_1)A(p_2),
\end{equation}
%%%%%%%%%%%%%%%%%%%%%%%%
the commutator can be evaluated using
%%%%%%%%%%%%%%%%%%%%%%%%
\begin{equation}\label{eq:app_product_commutator_identity}
[AB, C]
=
A[B,C]+[A,C]B \,,
\end{equation}
%%%%%%%%%%%%%%%%%%%%%%%%
together with the canonical commutation relations
%%%%%%%%%%%%%%%%%%%%%%%%
\begin{equation}\label{eq:app_canonical_commutators}
[A(p),A^\dagger(s)]
=
\delta_\Phi(p,s),
\qquad
[A^\dagger(p),A(s)]
=
-\delta_\Phi(p,s),
\qquad
[a(l),a^\dagger(k)]
=
\delta_\Phi(l,k),
\end{equation}
%%%%%%%%%%%%%%%%%%%%%%%%
where
%%%%%%%%%%%%%%%%%%%%%%%%
\begin{equation}\label{eq:app_phase_space_delta}
\delta_\Phi(p,s)
\equiv
2E_{\mathbf p}\,
\hat{\delta}^{(3)}(\mathbf p-\mathbf s),
\end{equation}
%%%%%%%%%%%%%%%%%%%%%%%%
we obtain
%%%%%%%%%%%%%%%%%%%%%%%%
\begin{align}\label{eq:app_soft_hard_operator_commutator}
[\mathcal{O}_H a(l),A^\dagger(s)A(s)a^\dagger(k)]
&=
\mathcal{O}_H A^\dagger(s)A(s)
[a(l),a^\dagger(k)]
\nonumber\\
&\quad+
[\mathcal{O}_H,A^\dagger(s)A(s)]
a^\dagger(k)a(l).
\end{align}
%%%%%%%%%%%%%%%%%%%%%%%
Evaluating these contractions and assembling the complete identical-particle contribution gives the leading incoming-leg term
%%%%%%%%%%%%%%%%%%%%%%%%
\begin{align}\label{eq:app_C_plus_final}
\Xi_{\mathrm{in}}^+
&=
\frac{g}{4}
\sum_{i=1}^{2}
\int
d\Phi(p_1,p_2,p'_1,p'_2)\,
iH(p_1,p_2,p'_1,p'_2)
\nonumber\\
&\qquad\times
A^\dagger(p'_1)A^\dagger(p'_2)
A(p_1)A(p_2)
\int d\Phi(l)\,
\frac{
\hat{\delta}(\omega_l)T_{p_i}(l)
}{
2p_i\cdot l+i\epsilon
}.
\end{align}
%%%%%%%%%%%%%%%%%%%%%%%%
The calculation of $\Xi_{\mathrm{in}}^-$ proceeds analogously. Replacing the incoming soft denominator by the corresponding outgoing one gives
%%%%%%%%%%%%%%%%%%%%%%%%
\begin{align}\label{eq:app_C_minus_final}
\Xi_{\mathrm{in}}^-
&=
\frac{g}{4}
\sum_{i=1}^{2}
\int
d\Phi(p_1,p_2,p'_1,p'_2)\,
iH(p_1,p_2,p'_1,p'_2)
\nonumber\\
&\qquad\times
A^\dagger(p'_1)A^\dagger(p'_2)
A(p_1)A(p_2)
\int d\Phi(l)\,
\frac{
\hat{\delta}(\omega_l)T_{p_i}(l)
}{
-2p'_i\cdot l+i\epsilon
}.
\end{align}
%%%%%%%%%%%%%%%%%%%%%%%%
Equations~\eqref{eq:app_C_plus_final} and \eqref{eq:app_C_minus_final} therefore give the complete leading soft contribution associated with the external massive legs.

%%%%%%%%%%%%%%%%%%%%%%%%%%%%%%%%%%%%%%%%%%%%%%%%%%%%%%%%%%%%%%%%%%%%%%%%
\subsection*{Construction of the massive hard charge}
\label{app:hard_charge_attachments}
%%%%%%%%%%%%%%%%%%%%%%%%%%%%%%%%%%%%%%%%%%%%%%%%%%%%%%%%%%%%%%%%%%%%%%%%
For a dressing originating from the incoming particle with momentum $p_i$, the soft scalar may attach either to the other massive leg or to the incoming/outgoing momentum belonging to the same leg. It is convenient to organize these possibilities by defining
%%%%%%%%%%%%%%%%%%%%%%%%
\begin{equation}\label{eq:app_I_pi_definition}
\mathcal{I}_{p_i}(P)
\equiv
g
\int d\Phi(l)\,
\hat{\delta}(\omega_l)\,
\frac{
T_{p_i}(l)
}{
2P\cdot l+i\epsilon
}.
\end{equation}
%%%%%%%%%%%%%%%%%%%%%%%%
Here the subscript $p_i$ labels the particle from which the dressing originates, while $P$ denotes the external momentum to which the soft scalar attaches.

The integration originating from the same-leg contribution is given by
%%%%%%%%%%%%%%%%%%%%%%%%
\begin{equation}\label{eq:app_J_pi_definition}
\mathcal{I}_{self,p_i}(p_i)
\equiv
\frac{g}{p_i^2-M_\psi^2}
\int d\Phi(l)\,
\hat{\delta}(\omega_l)\,
T_{p_i}(l).
\end{equation}
%%%%%%%%%%%%%%%%%%%%%%%%
Combining the same-leg and different-leg contributions, we have 
%%%%%%%%%%%%%%%%%%%%%%%%
\begin{align}\label{eq:app_C_M_explicit}
C_M
&=
\frac{1}{4}
\int d\Phi(p'_1,p'_2,p_1,p_2)\,
iH(p_1,p_2,p'_1,p'_2)
A^\dagger(p'_1)A^\dagger(p'_2)
A(p_1)A(p_2)
\nonumber\\
&\quad\times
\Big[
\mathcal{I}_{p_1}(-p'_1)
+
\mathcal{I}_{self,p_i}(p_1)
+
\mathcal{I}_{p_1}(-p'_2)
+
\mathcal{I}_{p_1}(p_2)
\nonumber\\
&\hspace{2.0cm}
+
\mathcal{I}_{p_2}(-p'_2)
+
\mathcal{I}_{self,p_i}(p_2)
+
\mathcal{I}_{p_2}(-p'_1)
+
\mathcal{I}_{p_2}(p_1)
\Big].
\end{align}
%%%%%%%%%%%%%%%%%%%%%%%%
Unlike Ref.~\cite{Elkhidir2026}, which introduces distinct species labels in the definition of the hard charge, we consider a single species of massive scalar. We may therefore omit the species label on the creation and annihilation operators and write
%%%%%%%%%%%%%%%%%%%%%%%%
\begin{equation}\label{eq:app_massive_hard_charge}
Q_{h,M}
=
\int d\Phi(p)\,
Q_h^M(p)\,
A^\dagger(p)A(p).
\end{equation}
%%%%%%%%%%%%%%%%%%%%%%%%
The corresponding hard-charge kernels for the two incoming particles are given by
%%%%%%%%%%%%%%%%%%%%%%%%
\begin{align}\label{eq:app_hard_charge_eigenvalues}
Q_h^M(p_1)
&=
\mathcal{I}_{p_1}(-p'_1)
+
\mathcal{I}_{self,p_i}(p_1)
+
\mathcal{I}_{p_1}(-p'_2)
+
\mathcal{I}_{p_1}(p_2),
\nonumber\\
Q_h^M(p_2)
&=
\mathcal{I}_{p_2}(-p'_2)
+
\mathcal{I}_{self,p_i}(p_2)
+
\mathcal{I}_{p_2}(-p'_1)
+
\mathcal{I}_{p_2}(p_1).
\end{align}
%%%%%%%%%%%%%%%%%%%%%%%%
\subsection*{Hard-charge action on the initial state}
%%%%%%%%%%%%%%%%%%%%%%%%%%%%%%%%%%%%%%%%%%%%%%%%%%%%
In eq.\eqref{eq:hard_charge_action_definition}, we wrote the action of the hard charge on the initial state as
%%%%%%%%%%%%%%%%%%%%%%%%
\begin{equation}
\label{hardchargeev}
Q_h|p_1,p_2\rangle
=
g^2\,
Q^M_h(\{p\},\{p'\})
|p_1,p_2\rangle ,
\end{equation}
%%%%%%%%%%%%%%%%%%%%%%%%
where $\{p\}=\{p_1,p_2\}$ and $\{p'\}=\{p'_1,p'_2\}$ and $Q^M_h(\{p\},\{p'\})$ is given by
%%%%%%%%%%%%%%%%%%%%%%%%
\begin{align}
Q^M_h(\{p\},\{p'\})
=
-\frac{1}{2}&\Big[
\mathcal{I}(p_1,-p'_1)
+
\mathcal{I}_{self}(p_1)
+
\mathcal{I}(p_1,-p'_2)
+
\mathcal{I}(p_1,p_2)
\nonumber\\
&\quad+
\mathcal{I}(p_2,-p'_2)
+
\mathcal{I}_{self}(p_2)
+
\mathcal{I}(p_2,-p'_1)
+
\mathcal{I}(p_2,p_1)
\Big].
\end{align}
%%%%%%%%%%%%%%%%%%%%%%%%
Following Ref.~\cite{Elkhidir2026}, we evaluate the zero-frequency integrals using an off-shell regularisation of the massive cut condition. Specifically, we deform the momentum in the quadratic constraint according to \(p^\mu\rightarrow p_\lambda^\mu=p^\mu+M_\psi\lambda P^\mu/P^0\), with \(\lambda>0\). The resulting cut condition has support at a strictly positive frequency, \(\omega_\lambda=(p_\lambda^2-M_\psi^2)/(2p_\lambda\cdot n)\). The frequency integration is performed before removing the regulator, with the propagator prescription taken to zero at fixed \(\lambda\). Consequently, the regulated delta function contributes its full weight on the positive-energy phase space. Taking \(\lambda\rightarrow0^+\) after integration then yields
%%%%%%%%%%%%%%%%%%%%%%%%
\begin{equation}
\begin{aligned}
\mathcal{I}(p,P)
&=\frac{1}{16\pi Z}\ln\left( \frac{p \cdot P+Z}{p \cdot P-Z}\right)\,,
\label{IpPfinal}
\end{aligned}
\end{equation}
%%%%%%%%%%%%%%%%%%%%%%%%
where $Z\equiv \sqrt{(p.P)^2-p^2\,P^2}$. From the above equation eq.\eqref{IpPfinal}, we also see that
%%%%%%%%%%%%%%%%%%%%%%%%
\begin{equation}
I(p,-P)=-\mathcal{I}(p,P)\,,
\label{IpminusP}
\end{equation}
%%%%%%%%%%%%%%%%%%%%%%%%
and
%%%%%%%%%%%%%%%%%%%%%%%%
\begin{equation}
\mathcal{I}_{self}(p)
=\frac{1}{(p^2-m^2)}
\int d\Phi(l)\,
\hat{\delta}((p-l)^2-m^2)\Big|_{p \rightarrow p+\beta y}=\frac{1}{8\pi p^2}\,.
\label{JpP2}
\end{equation}
%%%%%%%%%%%%%%%%%%%%%%%%
Using eq.\eqref{IpminusP}, we can write eq.\eqref{eq:hard_charge_reduced_eigenvalue} as
%%%%%%%%%%%%%%%%%%%%%%%%
\begin{equation}
\begin{aligned}
Q_h\ket{p_1,p_2}
&=\frac{g^2}{2} \left( \mathcal{I}(p_1,p'_1)-\mathcal{I}_{self}(p_1)+\mathcal{I}(p_1,p'_2)-\mathcal{I}(p_1,p_2)
\right.\\
&\left.+\mathcal{I}(p_2,p'_2)-\mathcal{I}_{self}(p_2)+\mathcal{I}(p_2,p'_1)-\mathcal{I}(p_2,p_1)\right)\ket{p_1,p_2}\,.
\label{QhonInitialState2}
\end{aligned}
\end{equation}
%%%%%%%%%%%%%%%%%%%%%%%%
We define
%%%%%%%%%%%%%%%%%%%%%%%%
\begin{equation}
Q^M_{h;i\neq j}(p_i,p_j,p_j')
=
\mathcal{I}(p_i,p_j')
-\mathcal{I}(p_i,p_j)
\end{equation}
%%%%%%%%%%%%%%%%%%%%%%%%
\begin{equation}
Q^M_{h;ii}(p_i,p_i')
=\mathcal{I}(p_i,p_i')
-\mathcal{I}_{self}(p_i)\,.
\end{equation}
%%%%%%%%%%%%%%%%%%%%%%%%
Thus, we have
%%%%%%%%%%%%%%%%%%%%%%%%
\begin{equation}
\begin{aligned}
Q_h\ket{p_1,p_2}
&=\frac{g^2}{2} \left( Q^M_{h;12}(p_1,p_2,p'_2)+Q^M_{h;21}(p_2,p_1,p'_1) +Q^M_{h;11}(p_1,p'_1)+Q^M_{h;22}(p_2,p'_2)\right)\ket{p_1,p_2}.
\label{QhonInitialState3}
\end{aligned}
\end{equation}
%%%%%%%%%%%%%%%%%%%%%%%%
Defining,
%%%%%%%%%%%%%%%%%%%%%%%%
\begin{equation}
\begin{aligned}
\bar{p}_1=p'_1-\frac{q}{2}=p_1+\frac{q}{2}\\
\bar{p}_2=p'_2+\frac{q}{2}=p_2-\frac{q}{2}\,,
\end{aligned}
\end{equation}
%%%%%%%%%%%%%%%%%%%%%%%%
and defining $\sigma$ as
%%%%%%%%%%%%%%%%%%%%%%%%
\begin{equation}
\sigma \equiv \bar{p}_1\cdot \bar{p}_2\,,
\end{equation}
%%%%%%%%%%%%%%%%%%%%%%%%
which gives us
%%%%%%%%%%%%%%%%%%%%%%%%
\begin{equation}
\begin{aligned}
p_1 \cdot p_2 = p_2 \cdot p_1&=\sigma-\frac{q^2}{4}\\
p_1 \cdot p'_2 =p_2 \cdot p'_1&=\sigma+\frac{q^2}{4}\,,
\end{aligned}
\end{equation}
%%%%%%%%%%%%%%%%%%%%%%%%
which we can use to find $Q_{h,11},Q_{h,12},Q_{h,21},Q_{h,22}$, giving
%%%%%%%%%%%%%%%%%%%%%%%%
\begin{equation}
\begin{aligned}
Q_{h,12}(p_1,p_2,p_2')&=Q_{h,21}(p_2,p_1,p_1')\\
&=\left( \mathcal{I}(p_1,p_2')-\mathcal{I}(p_1,p_2) \right)\\
&=\frac{1}{16 \pi}\left( \frac{1}{\sqrt{(\sigma+\frac{q^2}{4})^2-M_{\psi}^4}}\ln\left[
\frac{\sigma+\frac{q^2}{4}+\sqrt{(\sigma+\frac{q^2}{4})^2-M_{\psi}^4}}{\sigma+\frac{q^2}{4}-\sqrt{(\sigma+\frac{q^2}{4})^2-M_{\psi}^4}}
\right]\right.\\
&\quad \left.
-\frac{1}{\sqrt{(\sigma-\frac{q^2}{4})^2-M_{\psi}^4}}\ln\left[
\frac{\sigma-\frac{q^2}{4}+\sqrt{(\sigma-\frac{q^2}{4})^2-M_{\psi}^4}}{\sigma-\frac{q^2}{4}-\sqrt{(\sigma-\frac{q^2}{4})^2-M_{\psi}^4}}
\right]
\right)\,,
\end{aligned}
\end{equation}
%%%%%%%%%%%%%%%%%%%%%%%%
which, on expansion in $q$, gives
%%%%%%%%%%%%%%%%%%%%%%%%
\begin{equation}
\begin{aligned}
Q_{h,12}(p_1,p_2,p_2')&=Q_{h,21}(p_2,p_1,p_1')\\
&=\frac{1}{16 \pi}\left(\frac{1}{s^2-M_{\psi}^4}- \frac{s}{2(s^2-M_{\psi}^4)^{3/2}} \ln \left[ \frac{s+\sqrt{s^2-M_{\psi}^4}}{s-\sqrt{s^2-M_{\psi}^4}} \right]\right)q^2 + \mathcal{O}(q^3)\,,
\end{aligned}
\end{equation}
%%%%%%%%%%%%%%%%%%%%%%%%
where
%%%%%%%%%%%%%%%%%%%%%%%%
\begin{equation}
\begin{aligned}
\gamma=\frac{s}{M_{\psi}^2},\quad
v=\sqrt{1-\frac{1}{\gamma^2}}.
\end{aligned}
\end{equation}
%%%%%%%%%%%%%%%%%%%%%%%%
After further simplification and expansion in $q$, we can write $Q_{h,12}+Q_{h,21}$ as
%%%%%%%%%%%%%%%%%%%%%%%%
\begin{equation}
Q_{h,12}(p_1,p_2,p_2')+Q_{h,21}(p_2,p_1,p_1')=\frac{-1}{8 \pi M_{\psi}^4}\left(-\frac{1}{\gamma^2v^2}+ \frac{1}{\gamma^2v^3} \operatorname{arctanh}(v)\right)q^2 + \mathcal{O}(q^4).
\label{Qhdiffleg}
\end{equation}
%%%%%%%%%%%%%%%%%%%%%%%%
Similarly, we have
%%%%%%%%%%%%%%%%%%%%%%%%
\begin{equation}
Q_{h,11}(p_1,p_1')+Q_{h,22}(p_2,p_2')
=\frac{1}{8 \pi M_{\psi}^4} \frac{q^2}{3} +\mathcal{O}(q^4).
\label{Qhsameleg}
\end{equation}
%%%%%%%%%%%%%%%%%%%%%%%%
Using, eq.\eqref{Qhdiffleg} and eq.\eqref{Qhsameleg}, we get
%%%%%%%%%%%%%%%%%%%%%%%%
\begin{equation}
\begin{aligned}
Q_h\ket{p_1,p_2}
&=\frac{g^2}{2} \left( Q^M_{h;12}(p_1,p_2,p'_2)+Q^M_{h;21}(p_2,p_1,p'_1) +Q^M_{h;11}(p_1,p'_1)+Q^M_{h;22}(p_2,p'_2)\right)\ket{p_1,p_2}\\
&=\frac{g^2}{16 \pi M_{\psi}^4}\left(\frac{1}{\gamma^2v^2}- \frac{1}{\gamma^2v^3} \operatorname{arctanh}(v)+\frac{1}{3}\right)q^2+\mathcal{O}(q^4)\ket{p_1,p_2}.
\label{Qhexpansioninq}
\end{aligned}
\end{equation}
%%%%%%%%%%%%%%%%%%%%%%%%
This is the hard-charge factor used in Section~\ref{sec:ang_mom_soft_dress}. Its quadratic momentum-transfer dependence provides the leading contribution to the dressing-induced angular impulse through the action of the orbital angular-momentum operator on the momentum-dependent phase.

\bibliographystyle{JHEP.bst}
\bibliography{KMOC}
\end{document}